\documentclass[letterpaper,11pt]{article}

\usepackage[T1]{fontenc}
\usepackage[margin=1in]{geometry}
\usepackage{authblk}
\usepackage{amsmath, amssymb, amsthm, mathtools, bm}
\usepackage{thm-restate}
\usepackage{microtype}
\usepackage{needspace}
\usepackage{enumitem}

\usepackage{booktabs, tabularx, array}
\usepackage[linesnumbered,ruled,vlined]{algorithm2e}

\usepackage[square,numbers,sort&compress]{natbib}
\usepackage[hidelinks,hypertexnames=false]{hyperref}
\usepackage[capitalise,nameinlink,noabbrev]{cleveref}
\crefname{equation}{equation}{equations}
\crefname{algocf}{Algorithm}{Algorithms}
\Crefname{algocf}{Algorithm}{Algorithms}

\newtheorem{theorem}{Theorem}[section]

\newtheorem{lemma}[theorem]{Lemma}
\crefname{lemma}{Lemma}{Lemmas}
\Crefname{lemma}{Lemma}{Lemmas}

\newtheorem{proposition}[theorem]{Proposition}
\crefname{proposition}{Proposition}{Propositions}
\Crefname{proposition}{Proposition}{Propositions}

\crefname{corollary}{Corollary}{Corollaries}
\Crefname{corollary}{Corollary}{Corollaries}

\theoremstyle{definition}

\newtheorem{definition}[theorem]{Definition}
\crefname{definition}{Definition}{Definitions}
\Crefname{definition}{Definition}{Definitions}

\newtheorem{example}[theorem]{Example}
\crefname{example}{Example}{Examples}
\Crefname{example}{Example}{Examples}

\newcommand{\eps}{\varepsilon}

\newcommand{\R}{\mathbb{R}}
\newcommand{\Q}{\mathbb{Q}}
\newcommand{\Z}{\mathbb{Z}}

\newcommand{\E}{\mathbb{E}}
\newcommand{\ind}{\mathbf{1}}

\newcommand{\bx}{\bm{x}}
\newcommand{\by}{\bm{y}}
\newcommand{\bp}{\bm{p}}
\newcommand{\bq}{\bm{q}}

\newcommand{\PPAD}{\mathsf{PPAD}}
\newcommand{\poly}{\operatorname{poly}}

\newcommand{\supp}{\operatorname{supp}}
\newcommand{\Reg}{\operatorname{Reg}}

\title{Computing Equilibria in Discrete Tullock Contests}
\author{Martin Bichler, Abheek Ghosh, Rilind Sahitaj}
\affil{Technical University of Munich\\
  \nolinkurl{{m.bichler,abheek.ghosh,rilind.sahitaj}@tum.de}}
\date{}
\begin{document}
\maketitle
\begin{abstract}
In a discrete Tullock contest, each player chooses an effort level from a finite menu, pays its cost, and wins a unit prize with probability proportional to her effort.
Given each player's finite list of efforts and their costs, we give an efficient polynomial-time approximation scheme (EPTAS) for computing an $\eps$-well-supported Nash equilibrium, which is in particular an $\eps$-approximate Nash equilibrium.
Effort menus may differ across players, and cost functions can be arbitrary.
However, computing an $\eps$-approximate Nash equilibrium is $\PPAD$-hard for $\eps=1/N$, where $N$ is the input size, given non-convex costs.
A fully polynomial-time approximation scheme (FPTAS) for either problem would therefore solve every $\PPAD$ problem in polynomial time.
By contrast, when all players share the same menu and cost table, we give an FPTAS for computing a symmetric $\eps$-well-supported Nash equilibrium.
We also consider an integer-range model, in which each player may choose any integer effort from zero up to a player-specific cap given in binary, at a convex, nondecreasing cost.
We compute an exact equilibrium in time polynomial in the input size, even when a single player has exponentially many effort levels.
Our algorithms exploit the proportional prize rule of Tullock contests.
In the broader class of aggregative games, where each player's payoff is an arbitrary tabulated function of her own effort and the total effort, computing an $\eps$-approximate Nash equilibrium is $\PPAD$-hard for $\eps=1/N$ even in symmetric two-player games.
Under the exponential time hypothesis for $\PPAD$, these games admit no deterministic polynomial-time approximation scheme (PTAS).
In two-player Tullock contests, linear programming gives an exact equilibrium.
\end{abstract}

\section{Introduction}

Tullock contests are widely used to model competition in settings such as political lobbying, patent races, and blockchains~\citep{tullock1980,konrad2009,baye2003strategic}.
Each player chooses an effort level and pays its cost whether she wins or loses.
Her probability of winning the prize is proportional to her effort~\citep{skaperdas1996}.
For example, a Bitcoin miner adds the next block and collects its reward with probability proportional to her computational power, and an Ethereum validator does so with probability proportional to her stake~\citep{garimidi2025tullock}.

Many models of Tullock contests assume that each player has a continuous action space~\citep{szidarovszky1997,cornes2005}.
In some applications, however, the set of feasible effort levels is naturally discrete.
For example, each side in a lawsuit may seek expert testimony to support its case and must then decide how many experts to hire~\citep{darimattiacci2020}.
Discrete effort levels can also arise from contest rules.
In early rounds of Cardano's Project Catalyst, reviewers of funding proposals were paid only for reviews graded ``good'' or ``excellent.''
\citet{birmpas2022parallel} model this review process as a contest in which each reviewer of a proposal can abstain or submit a review of either grade.
Each grade has a weight that plays the role of effort, and the reviewers split a fixed reward in proportion to the weights of their reviews.
In a fundraising raffle, a participant's effort level is the number of tickets she buys.
Every ticket sold has the same chance of winning the prize, so a participant's probability of winning equals her share of the tickets sold.
One raffle studied by \citet{carpenter2017using} offered five bundles at different prices per ticket, including five tickets for five dollars and thirteen tickets for ten dollars.
These examples feature menus with gaps and costs that are not proportional to effort, as with the raffle's bundle discounts.
Our model allows both, and lets menus and costs differ across players.

We study Tullock contests in which each player has a finite set of effort levels and the input specifies her cost for each level.
Even with only two players and different linear unit prices, such a contest need not have a pure Nash equilibrium~\citep{darimattiacci2020}.
A mixed Nash equilibrium always exists because the game is finite, but it is unclear how efficiently we can find one from the players' lists of efforts and costs.
To evaluate a player's payoff from deviating to effort $x > 0$, we need her probability of winning against her rivals' mixed strategies.
If $S$ denotes their random total effort, this probability is $\mathbb{E}[x/(x + S)]$.
The mean of $S$ alone does not determine this probability.
Even if each of her $k$ rivals randomizes between just two effort levels, evaluating this expectation by direct enumeration can require summing over $2^k$ distinct totals.
This raises the question of how the complexity of computing an $\eps$-approximate Nash equilibrium depends on the input size and on $1/\eps$.

\paragraph{Our results.}
We give a deterministic efficient polynomial-time approximation scheme (EPTAS) for computing an $\eps$-well-supported Nash equilibrium ($\eps$-WSNE) in a discrete Tullock contest with player-specific finite effort menus and arbitrary cost functions on those menus.
We refer to such costs as \emph{general costs}: they need not be monotone, convex, or proportional to effort.
In the closest prior algorithmic work, \citet{bilo2026mixed}, all players share one menu and costs are proportional to effort.
In an $\eps$-WSNE, every effort played with positive probability yields an expected payoff within $\eps$ of a best response; the returned profile is therefore also an $\eps$-approximate Nash equilibrium ($\eps$-NE).
The running time of our EPTAS is
\[
 \exp(O(\eps^{-1}\log(2+\eps^{-1})))(N+B_\eps)^3,
\]
where $N$ is the input length and $B_\eps$ is the encoding length of $\eps$ (\cref{thm:approx:eptas}).
The degree of the polynomial does not depend on $\eps$.

Our second result shows that computing an $\eps$-NE or an $\eps$-WSNE at $\eps=1/N$ is $\PPAD$-complete when the number of players is part of the input, even with positive integer efforts and strictly increasing costs (\cref{thm:tullock-hardness}).
Since $1/\eps=N$ at this accuracy, an FPTAS would run in polynomial time, so neither problem admits an FPTAS for general contests unless every $\PPAD$ problem can be solved in polynomial time.
Membership in $\PPAD$ requires care because the input lists only the players' menus and costs, while a player's expected prize can depend on exponentially many joint outcomes.

The hardness requires heterogeneous players.
If all players have the same menu and the same cost table, a symmetric $\eps$-WSNE can be computed in time polynomial in $N$, $B_\eps$ and $1/\eps$, for any number of players and arbitrary common costs (\cref{thm:identical-fptas}).
The reason is that prize shares sum to one: when all players use the same mixed strategy, each player's expected prize is exactly $1/n$, and the regret of this common strategy becomes a convex function that can be minimized directly.

We also obtain an exact algorithm in an \emph{integer-range model}.
There player $i$ may choose any integer effort in the full range $\{0,1,\ldots,B_i\}$, where the cap $B_i$ is given in binary, and her cost function is given by a description that can be evaluated exactly in polynomial time.
The number of available efforts can then be exponential in the input length, so even listing all efforts is too slow.
For convex nondecreasing costs, we compute an exact Nash equilibrium with rational probabilities in time polynomial in the input length, without enumerating any menu.
At most two players randomize, each between two consecutive efforts (\cref{thm:intervals:main}, Appendix~\ref{app:intervals}).
This extends the computational results of \citet{bilo2026mixed}, whose costs are proportional to effort: all players share one menu, and player $i$ pays $s_ix$ for effort $x$.
They show that each player's equilibrium support consists of one effort or two consecutive efforts and, for identical players, compute all symmetric equilibria to prescribed precision by examining candidate pairs of consecutive efforts.
We extend their support property to player-specific menus and convex nondecreasing costs.
Our algorithm handles heterogeneous players, player-specific caps, and costs that are not proportional to effort, returns an exact equilibrium, and runs in time polynomial in the bit lengths of the caps rather than in the number of efforts.
This result uses both convex costs and full integer ranges, whereas our EPTAS allows general costs and menus with gaps.
Convexity alone does not suffice for the exact result. With linear costs and menus with gaps, a three-player contest can have a unique equilibrium, in which all three players randomize with irrational probabilities (\cref{ex:intervals:gaps}).
Two randomizing players can be necessary, even for two players with linear costs.

Finally, we show that the proportional prize rule is what our algorithms rely on.
With two players, a Tullock contest is strategically equivalent to a constant-sum game, so an exact equilibrium can be computed by linear programming (\cref{prop:two-player-lp}).
If instead each player's payoff is an arbitrary tabulated function of her own effort and the total effort, then two-player games already include all bimatrix games~\citep{corchon2021aggregative}, and the lower bound of \citet{rubinstein2016} rules out a PTAS under the exponential time hypothesis for $\PPAD$ (\cref{prop:aggregative-no-eptas}).
Symmetry does not help in this broader class: even when both players have the same menu and the same payoff table, computing an approximate equilibrium is $\PPAD$-hard at inverse-polynomial accuracy and admits no PTAS under the same hypothesis (\cref{prop:symmetric-aggregative}).
This follows from the symmetrization of \citet{griesmer1963symmetric} together with the hardness results of \citet{chen2009settling} and \citet{rubinstein2016}.
These lower bounds are thus consequences of known results on bimatrix games; we include them to delimit the scope of our algorithms.
\Cref{tab:results} summarizes our results.

\begin{table}[t]
\centering
\caption{Summary of results.
Except in the integer-range model, the input explicitly lists each Tullock contestant's effort menu, possibly with gaps, and the rational cost of each effort.
In rows marked \emph{general}, these costs need not be monotone or convex.
In the integer-range model, player $i$ may choose any integer effort from $0$ to a cap $B_i$ given in binary, and costs are convex, nondecreasing, and evaluable in polynomial time.
$N$ is the input length and $n$ the number of players.
Each approximate entry holds for both $\eps$-NE and $\eps$-WSNE.
The two aggregative-game rows follow from known results on bimatrix games~\citep{griesmer1963symmetric,chen2009settling,rubinstein2016}.}
\label{tab:results}
\small
\setlength{\tabcolsep}{4pt}
\begin{tabular*}{\linewidth}{@{\extracolsep{\fill}}lllll@{}}
\toprule
Game class & Costs & Players & Accuracy & Complexity\\
\midrule
Tullock contest & general & any $n$ & fixed $\eps$ & EPTAS (Thm.~\ref{thm:approx:eptas})\\
Tullock contest & general & any $n$ & $\eps=1/N$ & $\PPAD$-complete (Thm.~\ref{thm:tullock-hardness})\\
Tullock, identical players & general & any $n$ & $\eps=1/N$ & FPTAS (Thm.~\ref{thm:identical-fptas})\\
Tullock contest & general & fixed $n\ge3$ & $\eps=1/N$ & open (Sec.~\ref{sec:open})\\
Tullock contest & general & $n=2$ & exact & polynomial time (Prop.~\ref{prop:two-player-lp})\\
Tullock, integer ranges & convex & any $n$ & exact & polynomial time (Thm.~\ref{thm:intervals:main})\\
Tullock contest & convex & any $n$ & $\eps=1/N$ & quasipolynomial (Thm.~\ref{thm:convex-qp})\\
\midrule
Symmetric aggregative game & tabulated & $n=2$ & $\eps=1/N$ & $\PPAD$-hard (Prop.~\ref{prop:symmetric-aggregative})\\
Symmetric aggregative game & tabulated & $n=2$ & fixed $\eps$ & no PTAS$^*$ (Prop.~\ref{prop:symmetric-aggregative})\\
\bottomrule
\end{tabular*}
\par\smallskip
\noindent\makebox[\linewidth][l]{\footnotesize $^*$Assuming the exponential time hypothesis for $\PPAD$~\citep{rubinstein2016}.}
\end{table}

\paragraph{Techniques.}
For the EPTAS, the main difficulty is that a deviating player's payoff depends on the whole distribution of her rivals' total effort, not only on its mean.
We show that some $\eps$-WSNE has a description whose size depends only on $\eps$, and the algorithm finds one by enumerating all such descriptions and testing every original deviation.
The existence argument has three steps.
First (\cref{lem:approx:core}), we normalize and round costs and retain, at each rounded cost, the players with the largest available efforts.
If an excluded player could profit from a deviation, then many retained players could earn at least as much.
Their payoffs sum to at most the unit prize, which bounds the excluded player's gain.
Hence an exact equilibrium of this small contest is an approximate equilibrium of the original one.
Second (\cref{lem:approx:transport}), starting from an equilibrium of the small contest, we show that there is a profile in which players randomize much less, while the approximation guarantee worsens only slightly.
For this, we write each expected prize as an integral whose integrand is a product of one Laplace transform per rival.
We exploit the linearity of the individual Laplace transforms in the players' probabilities to formulate a linear program whose feasible solutions approximately preserve these products.
We show that, apart from the probability constraints, only $O(1/\eps)$ constraints can be binding.
Consequently, a vertex solution has at most $n+O(1/\eps)$ positive probabilities, leaving only $O(1/\eps)$ supported efforts beyond one per player.
This keeps the search small: there are only $\exp(O(\eps^{-1}\log\eps^{-1}))$ candidates, and each is tested by summing over $2^{O(1/\eps)}$ joint outcomes.
Third (\cref{lem:approx:rounding}), we round probabilities to a common grid.
Coordinating the rounding across players keeps the error independent of the number of players.

For hardness, we reduce from \textsc{Pure-Circuit}~\citep{deligkas2024pure} in three steps.
A contest with an additional guard player simulates a structured symmetric matrix game, whose mixed strategy is encoded in the probabilities of choosing efforts above each player's base effort.
The nonlinear interaction among many randomizing rivals makes those probabilities difficult to control.
The guard's incentives keep them small, so by independence outcomes with two or more rivals above base contribute little.
Such matrix games can in turn force prescribed total probabilities at an ordered sequence of effort levels, and the way players split these totals encodes the circuit gates.
We control the approximation and decoding errors so that every sufficiently accurate equilibrium yields a circuit solution.

For the integer-range model, we exploit unit steps.
A player's gain from raising her effort by one depends only on her own effort and the total effort.
At each candidate total, convexity makes this gain decreasing in her own effort, so binary search finds the effort at which raising stops being profitable.
A second binary search, over the total, finds a total to which these efforts can be made to add up.
This gives a pure equilibrium unless one player has no effort at which neither raising nor lowering it by one is profitable; then she and at most one other player randomize between consecutive efforts.
The method is a discrete analogue of characterizing a pure equilibrium through best-response shares at a given total~\citep{szidarovszky1997,cornes2005} (Appendix~\ref{app:intervals}).

\subsection{Related work}\label{sec:related-work}

\paragraph{Discrete contests.}
\citet{bilo2026mixed} study mixed equilibria in a discrete contest for crowdsourcing reviews, building on \citet{birmpas2022parallel} and \citet{bilo2025reviews}.
Players share a menu, and costs are proportional to effort: player $i$ pays $s_ix$ for effort $x$, where $s_i>0$ is her skill.
In their model, each player's equilibrium support consists of one effort or two consecutive efforts.
When players are identical, this property lets the authors compute all symmetric equilibria to prescribed precision by solving a polynomial equation for the mixing probability on each candidate pair.
Because the method relies only on this support property, it extends to identical players with strictly concave utilities, and hence to strictly convex costs.
\Cref{thm:intervals:main} extends their support property to player-specific menus and convex nondecreasing costs, and uses it to compute an exact equilibrium for heterogeneous players in the integer-range model, in time polynomial in the bit lengths of the caps.
Earlier, \citet{darimattiacci2020} studied two contestants whose investments come in discrete units and gave conditions under which the continuous equilibrium identifies neighboring discrete choices.
Our general model instead allows general costs and menus with gaps, and each player has her own menu and cost table.
With general costs the support property fails: two distant efforts can yield the same payoff while every intermediate effort costs too much to be a best reply.
Our algorithm finds one profile with bounded regret even when a search over neighboring pairs misses the relevant supports.
For identical players with an arbitrary common menu and general costs, \cref{thm:identical-fptas} computes a symmetric WSNE in fully polynomial time.

\paragraph{Continuous contests.}
With continuous effort and decreasing returns, one can characterize a pure equilibrium through each player's best-response share at a given total contribution~\citep{szidarovszky1997,cornes2005}.
\citet{he2026complexity} allow player-specific power production functions.
They show that deciding whether a pure equilibrium exists can be NP-complete when many players have elasticities in $(1,2]$.
Their fully polynomial approximation scheme assumes a pure equilibrium exists and the elasticities in this interval stay a fixed distance above one.
Continuous contests also have a mixed-equilibrium literature.
\citet{baye1994} use finite strategy spaces to approximate equilibrium play in a continuous contest, and \citet{ewerhart2015} shows that a symmetric mixed equilibrium can have infinitely many mass points.
Here the finite menu specifies the investments a player can actually make.
We measure regret against every effort on that menu.

\paragraph{Large aggregative games.}
\citet{kearns2002} give algorithms for games in which each player has bounded influence on a summary of the action profile.
\citet{liu2023aggregative} obtain approximate pure equilibria in large games under continuity assumptions on payoffs as a function of the average action.
In a Tullock contest, a single rival can change a player's prize share from nearly one to nearly zero, however many other players there are.
Our algorithm uses the unit prize to bound the number of players who can each earn a given positive net payoff after costs are normalized.
This bound lets the algorithm fix many players at minimum-cost efforts while controlling their gains from deviation.

\paragraph{Anonymous games.}
In an anonymous game, each player's payoff depends on her own action and on how many other players choose each action, but not on which players do; payoff functions may differ across players.
A contest in which all players share one menu is an anonymous game whose actions are the efforts, since a player's prize depends only on her own effort and her rivals' total effort.
\citet{daskalakis2015anonymous} give a polynomial-time approximation scheme for anonymous games with a fixed number of actions.
Their algorithm uses structural properties of approximate equilibria to limit the strategies that must be considered.
In our contests, effort menus can grow with the input and differ across players.
We use the proportional prize rule to reduce the contest to a bounded set of players and efforts, then control deviation payoffs while reducing supports and rounding probabilities.
The resulting search applies to arbitrary menus and costs.

\paragraph{Computational hardness.}
Our hardness proof reduces from \textsc{Pure-Circuit}~\citep{deligkas2024pure}.
For games in which each payoff is an arbitrary tabulated function of own effort and total effort, two-player games already include all bimatrix games~\citep{corchon2021aggregative}, so the fixed-accuracy lower bound of \citet{rubinstein2016} applies under the exponential time hypothesis for $\PPAD$.
With the symmetrization of \citet{griesmer1963symmetric}, this lower bound and the $\PPAD$-hardness of \citet{chen2009settling} carry over to symmetric two-player games.
Two-player Tullock contests, in contrast, are strategically equivalent to constant-sum games.

\subsection{Organization}\label{sec:organization}
\Cref{sec:model} defines the model and the equilibrium notions.
\Cref{sec:approx} presents our approximation schemes and an exact algorithm for integer ranges.
\Cref{sec:complexity} establishes $\PPAD$-completeness and compares Tullock contests with tabulated aggregative games.
Complete proofs of all results stated without proof in the main text are in the appendices.

\section{Preliminaries}\label{sec:model}

\subsection{The general contest model}
There are $n\ge1$ players, indexed by $[n]$, competing for a single prize of common value $V\in\Q_{>0}$.
Player $i$ chooses an effort $x_i$ from a nonempty finite menu $A_i\subseteq\Q_{\ge0}$ and pays $c_i(x_i)$ regardless of who wins, where $c_i:A_i\to\Q$ is an arbitrary cost function on her effort menu.
Menus may differ across players, may have gaps, and need not contain zero; costs may be negative.
Let $A=\prod_i A_i$ be the set of pure action profiles and $T(\bx)=\sum_i x_i$ the total effort.
Player $i$ wins with probability
\begin{equation}\label{eq:model:allocation}
 \pi_i:A\longrightarrow[0,1]\cap\Q,\qquad
 \pi_i(\bx)=
 \begin{cases}x_i/T(\bx),&T(\bx)>0,\\1/n,&T(\bx)=0.\end{cases}
\end{equation}
The prize shares sum to one at every profile; if all efforts are zero, the players share the prize equally.
Player $i$'s net utility is
\begin{equation}\label{eq:model:utility}
 u_i:A\longrightarrow\Q,\qquad
 u_i(\bx)=V\pi_i(\bx)-c_i(x_i).
\end{equation}
Dividing utilities by $V$ replaces the prize value by one and costs by $c_i/V$, while preserving exact equilibria.
We therefore assume $V=1$ without loss of generality and use $c_i$ for the rescaled cost function.
Under either approximation notion below, error $\eps$ in these units corresponds to error $V\eps$ before rescaling.

We write a contest instance as the tuple $\mathcal I=\bigl(n,(A_i,c_i)_{i\in[n]}\bigr)$ and call this the \emph{general model}.
Its input is explicit: it lists every menu $A_i$ and the cost $c_i(a)$ of every effort $a\in A_i$, with all numbers in binary.
We denote by $N$ the binary encoding length of $\mathcal I$, and let $M=\sum_i|A_i|$ be the total number of menu entries.

We assume an accuracy parameter $\eps\in(0,1]$ with encoding length $B_\eps$, so $\mathcal N=N+B_\eps$ is the total input length.
A \emph{polynomial-time approximation scheme} (PTAS) computes an $\eps$-approximate equilibrium in time polynomial in $\mathcal N$ for every fixed $\eps$; the degree of the polynomial may grow with $1/\eps$.
An \emph{efficient} PTAS (EPTAS) runs in time $f(1/\eps)\mathcal N^c$, where $f$ is computable and $c$ is a constant independent of $\eps$.
A \emph{fully polynomial-time approximation scheme} (FPTAS) has running time polynomial in both $\mathcal N$ and $1/\eps$.

\paragraph{Cost normalization.}
Subtracting $\underline c_i=\min_{a\in A_i}c_i(a)$ from all of player $i$'s costs increases each of her payoffs by the same constant and preserves every deviation gain.
After this shift all costs are nonnegative and each player has an effort of cost zero, which we assume without loss of generality.

\paragraph{Logit--Tullock contests.}
Our model captures finite Logit--Tullock contests by the change of variables $x_i=h_i(e_i)$, where $h_i(e_i)\ge0$ is the impact of player $i$'s effort $e_i$.
The success probability $h_i(e_i)/\sum_j h_j(e_j)$ then becomes $\pi_i(\bx)$, with the same equal-sharing rule when all impacts vanish.
For example, the standard Tullock success function $e_i^r/\sum_je_j^r$ with exponent $r>0$ corresponds to $h_i(e)=e^r$.
Each transformed effort receives the minimum cost of an original action with that impact.
Mapping a profile of the transformed contest back, by playing for each impact an original action of minimum cost, preserves both approximation guarantees: every supported original action earns the payoff of its transformed effort, and every original deviation earns at most the transformed payoff of its impact.
The running-time guarantee applies when the transformed menus and costs are supplied in the input format defined above.

\subsection{Independent strategies and equilibrium notions}
A mixed profile $\bp=(p_i)_{i\in[n]}$ assigns each player a probability distribution $p_i$ on $A_i$.
Players draw their efforts independently; $\bp_{-i}$ denotes the rivals' strategies.
For an effort $a\in A_i$, player $i$'s expected prize share and net utility are
\begin{align*}
 V_i(a;\bp_{-i})&=\E_{X_{-i}\sim\otimes_{j\ne i}p_j}
                         \pi_i(a,X_{-i}),\\
 U_i(a;\bp_{-i})&=V_i(a;\bp_{-i})-c_i(a).
\end{align*}
Her expected net utility under $\bp$ is
\[
 U_i(\bp)=\sum_{a\in A_i}p_i(a)U_i(a;\bp_{-i}).
\]

\begin{definition}[Approximate Nash equilibrium and well-supported Nash equilibrium]
For $0<\eps\le1$, a profile $\bp$ is an \emph{$\eps$-approximate Nash equilibrium} ($\eps$-NE) if, for every player $i$,
\[
 \Reg_i(\bp):=\max_{a\in A_i}U_i(a;\bp_{-i})-U_i(\bp)\le\eps.
\]
It is an \emph{$\eps$-well-supported Nash equilibrium} ($\eps$-WSNE) if, for every player $i$,
\[
 U_i(a;\bp_{-i})-U_i(b;\bp_{-i})\le\eps
 \quad\text{for every }a\in A_i, b\in\supp(p_i),
\]
where $\supp(p_i)=\{b\in A_i:p_i(b)>0\}$.
\end{definition}
At error zero both conditions characterize exact Nash equilibrium.
An $\eps$-NE bounds the average payoff gap under each player's strategy, whereas an $\eps$-WSNE bounds the gap for every effort played with positive probability.
Since a player's expected payoff is an average over her supported efforts, every $\eps$-WSNE is an $\eps$-NE.
We use the following observation to replace an approximate WSNE with a more compact one while controlling the loss in approximation quality.

\begin{restatable}[Support-preserving payoff transfer]{lemma}{payoffTransferLemma}\label{lem:prelim:transfer}
Suppose $\supp(q_i)\subseteq\supp(p_i)$ for every $i$ and $|U_i(a;\bp_{-i})-U_i(a;\bq_{-i})|\le\delta$ for every player $i$ and every effort $a\in A_i$.
If $\bp$ is a $\rho$-WSNE, then $\bq$ is a $(\rho+2\delta)$-WSNE.
\end{restatable}
\noindent The proof is in Appendix~\ref{app:preliminaries}.

\section{Approximation schemes for discrete Tullock contests}\label{sec:approx}

\begin{restatable}[EPTAS for discrete Tullock contests]{theorem}{contestEptasTheorem}
\label{thm:approx:eptas}
Given a contest instance $\mathcal I$ and accuracy $0<\eps\le1$, an $\eps$-WSNE can be computed deterministically in time
\[
 \exp(O(\eps^{-1}\log(2+\eps^{-1})))\mathcal N^3.
\]
The returned profile is also an $\eps$-NE.
\end{restatable}
\noindent The proof is in Appendix~\ref{app:proof:wsne}.

\paragraph{Proof overview.}
As outlined in the introduction, \cref{alg:eptas} searches exhaustively over profiles whose description size depends only on $\eps$, so the main task is to show that some $\eps$-WSNE is among them.
The existence proof has three steps.
First, we round costs and retain $O(1/\eps^2)$ players whose strategies must be determined; every other player uses her smallest remaining effort, which has cost zero.
An exact equilibrium of this rounded core, which exists because the core is a finite game, is an approximate equilibrium of the original contest (\cref{sec:approx:core}).
Second, we reduce supports to $O(1/\eps)$ efforts beyond one per player, while keeping every deviation payoff close and preserving the total expected rounded cost.
Third, we round all probabilities to a common grid.
The resulting profile lies in a set of candidates whose size depends only on $\eps$, so the algorithm can enumerate this set and test every original deviation of each candidate (\cref{sec:approx:wsne}).

\begin{algorithm}[t]
\caption{Approximation scheme for an $\eps$-WSNE}\label{alg:eptas}
\KwIn{a contest instance $\mathcal I$ and an accuracy $0<\eps\le1$}
\KwOut{an $\eps$-WSNE of $\mathcal I$}
Normalize costs so that $\min_{a\in A_i}c_i(a)=0$ for every player $i$\;
Discard efforts of cost at least one and efforts for which a larger effort costs weakly less; let $b_i$ be player $i$'s smallest remaining effort\;
$m\gets\lceil3/\eps\rceil$, $D\gets65000m+1$, $Q\gets4m$\;
Build the rounded menus $F_i$, the cost core $C$ and the defaults $f_i$ (\cref{sec:approx:core})\;
\ForEach(\tcp*[h]{core players who may leave $f_i$}){set $P\subseteq C$ with $|P|\le D+m$}{
  \ForEach{choice of supports $\mathcal S_i\subseteq F_i$ for $i\in P$ with $\sum_{i\in P}(|\mathcal S_i|-1)\le D$}{
    \ForEach{choice of probabilities on each $\mathcal S_i$ that are positive multiples of $1/Q$}{
      Let $\bq$ be the profile in which each $i\in P$ uses these probabilities, each $i\in C\setminus P$ plays $f_i$, and each $i\notin C$ plays $b_i$\;
      \If{$U_i(a;\bq_{-i})-U_i(s;\bq_{-i})\le3/m$ for every player $i$, every $s\in\supp(q_i)$ and every $a\in A_i$, under the original costs}{
        \Return $\bq$\;
      }
    }
  }
}
\end{algorithm}

\subsection{Reduction to a small contest}\label{sec:approx:core}

Let $b_i$ be player $i$'s largest zero-cost effort, using the cost normalization from \cref{sec:model}.
This effort guarantees nonnegative utility, whereas an effort of cost at least one yields utility at most zero even if it wins the whole prize.
We can therefore discard all efforts of cost at least one.
We can also discard any effort for which a larger one costs weakly less, since a larger effort always earns at least as large a share.
The remaining costs lie in $[0,1)$ and increase strictly with effort, and $b_i$ is player $i$'s smallest remaining effort.
These deletions only shape the search; the final test in \cref{alg:eptas} compares against every effort on the original menus.

For an integer $m\ge1$, partition the cost interval $[0,1)$ into $m$ bins of width $1/m$, common to all players.
Round each cost down to the lower endpoint of its bin, writing $g_i(a)=\lfloor mc_i(a)\rfloor/m$.
For each player and each bin containing at least one of her efforts, retain her largest such effort as her representative.
These representatives form a menu $F_i$ of at most $m$ efforts.
In each bin, select the $m+1$ players with the largest representative efforts, taking all if fewer are present and breaking ties arbitrarily.
The union $C$ of the selected players is the \emph{cost core}, with $|C|\le m(m+1)$.
In a profile of the \emph{rounded core}, each player $i\in C$ chooses independently from her menu $F_i$ and pays the rounded cost.
Payoffs include the efforts of all players outside $C$, each fixed at her effort $b_i$.

For core players we write $f_i$ for the representative in the zero-cost bin.
Its original cost can be positive but is strictly below $1/m$.
We call $f_i$ the \emph{default} of a core player and $b_i$ the default of a player outside the core.
Players outside the core are fixed at $b_i$ rather than at their zero-bin representative because $b_i$ has original cost exactly zero, so the comparison in the following lemma needs no cost correction for them.

\Needspace{3\baselineskip}
\begin{restatable}[Cost core]{lemma}{costCoreLemma}\label{lem:approx:core}
Let $\bp^0$ extend an exact Nash equilibrium of the rounded core by assigning $b_i$ to every player outside $C$.
Then $\bp^0$ is a $(1/m)$-WSNE of the original contest, and the core players' total expected rounded cost is at most one.
\end{restatable}
\noindent Intuitively, core players lose less than $1/m$ because their costs were rounded by less than $1/m$.
For an excluded player, suppose she could gain $\gamma>0$ by switching to a higher effort.
We may assume this effort survived preprocessing, since a discarded effort never earns more than a retained one.
In its cost bin, each of the $m+1$ selected players can choose an effort at least as large.
The payoff comparison in Appendix~\ref{app:proof:core} shows that each of their equilibrium payoffs in the rounded core is at least $\gamma$.
These payoffs sum to at most the unit prize, so $(m+1)\gamma\le1$.

\subsection{Sparse approximate equilibria and the search}\label{sec:approx:wsne}
Set $m=\lceil3/\eps\rceil$.
Starting from $\bp^0$ in \cref{lem:approx:core}, we reduce supports to obtain $\bp^1$ and then round the probabilities of $\bp^1$ to obtain $\bp^2$.
Both transformations below keep the original costs fixed and introduce no new supported efforts.
By \cref{lem:prelim:transfer}, a uniform prize error of $\delta$ therefore adds at most $2\delta$ to the WSNE error.

\paragraph{Reducing supports.}
A deviation payoff depends on the whole distribution of the rivals' total effort.
Fix a player $i$ and let $S=\sum_{j\ne i}X_j$ be the random total effort of her rivals.
Since $a/(a+s)=\int_0^\infty ae^{-(a+s)t}\,dt$ for $a>0$ and $s\ge0$, taking expectations over $S$ gives
\[
 V_i(a;\bp_{-i})=\E\!\left[\frac{a}{a+S}\right]
 =\int_0^\infty ae^{-at}\,\E[e^{-tS}]\,dt.
\]
By independence, the expectation inside the integral factors as
\[
 L_i(t)=\E[e^{-tS}]=\prod_{j\ne i}\E[e^{-tX_j}].
\]
The integral gives the expected prize for every positive effort $a$ as a weighted average of $L_i(t)$.
A uniform error bound for $L_i$ therefore applies to all those expected prizes.
It also controls the prize for effort zero, which by the equal-sharing rule equals
\[
 \frac{\Pr[S=0]}{n}=\frac{1}{n}\lim_{t\to\infty}L_i(t).
\]

The following lemma redistributes probability among fewer efforts while keeping all these expected prizes close and preserving total expected rounded cost.
Write
\[
 E(\bp)=\sum_i\bigl(|\supp(p_i)|-1\bigr)
\]
for the number of supported efforts beyond one per player.
We use this quantity to bound the number of candidates and joint outcomes in the search.
\begin{restatable}[Support reconstruction]{lemma}{supportReconstructionLemma}\label{lem:approx:transport}
Let $\bp^0$ be any profile in which each core player $i$ uses only efforts in $F_i$ and each player outside the core plays $b_i$ with probability one.
For $0<\eta\le1/100$, there is a profile $\bp^1$ that preserves the core players' total expected rounded cost under $\bp^0$ and satisfies
\[
 \supp(p_i^1)\subseteq\supp(p_i^0)\quad\text{for every }i,\qquad E(\bp^1)\le650/\eta.
\]
For every effort on each player's original menu, the expected prize from choosing that effort changes by at most $6\eta$.
If $\bp^0$ is a $\rho$-WSNE of the original contest, then $\bp^1$ is a $(\rho+12\eta)$-WSNE of that contest.
\end{restatable}
\noindent The support bound depends only on $\eta$, regardless of the number of players, their menus or the profile $\bp^0$. In particular, $\bp^0$ need not be an equilibrium.
Intuitively, each transform $\ell_j(t)=\E[e^{-tX_j}]$ is linear in player $j$'s probabilities, while each $L_i$ is a product of such transforms.
By monotonicity, each product can be approximated by controlling its values at $O(1/\eta)$ sample points.
Exploiting the common product structure, we show that a single set of $O(1/\eta)$ sample points suffices simultaneously for all players, independently of their number.
At these values we impose linear constraints on the transforms that keep every product $L_i$ close to its original value.
We add one equation that preserves the total expected rounded cost and take $\bp^1$ to be a vertex of the resulting polytope.
At a vertex, the number of supported efforts beyond one per player is at most the number of binding constraints other than the normalizations, which is $O(1/\eta)$.
The proof is in Appendix~\ref{app:proof:transport}.

\paragraph{Rounding probabilities.}
To obtain a finite search space, we round the probabilities of the sparse profile $\bp^1$ from \cref{lem:approx:transport} to a common grid.
\begin{restatable}[Collective rounding]{lemma}{collectiveRoundingLemma}\label{lem:approx:rounding}
For any mixed profile $\bp^1$ and integer $Q\ge1$, there is a mixed profile $\bp^2$ with $\supp(p_i^2)\subseteq\supp(p_i^1)$ for every player and all probabilities multiples of $1/Q$.
Each player's effort CDF and the sum of these CDFs change by less than $1/Q$ uniformly.
Every pure-deviation prize changes by at most $2/Q$.
Consequently, if $\bp^1$ is a $\rho$-WSNE, then $\bp^2$ is a $(\rho+4/Q)$-WSNE.
\end{restatable}
\noindent Intuitively, at any effort threshold, the sum of the players' cumulative distribution functions (CDFs) is the expected number of players choosing effort at most that threshold.
Rounding each player separately could let the errors in this count add up over many players.
We therefore round all probabilities at once, so that at every threshold both each player's CDF and the sum of all players' CDFs change by less than $1/Q$.
Such a rounding exists by a network-flow argument: the original probabilities define a fractional flow in a network whose arcs carry both kinds of cumulative sums, and the integrality theorem for network flows yields an integral flow with the same bounds~\citep{knuth1995rounding}.
The proof is in Appendix~\ref{app:proof:rounding}.

\paragraph{Constructing a sparse profile.}
Take the extended equilibrium $\bp^0$ from \cref{lem:approx:core}.
It is a $(1/m)$-WSNE of the original contest and has total expected rounded cost at most one.
Apply \cref{lem:approx:transport} to $\bp^0$ with $\eta=1/(100m)$.
The resulting profile $\bp^1$ has at most $650/\eta=65000m<D$ supported efforts beyond one per player, where $D=65000m+1$ as in \cref{alg:eptas}, so at most $D$ players mix.
The remaining core players are pure.
Each one not playing $f_i$ plays an effort of rounded cost at least $1/m$; since the total expected rounded cost is still at most one, there are at most $m$ such players.
Hence at most $D+m$ core players differ from their defaults.

Apply \cref{lem:approx:rounding} to $\bp^1$ with $Q=4m$.
The resulting profile $\bp^2$ has WSNE error at most
\[
 \frac1m+12\eta+\frac4Q<\frac3m\le\eps.
\]
Since $\supp(p_i^2)\subseteq\supp(p_i^1)\subseteq\supp(p_i^0)$ for every $i$, we have $E(\bp^2)\le E(\bp^1)<D$, and at most $D+m$ core players still differ from their defaults.
The exact core equilibrium serves only to show that the search below contains a suitable candidate; the algorithm never computes it.

\paragraph{Finding the profile.}
The profile $\bp^2$ is one of the candidates that \cref{alg:eptas} enumerates: take $P$ to be the core players who differ from their defaults, with their supports and probabilities in that profile.
The algorithm returns the first candidate that passes its test.
The test compares every supported effort with every effort on its player's original menu under the original costs, so the returned profile is a $(3/m)$-WSNE, hence an $\eps$-WSNE.

The running time is the number of candidates times the cost of testing one.
Since $|P|\le D+m$ and there are at most $D$ supported efforts beyond one per player, a candidate is specified by at most $2D+m$ triples $(i,a,k)$, each identifying a player $i\in C$, an effort $a\in F_i$ and its probability $k/Q$.
Each triple admits at most $|C|mQ$ choices.
Allowing one additional choice for an unused position and recalling that $|C|=O(m^2)$ and $D,Q=O(m)$, the total number of candidates is at most
\[
 (1+|C|mQ)^{2D+m}
 =\bigl(O(m^4)\bigr)^{O(m)}
 =\exp(O(m\log(m+1))).
\]

Testing a candidate requires computing the expected utility of every original effort of every player.
Only randomizing players contribute to the number of joint outcomes.
Since a support of size $s$ contributes a factor $s\le2^{s-1}$, each expected utility is a sum over at most $2^D$ joint outcomes.
Accounting for the bit complexity of exact rational arithmetic, evaluating and comparing these utilities takes $\exp(O(m))\mathcal N^2$ bit operations per effort, since $D=O(m)$ (Appendix~\ref{app:proof:wsne}).
As there are $M\le N$ efforts in total, testing one candidate takes $\exp(O(m))\mathcal N^3$ bit operations.

Multiplying by the number of candidates gives a total running time of
\[
 \exp(O(m\log(m+1)))\,\mathcal N^3
\]
bit operations, which is the bound of \cref{thm:approx:eptas} since $m=O(1/\eps)$.

\subsection{Identical contestants}\label{sec:approx:identical}
When all players have the same menu and the same cost table, the dependence on $1/\eps$ can be made polynomial.

\begin{restatable}[FPTAS for identical contestants]{theorem}{identicalFptasTheorem}
\label{thm:identical-fptas}
Suppose all players have the same menu and the same cost table.
Given such a contest instance $\mathcal I$ and accuracy $0<\eps\le1$, a symmetric $\eps$-WSNE, in which all players use the same mixed strategy, can be computed deterministically in time polynomial in $\mathcal N$ and $1/\eps$.
\end{restatable}
\noindent The number of players is part of the input, and the common costs are arbitrary.

\paragraph{Why identical contestants are easy.}
Write $c$ for the common cost function.
Suppose every player uses the same mixed strategy $p$ on the common menu, and write $V_a(p)=V_i(a;p,\ldots,p)$ for the expected prize from effort $a$ against $d=n-1$ rivals who all use $p$; by symmetry it does not depend on $i$.
Since prize shares sum to one, each player's expected prize is exactly $1/n$, so her expected payoff is $1/n-\sum_ap(a)c(a)$, which is linear in $p$.
For $a>0$,
\[
 V_a(p)=\int_0^\infty ae^{-at}\Bigl(\sum_xp(x)e^{-tx}\Bigr)^{d}\,dt,
\]
and $V_0(p)=p(0)^{d}/n$ if zero is on the menu.
Both are convex in $p$, because the inner sum is linear in $p$ and $u\mapsto u^{d}$ is convex on $[0,1]$.
The regret of the symmetric profile,
\[
 G(p)=\max_a\bigl(V_a(p)-c(a)\bigr)-\frac1n+\sum_ap(a)c(a),
\]
is a maximum of convex functions minus the linear payoff of the profile itself, and hence a convex function on the simplex.
Its minimum is zero, attained at a symmetric equilibrium, which exists by Kakutani's fixed-point theorem applied to best responses against $d$ rivals who all use the same mixed strategy.
The algorithm minimizes $G$ by a projected subgradient method, with payoffs and subgradients estimated by a dynamic program over discretized rival totals.
It then removes low-probability efforts to pass from an approximate to a well-supported equilibrium.
The proof is in Appendix~\ref{app:proof:identical}.

\paragraph{Regret with heterogeneous players.}
The analogous function for heterogeneous players, the total regret $\sum_i\Reg_i$, need not be convex, and it can have local minima that are not equilibria.
Consider three players with the common menu $\{1,2\}$, cost zero for effort one, and costs $35/240$, $41/240$ and $38/240$ for effort two.
At the pure profile $(1,2,1)$ the unique best replies are $(2,1,1)$, and the total regret $\sum_i\Reg_i$ equals $2/240$.
These best replies persist in a neighborhood, where total regret is multilinear, and its derivative in each inward direction is strictly positive.
The profile is thus a strict local minimum of total regret, although total regret vanishes at every equilibrium.
With heterogeneous costs, local descent on regret can therefore stall.

\subsection{Full integer ranges}\label{sec:convex}

In the integer-range model, player $i$ chooses from $\{0,1,\ldots,B_i\}$ with $B_i$ given in binary.
Let $W=\sum_i B_i$, $B_{\max}=\max_i B_i$, and let $L$ bound the bit lengths of the numerators and denominators of the cost values.

\begin{restatable}[Exact equilibria for integer ranges]{theorem}{integerRangeTheorem}\label{thm:intervals:main}
In the integer-range model with convex nondecreasing costs, there is an exact Nash equilibrium with rational probabilities in which at most two players randomize, each between two consecutive integers.
Such an equilibrium can be computed with
\[
 O\bigl(n(L+\log(W+1))\log(B_{\max}+1)\bigr)
\]
cost queries and in time polynomial in $n$, $L$ and $\log(W+1)$.
When the costs are given by descriptions that can be evaluated exactly in polynomial time, the running time is polynomial in the input length.
\end{restatable}

\paragraph{Equilibrium structure and computation.}
Against fixed efforts of her rivals, a player's marginal benefit from additional effort is nonincreasing, while convexity implies that her marginal cost is nondecreasing.
Hence, it suffices to check deviations by one unit in either direction.

For a conjectured total effort $t\ge1$, we ask how much player $i$ must contribute to have no incentive to invest another unit.
If she contributes $k<B_i$, her rivals together contribute $t-k$.
Holding their efforts fixed, increasing her effort by one raises the total to $t+1$ and changes her prize share by
\[
 \frac{k+1}{t+1}-\frac{k}{t}=\frac{t-k}{t(t+1)}.
\]
At fixed $t$, this benefit decreases with $k$, while the additional cost $c_i(k+1)-c_i(k)$ is nondecreasing.
Let $\lambda_i(t)$ be the smallest $k$ at which the cost equals or exceeds the benefit, or $B_i$ if every increase is profitable.
Binary search finds this threshold.

In any pure equilibrium with total effort $t$, each player $i$ must contribute at least $\lambda_i(t)$.
Write $\Lambda(t)=\sum_i\lambda_i(t)$.
If $\Lambda(t)>t$, the total cannot meet all players' minimum contributions, so someone must want to increase her effort.
After handling totals zero and one separately, we use a second binary search to find a critical total $T$ with
\[
 \Lambda(T-1)>T-1,\qquad \Lambda(T)\le T.
\]
We need no monotonicity of $\Lambda(t)-t$.
At each step we keep an interval on which this difference is positive at the left endpoint and nonpositive at the right.

At total $T$, it suffices to assign each player an effort $\lambda_i(T)\le x_i\le\lambda_i(T-1)$.
The lower bound rules out a profitable increase.
The upper bound rules out a profitable decrease. If player $i$ reduced her effort by one, she would contribute $x_i-1<\lambda_i(T-1)$ at total $T-1$ and would strictly prefer to restore that unit.
The lower bounds sum to at most $T$ and the upper bounds to at least $T$.
If every interval is nonempty, we can therefore start at the lower bounds and distribute the remaining units one at a time until the total reaches $T$.

The key observation is that a player's interval can be empty only if her lower bound exceeds half of the critical total.
Since the lower bounds sum to at most this total, at most one player can have an empty interval.
In this case, we allow her to randomize between two consecutive efforts.
We choose her mixing probability so that all but at most one of her rivals can play pure best responses.
The remaining rival can then randomize between two consecutive efforts to make the first player indifferent.

The proof is in Appendix~\ref{app:intervals}, which also shows why gaps in the effort menus matter (\cref{ex:intervals:gaps}).

\section{Complexity of equilibrium approximation}\label{sec:complexity}

\Cref{sec:approx} gives polynomial-time computation for every fixed accuracy.
We now show that computing an equilibrium at inverse-polynomial accuracy is $\PPAD$-hard when the number of contestants is part of the input.
We then consider whether the EPTAS extends to aggregative games with arbitrary payoff tables.

\subsection{Inverse-polynomial accuracy in Tullock contests}\label{sec:tullock-hardness}

We use polynomial-time search reductions and rational profiles of polynomial encoding length.
The polynomial-time test in Appendix~\ref{app:membership} accepts all such profiles with error at most $\eps/2$ and certifies error at most $\eps$.

\begin{restatable}[Completeness for discrete Tullock contests]{theorem}{tullockHardnessTheorem}
\label{thm:tullock-hardness}
In the general model, computing a $(1/N)$-NE and computing a $(1/N)$-WSNE are both $\PPAD$-complete.
This holds even when efforts are positive integers and each player's costs increase strictly from zero at her smallest effort.
\end{restatable}

At this accuracy, $1/\eps=N$, so an FPTAS would run in polynomial time.
Since every $\eps$-WSNE is an $\eps$-NE, the hardness also applies to the well-supported guarantee, and neither guarantee admits an FPTAS unless every $\PPAD$ problem can be solved in polynomial time.
The reduction uses players with different menus and costs, and this is necessary: for identical players, \cref{thm:identical-fptas} gives an FPTAS.

\paragraph{Convex costs.}
Our reduction relies on a drop in one player's marginal cost (Appendix~\ref{app:hardness:proof}).
For convex costs, Appendix~\ref{app:convex-qp} gives a deterministic quasipolynomial-time algorithm at error $1/N$ even when menus and costs differ across players.
This includes linear costs $c_i(x)=\kappa_i x$ with player-specific prices.
Under the exponential time hypothesis for $\PPAD$ (ETH for $\PPAD$)~\citep[Hypothesis~1]{rubinstein2016}, this rules out $\PPAD$-hardness for either problem in \cref{thm:tullock-hardness} under convex costs.

\begin{restatable}[Membership in \texorpdfstring{$\PPAD$}{PPAD}]{proposition}{tullockMembershipProposition}
\label{prop:tullock-membership}
Given explicit menus, arbitrary rational costs and a rational $0<\eps\le1$ in binary, computing an $\eps$-WSNE and computing an $\eps$-NE are both in $\PPAD$.
\end{restatable}

\noindent We group outcomes by maximum effort to estimate expected prizes, then apply the weak fixed-point theorem of \citet{etessami2010} (Appendix~\ref{app:membership}).

\paragraph{Hardness.}
We reduce from \textsc{Pure-Circuit} with NOR and PURIFY gates \citep[Corollary~2.2]{deligkas2024pure}.
An instance is a circuit, possibly with cycles, whose wires take values in $\{0,1,\bot\}$, and a solution is an assignment that satisfies every gate.
The reduction has three steps (Appendix~\ref{app:hardness}).

First, a contest simulates a structured symmetric matrix game (\cref{lem:hardness:contest-matrix}).
Each contestant has a base effort and can pay to choose a higher effort, and the matrix game's mixed strategy is read from the probabilities of these higher efforts.
We add a player, the guard, whose higher effort wins almost the entire prize.
The guard has an incentive to play this effort if the other contestants leave their bases too often.
Against a guard who always plays high, those contestants prefer their bases.
At an approximate equilibrium, these incentives keep high efforts rare.
Independence then makes the probability that two rivals both play high small enough to control the error from ignoring such outcomes, and the remaining payoff comparisons are those of the matrix game.

Second, such matrix games can force prescribed total probabilities at an ordered sequence of effort levels, while payoff comparisons decide how players split each total (\cref{lem:hardness:site-totals}).

Third, we choose the levels and players so that these splits implement the gates: the total probability with which a designated player leaves her base decodes to the value of a wire.
Appendix~\ref{app:hardness} bounds the error in this decoding.

\paragraph{Accuracy and padding.}
Before padding, the construction shows that computing an $n^{-k}$-NE is $\PPAD$-hard for a fixed constant $k$, where $n$ is the number of players.
The accuracy $1/N$ in \cref{thm:tullock-hardness} then follows because multiplying all efforts by a common power of two preserves every payoff while increasing the input length (Appendix~\ref{app:hardness:proof}).
The same padding gives hardness at every fixed inverse-power tolerance $N^{-\alpha}$, $\alpha>0$ (Appendix~\ref{app:hardness:accuracy}).
Padding leaves the game unchanged, so the substantive requirement is accuracy that is inverse polynomial in the number of players.

\subsection{Tabulated aggregative games}\label{sec:aggregative-separation}

We next examine whether the approximation scheme extends to arbitrary payoffs depending on own effort and total effort.

\begin{definition}[Tabulated aggregative game]\label{def:aggregative-game}
Player $i$ has a nonempty finite menu $A_i\subseteq\Q_{\ge0}$.
At a pure profile $\bx$ with total $T(\bx)=\sum_jx_j$, her utility is $\phi_i(x_i,T(\bx))$, where $\phi_i$ takes rational values.
The input lists the menus, a set $\mathcal T$ containing every possible total, and the value $\phi_i(a,t)$ for every player $i$ and every pair $(a,t)\in A_i\times\mathcal T$; all of these count toward the input length $N$.
Mixed strategies are independent, and we use the equilibrium notions of \cref{sec:model}.
\end{definition}

Every Tullock contest is such a game, with $\phi_i(a,t)=a/t-c_i(a)$ for $t>0$ and $\phi_i(0,0)=1/n-c_i(0)$, although its table can be much longer than the contest's own input.

Under ETH for $\PPAD$ as in \cref{sec:tullock-hardness}, there is a constant $\eps_0>0$ such that computing an $\eps_0$-NE of a bimatrix game requires superpolynomial time~\citep[Theorem~I.2]{rubinstein2016}.

With two players, own effort and total effort determine the rival's effort, so every two-player game can be written as a tabulated aggregative game~\citep[Section~2]{corchon2021aggregative}.
Combined with the lower bound of \citet{rubinstein2016}, this gives the following corollary.

\begin{restatable}[No PTAS for tabulated aggregative games]{corollary}{aggregativeNoPtasCorollary}
\label{prop:aggregative-no-eptas}
Assuming ETH for $\PPAD$, tabulated aggregative games admit no deterministic PTAS, and hence no EPTAS, for computing an $\eps$-NE.
This holds even with two players and utilities in $[0,1]$.
The same conclusion holds for computing an $\eps$-WSNE.
\end{restatable}
\noindent Intuitively, a bimatrix game becomes a two-player tabulated aggregative game by indexing each player's payoff by her own action and the sum of the two actions.
This preserves every payoff, so a PTAS for tabulated aggregative games would be a PTAS for bimatrix games.
The proof is in Appendix~\ref{app:aggregative}.

\paragraph{Symmetric games.}
The FPTAS of \cref{thm:identical-fptas} uses that the players are identical.
In tabulated aggregative games, identical players do not make the problem easier, even with two players.

\begin{restatable}[Symmetric aggregative games]{proposition}{symmetricAggregativeProposition}
\label{prop:symmetric-aggregative}
Restrict tabulated aggregative games to two players with the same menu, the same payoff table $\phi_1=\phi_2$ and utilities in $[0,1]$.
Computing an $\eps$-NE of such a game, symmetric or not, is $\PPAD$-hard for $\eps=1/N$ and, assuming ETH for $\PPAD$, admits no deterministic PTAS.
Both conclusions also hold for $\eps$-WSNE and for symmetric equilibria.
\end{restatable}
\noindent The proof embeds a bimatrix game $(A,B)$ into a symmetric game by the symmetrization of \citet{griesmer1963symmetric}: both players choose either a row of $A$ or a column of $B$, and the payoff matrix has $A$ and $B^\top$ in its two off-diagonal blocks.
After payoffs are shifted into $[1/2,1]$, the two players of any approximate equilibrium of the symmetric game put substantial mass on different blocks, and normalizing these blocks yields an approximate equilibrium of $(A,B)$ with a constant-factor loss in accuracy.
The hardness results of \citet{chen2009settling} and \citet{rubinstein2016} then give both conclusions.
The proof is in Appendix~\ref{app:aggregative}.

Both embeddings rely on arbitrary payoff tables.
Two-player Tullock contests, in contrast, are easy.

\begin{proposition}[Two-player contests]\label{prop:two-player-lp}
An exact Nash equilibrium of a two-player contest instance can be computed in polynomial time.
\end{proposition}

\begin{proof}
In a two-player Tullock contest, the two prize shares sum to one, and costs are separable.
The transformed payoffs
\[
 w_1(a,b)=\pi_1(a,b)-c_1(a)+c_2(b),\qquad w_2(a,b)=1-w_1(a,b)
\]
differ from each player's original payoff only by the opponent's cost.
All unilateral payoff differences are preserved, so the constant-sum game has the same equilibria.
Linear programming thus gives an exact equilibrium in polynomial time.
\end{proof}

\paragraph{What the prize rule provides.}
\Cref{thm:identical-fptas} and \cref{prop:symmetric-aggregative,prop:two-player-lp} isolate the property that our algorithms use.
In a symmetric two-player aggregative game with payoff matrix $S_{ab}=\phi(a,a+b)$, the regret of a common strategy $p$ is $\max_a(Sp)_a-p^\top Sp$.
The quadratic term need not be concave, so this regret need not be convex, and \cref{prop:symmetric-aggregative} shows that the problem is as hard as for general bimatrix games.
In a Tullock contest, prize shares sum to one.
With identical players this makes each player's expected payoff under a common strategy equal to $1/n$ minus a linear cost, so the regret is convex (\cref{thm:identical-fptas}).
With two players it makes the contest constant-sum (\cref{prop:two-player-lp}).

\section{Conclusion and open questions}\label{sec:open}
Our results give a positive picture for computing equilibria in applications that are modeled as discrete Tullock contests, such as reward schemes for reviews, fundraising raffles, or the hiring of experts in litigation.
For every fixed accuracy, an approximate equilibrium can be computed in time polynomial in the input size, even when players have different effort menus and arbitrary costs.
When all players share a menu and cost table, the dependence on the accuracy becomes polynomial as well, and with convex costs on full integer ranges an exact equilibrium can be computed.
The only obstacle we find is inverse-polynomial accuracy with heterogeneous players, where the problem is $\PPAD$-complete.
Under ETH for $\PPAD$, this hardness requires allowing nonconvex costs, since convex costs admit a quasipolynomial-time algorithm at error $1/N$ even for heterogeneous players (Appendix~\ref{app:convex-qp}).

These positive results rest on the proportional prize rule, and they separate Tullock contests from the broader class of aggregative games.
If payoffs may be arbitrary functions of own and total effort, the problem is already hard for two players, even identical ones: computing an approximate equilibrium is $\PPAD$-hard at inverse-polynomial accuracy and admits no PTAS under the exponential time hypothesis for $\PPAD$.
Two-player Tullock contests, in contrast, can be solved exactly by linear programming.
The fact that prize shares sum to one drives the reduction to a small contest, the convexity for identical players and the constant-sum structure for two players.

\section*{Acknowledgements}
This project has received funding from the European Research Council (ERC) under the European Union's Horizon Europe research and innovation programme (grant agreement No.~101198689).

We used ChatGPT and Codex to assist in developing the hardness reductions and approximation algorithms. We also used Codex to identify potential gaps in the proofs,
and draft and revise the manuscript.

\bibliographystyle{plainnat}
\bibliography{references}

@incollection{tullock1980,
  author = {Gordon Tullock},
  title = {Efficient Rent Seeking},
  booktitle = {Toward a Theory of the Rent-Seeking Society},
  editor = {James M. Buchanan and Robert D. Tollison and Gordon Tullock},
  publisher = {Texas A\&M University Press},
  pages = {97--112},
  year = {1980}
}

@article{skaperdas1996,
  author = {Stergios Skaperdas},
  title = {Contest Success Functions},
  journal = {Economic Theory},
  volume = {7},
  number = {2},
  pages = {283--290},
  year = {1996}
}

@book{konrad2009,
  author = {Kai A. Konrad},
  title = {Strategy and Dynamics in Contests},
  publisher = {Oxford University Press},
  year = {2009}
}

@article{baye2003strategic,
  author = {Michael R. Baye and Heidrun C. Hoppe},
  title = {The Strategic Equivalence of Rent-Seeking, Innovation, and Patent-Race Games},
  journal = {Games and Economic Behavior},
  volume = {44},
  number = {2},
  pages = {217--226},
  year = {2003},
  doi = {10.1016/S0899-8256(03)00027-7}
}

@article{garimidi2025tullock,
  author = {Pranav Garimidi and Michael Neuder and Tim Roughgarden},
  title = {{Tullock} Contests in the Wild: Applications in Blockchains},
  journal = {ACM SIGecom Exchanges},
  volume = {23},
  number = {1},
  pages = {24--34},
  year = {2025},
  doi = {10.1145/3821553.3821558}
}

@inproceedings{birmpas2022parallel,
  author = {Georgios Birmpas and Lyudmila Kovalchuk and Philip Lazos and Roman Oliynykov},
  title = {Parallel Contests for Crowdsourcing Reviews: Existence and Quality of Equilibria},
  booktitle = {Proceedings of the 4th ACM Conference on Advances in Financial Technologies (AFT)},
  pages = {268--280},
  year = {2022},
  doi = {10.1145/3558535.3559776}
}

@article{carpenter2017using,
  author = {Jeffrey Carpenter and Peter Hans Matthews},
  title = {Using Raffles to Fund Public Goods: Lessons from a Field Experiment},
  journal = {Journal of Public Economics},
  volume = {150},
  pages = {30--38},
  year = {2017},
  doi = {10.1016/j.jpubeco.2017.04.005}
}

@article{szidarovszky1997,
  author = {Ferenc Szidarovszky and Koji Okuguchi},
  title = {On the Existence and Uniqueness of Pure {Nash} Equilibrium in Rent-Seeking Games},
  journal = {Games and Economic Behavior},
  volume = {18},
  number = {1},
  pages = {135--140},
  year = {1997}
}

@article{cornes2005,
  author = {Richard Cornes and Roger Hartley},
  title = {Asymmetric Contests with General Technologies},
  journal = {Economic Theory},
  volume = {26},
  number = {4},
  pages = {923--946},
  year = {2005}
}

@article{baye1994,
  author = {Michael R. Baye and Dan Kovenock and Casper G. de Vries},
  title = {The Solution to the {Tullock} Rent-Seeking Game when {$R>2$}: Mixed-Strategy Equilibria and Mean Dissipation Rates},
  journal = {Public Choice},
  volume = {81},
  number = {3--4},
  pages = {363--380},
  year = {1994}
}

@article{ewerhart2015,
  author = {Christian Ewerhart},
  title = {Mixed Equilibria in {Tullock} Contests},
  journal = {Economic Theory},
  volume = {60},
  number = {1},
  pages = {59--71},
  year = {2015}
}

@inproceedings{he2026complexity,
  author = {Yu He and Fan Yao and Yang Yu and Xiaoyun Qiu and Minming Li and Haifeng Xu},
  title = {The Complexity of {Tullock} Contests},
  year = {2026},
  booktitle = {Proceedings of the 27th ACM Conference on Economics and Computation (EC)},
  note = {Full version: arXiv:2412.06444v4},
  url = {https://arxiv.org/abs/2412.06444v4}
}

@article{darimattiacci2020,
  author = {Giuseppe Dari-Mattiacci and Lewis A. Kornhauser},
  title = {Discrete Rent-Seeking Games with an Application to Evidence Production},
  journal = {Supreme Court Economic Review},
  volume = {28},
  pages = {285--321},
  year = {2020},
  doi = {10.1086/708123}
}

@article{bilo2025reviews,
  author = {Vittorio Bil{\`o} and Marios Mavronicolas and Paul G. Spirakis},
  title = {The Contest Game for Crowdsourcing Reviews},
  journal = {Theoretical Computer Science},
  volume = {1055},
  pages = {115516},
  year = {2025},
  doi = {10.1016/j.tcs.2025.115516}
}

@inproceedings{bilo2026mixed,
  author = {Vittorio Bil{\`o} and Marios Mavronicolas and Paul G. Spirakis and Daniel Windisch},
  title = {Mixed {Nash} Equilibria in Discrete {Tullock} Contests},
  booktitle = {Algorithmic Game Theory (SAGT 2025)},
  series = {Lecture Notes in Computer Science},
  volume = {15953},
  pages = {45--62},
  publisher = {Springer},
  year = {2026},
  doi = {10.1007/978-3-032-03639-1_3}
}

@article{corchon2021aggregative,
  author = {Luis C. Corch{\'o}n},
  title = {Aggregative Games},
  journal = {{SERIEs}},
  volume = {12},
  pages = {49--71},
  year = {2021},
  doi = {10.1007/s13209-021-00229-5}
}

@inproceedings{kearns2002,
  author = {Michael Kearns and Yishay Mansour},
  title = {Efficient {Nash} Computation in Large Population Games with Bounded Influence},
  booktitle = {Proceedings of the 18th Conference on Uncertainty in Artificial Intelligence (UAI)},
  pages = {259--266},
  publisher = {Morgan Kaufmann},
  year = {2002},
  url = {https://www.cis.upenn.edu/~mkearns/papers/summgames.pdf}
}

@article{liu2023aggregative,
  author = {Kang Liu and Nadia Oudjane and Cheng Wan},
  title = {Approximate {Nash} Equilibria in Large Nonconvex Aggregative Games},
  journal = {Mathematics of Operations Research},
  volume = {48},
  number = {3},
  pages = {1791--1809},
  year = {2023},
  doi = {10.1287/moor.2022.1321}
}

@article{daskalakis2015anonymous,
  author = {Constantinos Daskalakis and Christos H. Papadimitriou},
  title = {Approximate {Nash} Equilibria in Anonymous Games},
  journal = {Journal of Economic Theory},
  volume = {156},
  pages = {207--245},
  year = {2015},
  doi = {10.1016/j.jet.2014.02.002}
}

@article{knuth1995rounding,
  author = {Donald E. Knuth},
  title = {Two-Way Rounding},
  journal = {SIAM Journal on Discrete Mathematics},
  volume = {8},
  number = {2},
  pages = {281--290},
  year = {1995},
  doi = {10.1137/S0895480194264757}
}

@article{deligkas2024pure,
  author = {Argyrios Deligkas and John Fearnley and Alexandros Hollender and Themistoklis Melissourgos},
  title = {Pure-Circuit: Tight Inapproximability for {PPAD}},
  year = {2024},
  journal = {Journal of the ACM},
  volume = {71},
  number = {5},
  pages = {31:1--31:48},
  doi = {10.1145/3678166},
  url = {https://arxiv.org/abs/2209.15149v3}
}

@techreport{griesmer1963symmetric,
  author = {J. H. Griesmer and A. J. Hoffman and A. Robinson},
  title = {On Symmetric Bimatrix Games},
  institution = {{IBM} Thomas J. Watson Research Center},
  type = {Research Report},
  number = {RC-959},
  year = {1963}
}

@article{chen2009settling,
  author = {Xi Chen and Xiaotie Deng and Shang-Hua Teng},
  title = {Settling the Complexity of Computing Two-Player {Nash} Equilibria},
  journal = {Journal of the ACM},
  volume = {56},
  number = {3},
  pages = {14:1--14:57},
  year = {2009}
}

@inproceedings{rubinstein2016,
  author = {Aviad Rubinstein},
  title = {Settling the Complexity of Computing Approximate Two-Player {Nash} Equilibria},
  booktitle = {Proceedings of the 57th Annual IEEE Symposium on Foundations of Computer Science (FOCS)},
  pages = {258--265},
  year = {2016},
  doi = {10.1109/FOCS.2016.35},
  eprint = {1606.04550},
  archivePrefix = {arXiv},
  url = {https://arxiv.org/abs/1606.04550}
}

@article{etessami2010,
  author = {Kousha Etessami and Mihalis Yannakakis},
  title = {On the Complexity of {Nash} Equilibria and Other Fixed Points},
  journal = {SIAM Journal on Computing},
  volume = {39},
  number = {6},
  pages = {2531--2597},
  year = {2010},
  doi = {10.1137/080720826}
}
\clearpage
\appendix

\section{Proof of the payoff-transfer lemma}\label{app:preliminaries}

\payoffTransferLemma*

\begin{proof}[Proof of \cref{lem:prelim:transfer}]
Let $b\in\supp(q_i)$ and $a\in A_i$.
By support containment, $b$ is a supported action of $p_i$, so $U_i(a;\bp_{-i})-U_i(b;\bp_{-i})\le\rho$.
Hence
\[
 U_i(a;\bq_{-i})-U_i(b;\bq_{-i})
 \le\bigl(U_i(a;\bp_{-i})+\delta\bigr)-\bigl(U_i(b;\bp_{-i})-\delta\bigr)
 \le\rho+2\delta .
\]
\end{proof}

\section{Proofs for the approximation schemes}\label{app:general}

We use the independent strategies, original players, and deviations of \cref{sec:model}.
Each player has at least one menu entry, and each entry takes at least one bit to encode.
Thus $1\le n\le M\le N\le\mathcal N$, where $\mathcal N=N+B_\eps$.

\subsection{The cost core}\label{app:proof:core}

\Cref{sec:approx:core} defines the rounded core, its menus, and its default efforts.

\costCoreLemma*

\begin{proof}[Proof of \cref{lem:approx:core}]
Write $\bp=\bp^0$ for the extended equilibrium.
For each $i\in C$, let $v_i$ be the largest expected payoff that player $i$ can obtain in the rounded core by choosing an effort in $F_i$ while all other players keep their strategies in $\bp$.
Since $\bp$ restricted to $C$ is an exact equilibrium of the rounded core, every effort in $\supp(p_i)$ earns exactly $v_i$ there, and $v_i$ is player $i$'s expected payoff in the rounded core: her expected prize minus her expected rounded cost.

\paragraph{Core players.}
Let $i\in C$, and measure payoffs in the original contest.
A retained effort $a$ and its bin representative $\hat a\ge a$ satisfy $g_i(\hat a)=g_i(a)\le c_i(a)$, so $a$ earns at most the rounded payoff of $\hat a$, which is at most $v_i$.
An effort of cost at least one earns at most zero, which is at most the payoff of the retained zero-cost effort $b_i$.
An effort discarded because a larger effort costs weakly less earns at most that larger effort; repeating this step ends at a retained effort or at one of cost at least one.
Thus every original deviation earns at most $v_i$.
Restoring the original cost of a supported effort lowers its payoff by less than $1/m$, so in the original contest it earns more than $v_i-1/m$.
Hence every supported effort is within $1/m$ of every original deviation.

\paragraph{Players outside the core.}
Let $i\notin C$, so that player $i$ plays $z=b_i$, whose original cost is zero.
We bound what she can gain from a higher effort by what each selected player in the corresponding cost bin could earn.
Efforts removed in preprocessing, including all efforts below $b_i$, are weakly dominated by $b_i$ or by a retained effort.
It therefore suffices to consider a retained effort $a>z$.
Let $\beta$ be its rounded cost.
Player $i$'s representative in that bin is at least $a$.
Since $i$ was not selected in the bin, each of the $m+1$ selected players $j$ has a representative $\hat a_j\ge a$ of rounded cost $\beta$.
Fix such a $j$.
Under the independent law $\bp$, write $X$ for $j$'s effort and $S$ for the total effort of all players other than $i$ and $j$.
Then
\[
 \E\bigl[\pi_i(a,X,S)-\pi_i(z,X,S)\bigr]
 \le \E\frac{\hat a_j}{\hat a_j+z+S}.
\]
For positive denominators, compare first with $a/(a+z+X+S)$: clearing denominators leaves $z[a^2+(a+z)(X+S)+(X+S)^2]\ge0$.
Then use $\hat a_j\ge a$ and $S\le X+S$.
At $z=X+S=0$ the increment is $1-1/n\le1$.
The right side is player $j$'s expected prize from choosing $\hat a_j$ while all other players keep their strategies.
Since $c_i(a)\ge\beta$ and $c_i(z)=0$, player $i$'s gain from deviating to $a$ is at most this prize minus $\beta$, which is at most $v_j$.
Each $v_j$ is nonnegative because an effort of rounded cost zero is available.
The core players' expected prizes sum to at most one, so $\sum_{k\in C}v_k\le1$.
At least one of the $m+1$ selected players therefore has $v_j\le1/(m+1)$, and player $i$ gains less than $1/m$.

\paragraph{Rounded costs.}
The core players' total expected rounded cost equals their total expected prize minus $\sum_{k\in C}v_k$.
Since each $v_k$ is nonnegative and the prizes sum to at most one, this total is at most one.
\end{proof}

\subsection{Multiscale support reconstruction}\label{app:proof:transport}

\supportReconstructionLemma*

\begin{proof}[Proof of \cref{lem:approx:transport}]
In this proof write $\bp=\bp^0$ for the input profile and $\bq=\bp^1$ for the profile we construct.
The construction works for an arbitrary profile $\bp$; the hypotheses on the core only identify the preserved cost statistic $\sum_{i\in C}\E_{\bp}g_i(X_i)$.
We first reduce the lemma to a uniform bound on the rivals' transforms and then construct $\bq$ as a vertex of a polytope.

\paragraph{Transforms.}
For a profile $\bq$, a player $i$ and $t\in[0,\infty)$ write $\ell_i^{\bq}(t)=\sum_aq_i(a)e^{-ta}$, and put $\ell_i^{\bq}(\infty)=q_i(0)$, the probability of effort zero (which is zero if $0\notin A_i$).
Equivalently, $e^{-\infty\cdot a}$ is $1$ for $a=0$ and $0$ for $a>0$.
For fixed $t\in[0,\infty]$, $\ell_i^{\bq}(t)$ is linear in $q_i$.
Let $L_i^{\bq}=\prod_{j\ne i}\ell_j^{\bq}$, with the empty product equal to one.
For the given profile $\bp$ we drop the superscript and also write
\[
 R(t)=\max_iL_i(t),\qquad \underline\ell(t)=\min_i\ell_i(t).
\]
We use three elementary facts.
\begin{enumerate}[label=(F\arabic*)]
\item Each $\ell_i^{\bq}$ is a convex combination of the functions $t\mapsto e^{-ta}$, $a\ge0$.
It is smooth, positive, and nonincreasing on $[0,\infty)$, equals one at $t=0$, and converges to $q_i(0)$ as $t\to\infty$.
Hence it is continuous and nonincreasing on the compactified half-line $[0,\infty]$ with values in $[0,1]$, and so are $L_i^{\bq}$, $R$ and $\underline\ell$.
\item If $\iota$ minimizes $\ell_i(t)$ over $i$, then $R(t)=L_\iota(t)$.
Indeed, for $i\ne\iota$, $L_i(t)=\ell_\iota(t)\prod_{j\notin\{i,\iota\}}\ell_j(t) \le\ell_i(t)\prod_{j\notin\{i,\iota\}}\ell_j(t)=L_\iota(t)$.
\item For $a>0$ and $s\ge0$ we have $a/(a+s)=\int_0^\infty ae^{-(a+s)t}\,dt$.
Taking expectations over the rivals' total $S$ and using independence and Fubini's theorem,
\begin{equation}\label{eq:approx:laplace}
 V_i(a;\bq_{-i})=\int_0^\infty ae^{-at}L_i^{\bq}(t)\,dt\quad(a>0),
 \qquad
 V_i(0;\bq_{-i})=\frac{\Pr[S=0]}n=\frac{L_i^{\bq}(\infty)}n .
\end{equation}
\end{enumerate}
The kernel $ae^{-at}$ is nonnegative and integrates to one.
By \eqref{eq:approx:laplace} it therefore suffices to construct $\bq$ with $\supp(q_i)\subseteq\supp(p_i)$, the same cost statistic, $E(\bq)\le650/\eta$ and
\begin{equation}\label{eq:approx:target}
 |L_i^{\bq}(t)-L_i(t)|\le6\eta\qquad
 \text{for every player $i$ and every }t\in[0,\infty].
\end{equation}
Then every expected prize changes by at most $6\eta$ (by at most $6\eta/n$ for effort zero).
Costs of fixed efforts do not depend on the profile, so every utility $U_i(a;\cdot)$ also changes by at most $6\eta$, and \cref{lem:prelim:transfer} turns a $\rho$-WSNE $\bp$ into a $(\rho+12\eta)$-WSNE $\bq$.

\paragraph{Overview of the construction.}
Each $\ell_j^{\bq}(t)$ is linear in $q_j$, but the products $L_i^{\bq}$ are not.
We therefore control the products through linear constraints and take $\bq$ to be a vertex of the polytope they define.
At a vertex, the number of supported efforts beyond one per player is at most the number of binding constraints other than the normalizations.
Three ideas keep this number at $O(1/\eta)$.
First, a single nondecreasing function of $t$ bounds the decrease of every $L_i$ simultaneously, so $O(1/\eta)$ sample times suffice for all players at once (Steps~1 and~3).
Second, at each sample time we match the transform of one anchor player exactly and require the relative changes $(\ell_j^{\bq}-\ell_j)/\ell_j$ of all other players to sum to zero.
This cancels the first-order change of $\log L_i$, and further constraints on players whose transforms are far from one keep every relative change small, which bounds the second-order term (Step~4).
Third, an absolute error of $\eta$ in $L_i$ requires only relative accuracy $\eta/L_i$, so we group the sample times into epochs on which $\max_iL_i$ halves and relax the relative accuracy accordingly (Step~2).
One further equation preserves the total expected rounded cost.
Step~5 collects all constraints, Step~6 counts the supported efforts at a vertex, and Steps~7 and~8 bound the error, first at the sample times and then at all times.

\paragraph{Step 1: one clock for all players.}
We find a single nondecreasing function of $t$ that bounds how fast every $L_i$ decreases.
Define $\Theta(t)=2-R(t)-\underline\ell(t)$.
By (F1), $\Theta$ is continuous and nondecreasing on $[0,\infty]$, $\Theta(0)=0$ and $\Theta\le2$.
We claim that for every player $i$ and all $0\le s\le t\le\infty$,
\begin{equation}\label{eq:approx:clock}
 0\le L_i(s)-L_i(t)\le \Theta(t)-\Theta(s).
\end{equation}
The left inequality is monotonicity.
For $n=1$ we have $L_1\equiv1$, so let $n\ge2$.
Fix a finite horizon $t_1$.
On $[0,t_1]$ every $\ell_j$ has a bounded derivative, so every $\ell_j$, $L_j$, $R$ and $\underline\ell$ is Lipschitz, hence absolutely continuous and differentiable almost everywhere.
Let $t\in(0,t_1)$ be a time at which all these functions are differentiable, and choose $\iota$ with $\ell_\iota(t)=\underline\ell(t)$.
The nonnegative function $\ell_\iota-\underline\ell$ vanishes at $t$, so its derivative there is zero: $\underline\ell'(t)=\ell_\iota'(t)$.
Let $P=\prod_j\ell_j>0$.
By (F2), $R=P/\underline\ell$ at every finite time, and differentiating at $t$ gives
\[
 R'=\frac{P'}{\underline\ell}-\frac{P\underline\ell'}{\underline\ell^2}
   =\frac{P'}{\ell_\iota}-\frac{P\ell_\iota'}{\ell_\iota^2}=L_\iota' .
\]
Write $\nu_j=-\ell_j'\ge0$ and $\mu_j=-L_j'\ge0$.
Then $\Theta'=\mu_\iota+\nu_\iota$ at $t$.
For $i\ne\iota$, differentiating $L_i=(\ell_\iota/\ell_i)L_\iota$ gives
\[
 \mu_i=\frac{\ell_\iota}{\ell_i}\mu_\iota
      +\frac{L_\iota}{\ell_i}\nu_\iota
      -\frac{\ell_\iota L_\iota}{\ell_i^2}\nu_i
 \le \mu_\iota+\nu_\iota ,
\]
because $\ell_\iota\le\ell_i$, $L_\iota/\ell_i=\prod_{j\notin\{i,\iota\}}\ell_j\le1$ and the last term is nonpositive.
Hence $\mu_i\le\Theta'$ almost everywhere for every $i$.
Integrating over $[s,t]\subseteq[0,t_1]$ gives \eqref{eq:approx:clock} for finite times, and continuity on $[0,\infty]$ extends it to $t=\infty$.

\paragraph{Step 2: epochs and anchors.}
We split the time axis into at most $\log_2(1/\eta)$ epochs on which $R=\max_iL_i$ halves, and fix one anchor player per epoch.
Let $J=\lfloor\log_2(1/\eta)\rfloor$ and $r_k=2^{-k}$ for $1\le k\le J$.
Since $\eta\le1/100$, $J\ge6$ and $\eta\le r_J<2\eta$.
Put $t_0=0$ and proceed for $k=1,2,\ldots$: if $R(\infty)<r_k$, let $t_k=\min\{t\ge0:R(t)\le r_k\}$, which is finite and satisfies $R(t_k)=r_k$ by continuity, since $R(0)=1$.
Stop if $k=J$.
If instead $R(\infty)\ge r_k$, set $t_k=\infty$ and stop.
Let $K\le J$ be the index at which we stop and $\tau=t_K$.
Since $R$ is nonincreasing and $R>r_k$ on $[0,t_{k-1}]$, the times $t_k$ increase strictly.
On the \emph{epoch} $[t_{k-1},t_k]$,
\begin{equation}\label{eq:approx:epoch}
 R(t)\le R(t_{k-1})\le2r_k,\qquad R(t_k)\ge r_k\ge\eta ,
\end{equation}
where $R(t_0)=1=2r_1$.
If $\tau$ is finite, then $K=J$ and $R(\tau)=r_J<2\eta$.

At $t_k$ choose an \emph{anchor} $\iota_k$ minimizing $\ell_i(t_k)$, and let $I_k=[n]\setminus\{\iota_k\}$ be the \emph{nonanchors}.
By (F2),
\begin{equation}\label{eq:approx:budget}
 \prod_{i\in I_k}\ell_i(t_k)=R(t_k)\ge2^{-k},
 \qquad
 \sum_{i\in I_k}-\log\ell_i(t_k)\le k\log2\le k .
\end{equation}
Every factor in the product is at most one, so $\ell_i(t)\ge\ell_i(t_k)\ge r_k>0$ for all $i\in I_k$ and $t\le t_k$.
Anchors may differ between epochs.

\paragraph{Step 3: common sample times.}
We choose $O(1/\eta)$ sample times, the same for all players, such that no $L_i$ drops by more than $\eta$ between consecutive ones.
For each integer $j$ with $1\le j\le\Theta(\tau)/\eta$ let $\theta_j=\min\{t\in[0,\tau]:\Theta(t)\ge j\eta\}$; it exists by continuity, and $\theta_j>0$ because $\Theta(0)=0$.
Let $\mathcal G=\{\theta_j\}\cup\{t_1,\ldots,t_K\}$.
Since $\Theta\le2$,
\begin{equation}\label{eq:approx:grid-size}
 d:=|\mathcal G|\le2/\eta+K .
\end{equation}
List $\{0\}\cup\mathcal G$ as $0=\sigma_0<\sigma_1<\cdots<\sigma_d=\tau$.
We claim $\Theta(\sigma_l)-\Theta(\sigma_{l-1})\le\eta$ for every $l$.
Otherwise let $j$ be the least integer with $j\eta>\Theta(\sigma_{l-1})$.
Then $j\eta\le\Theta(\sigma_{l-1})+\eta<\Theta(\sigma_l)\le\Theta(\tau)$, so $\theta_j$ is defined.
Since $\Theta<j\eta$ on $[0,\sigma_{l-1}]$, we have $\theta_j>\sigma_{l-1}$; since $\Theta(\theta_j)=j\eta<\Theta(\sigma_l)$, we have $\theta_j<\sigma_l$.
This contradicts adjacency.
By \eqref{eq:approx:clock},
\begin{equation}\label{eq:approx:grid-drop}
 L_i(\sigma_{l-1})-L_i(\sigma_l)\le\eta
 \qquad\text{for every player $i$ and every }1\le l\le d .
\end{equation}
Each $\sigma\in\mathcal G$ lies in exactly one half-open epoch $(t_{k-1},t_k]$, and we say that $\sigma$ \emph{belongs to} epoch $k$.

\paragraph{Step 4: relative control of the nonanchors.}
The tangent equation will cancel only the first-order change of $\log L_i$.
To bound the second-order term, we add constraints that keep the transform of every nonanchor between $1-\alpha_k$ and $1/(1-\alpha_k)$ times its old value throughout epoch $k$.
For epoch $k$ put $\alpha_k=\eta/[20r_k(k+1)]$.
Since $r_k\ge\eta$, $\alpha_k\le1/[20(k+1)]\le1/40$.
A nonanchor $i\in I_k$ is \emph{heavy} in epoch $k$ if $1-\ell_i(t_k)\ge\alpha_k$ and \emph{light} otherwise; let $H_k$ be the set of heavy players.
Since $1-x\le-\log x$ for $x\in(0,1]$, \eqref{eq:approx:budget} gives
\begin{equation}\label{eq:approx:heavy-count}
 \alpha_k|H_k|\le\sum_{i\in H_k}(1-\ell_i(t_k))\le k .
\end{equation}
For $i\in H_k$ consider the levels $\lambda_{i,j}=\ell_i(t_{k-1})(1-\alpha_k)^j$, $j\ge1$, that lie strictly between $\ell_i(t_k)$ and $\ell_i(t_{k-1})$.
By the intermediate value theorem choose $s_{i,j}\in(t_{k-1},t_k)$ with $\ell_i(s_{i,j})=\lambda_{i,j}$, and let $\mathcal T_{i,k}$ consist of $t_{k-1}$, $t_k$ and these times.
Since $-\log(1-\alpha_k)\ge\alpha_k$, the number of levels is at most $\alpha_k^{-1}\log(\ell_i(t_{k-1})/\ell_i(t_k))\le \alpha_k^{-1}(-\log\ell_i(t_k))$, which is finite because $\ell_i(t_k)\ge r_k$.
Summing over $H_k$ and using \eqref{eq:approx:budget} and \eqref{eq:approx:heavy-count},
\begin{equation}\label{eq:approx:heavy-rows}
 \sum_{i\in H_k}|\mathcal T_{i,k}|\le2|H_k|+\frac k{\alpha_k}
 \le\frac{3k}{\alpha_k}.
\end{equation}
We will impose $\ell_i^{\bq}(s)=\ell_i(s)$ for $s\in\mathcal T_{i,k}$, $i\in H_k$, and $\ell_i^{\bq}(t_k)\ge1-\alpha_k$ for light $i$.
Every profile satisfying these constraints satisfies, for every $i\in I_k$ and every $t\in[t_{k-1},t_k]$,
\begin{equation}\label{eq:approx:relative}
 1-\alpha_k\le\frac{\ell_i^{\bq}(t)}{\ell_i(t)}\le\frac1{1-\alpha_k}.
\end{equation}
For heavy $i$, let $u<w$ be consecutive elements of $\mathcal T_{i,k}$ with $t\in[u,w]$.
The values of $\ell_i$ at consecutive elements are consecutive terms of the decreasing sequence $\ell_i(t_{k-1})$, $\lambda_{i,1},\lambda_{i,2},\ldots$, $\ell_i(t_k)$, so $\ell_i(w)\ge(1-\alpha_k)\ell_i(u)$: the last ratio is at least $1-\alpha_k$ because the next level would no longer exceed $\ell_i(t_k)$.
Both $\ell_i$ and $\ell_i^{\bq}$ are nonincreasing and agree at $u$ and $w$, so both lie in $[\ell_i(w),\ell_i(u)]$ on $[u,w]$, which gives \eqref{eq:approx:relative}.
For light $i$, both $\ell_i(t)\ge\ell_i(t_k)>1-\alpha_k$ and $\ell_i^{\bq}(t)\ge\ell_i^{\bq}(t_k)\ge1-\alpha_k$, and both are at most one.

\paragraph{Step 5: the polytope.}
We collect the constraints prepared in Steps~2--4, one deficit equation per epoch and the cost equation into a polytope, and take $\bq$ to be one of its vertices.
The variables are the numbers $q_i(a)$ for $a\in\supp(p_i)$; all other probabilities are fixed at zero, so $\supp(q_i)\subseteq\supp(p_i)$ automatically.
The constraints are:
\begin{enumerate}[label=(R\arabic*)]
\item $q_i(a)\ge0$ and $\sum_aq_i(a)=1$ for every player $i$;
\item $\ell_i^{\bq}(s)=\ell_i(s)$ for every epoch $k$, every $i\in H_k$ and every $s\in\mathcal T_{i,k}$;
\item $\ell_i^{\bq}(t_k)\ge1-\alpha_k$ for every epoch $k$ and every light $i\in I_k$;
\item for every $\sigma\in\mathcal G$, belonging to epoch $k$, the \emph{anchor equation} and the \emph{tangent equation}
\[
 \ell_{\iota_k}^{\bq}(\sigma)=\ell_{\iota_k}(\sigma),\qquad
 \sum_{i\in I_k}\frac{\ell_i^{\bq}(\sigma)-\ell_i(\sigma)}{\ell_i(\sigma)}=0;
\]
\item for every epoch $k$, the \emph{deficit equation} $\sum_{i\in I_k}(1-\ell_i^{\bq}(t_k))=\sum_{i\in I_k}(1-\ell_i(t_k))$;
\item $\sum_{i\in C}\sum_aq_i(a)g_i(a)=\sum_{i\in C}\E_{\bp}g_i(X_i)$.
\end{enumerate}
All coefficients are computed from the fixed profile $\bp$, and the denominators in (R4) are positive by Step~2, so every constraint is linear.
The profile $\bp$ is feasible, and the feasible set is a compact subset of a product of simplices.
It is therefore a nonempty polytope and has a vertex $\bq$.
By Step~4, $\bq$ satisfies \eqref{eq:approx:relative}.

\paragraph{Step 6: counting supported efforts.}
We show $E(\bq)\le650/\eta$ by bounding the number of binding constraints at the vertex $\bq$.
Let $Z$ be the set of pairs $(i,a)$ with $q_i(a)>0$, and let $\mathcal B$ be the set of equality constraints (R1), (R2), (R4)--(R6) together with the light caps (R3) that hold with equality at $\bq$.
We claim $|Z|\le|\mathcal B|$.
Otherwise the rows of $\mathcal B$, restricted to the columns in $Z$, have a nonzero kernel vector $z$; extend $z$ by zeros.
For small $|s|$, the points $\bq\pm sz$ keep the coordinates in $Z$ positive and the others zero, satisfy every constraint in $\mathcal B$ with equality, and keep the nonbinding caps strict.
Both points are feasible and $\bq$ is their midpoint, contradicting that $\bq$ is a vertex.

Let $s_k$ be the number of caps (R3) binding in epoch $k$.
Each has deficit $1-\ell_i^{\bq}(t_k)=\alpha_k$, and all deficits are nonnegative, so by (R5) and \eqref{eq:approx:budget}
\[
 s_k\alpha_k\le\sum_{i\in I_k}(1-\ell_i^{\bq}(t_k))
 =\sum_{i\in I_k}(1-\ell_i(t_k))\le k .
\]
The $n$ normalizations lie in $\mathcal B$.
Subtracting them and using \eqref{eq:approx:grid-size} and \eqref{eq:approx:heavy-rows},
\[
 E(\bq)=|Z|-n\le\sum_{k=1}^K\frac{3k}{\alpha_k}+\sum_{k=1}^Ks_k+2d+K+1
 \le4\sum_{k=1}^K\frac k{\alpha_k}+\frac4\eta+3K+1 .
\]
Since $\sum_{k\ge1}k(k+1)2^{-k}=8$, we have $\sum_{k\le K}k/\alpha_k=(20/\eta)\sum_{k\le K}k(k+1)2^{-k}\le160/\eta$.
Moreover $K\le\log_2(1/\eta)\le1/(10\eta)$ for $\eta\le1/100$, so $3K+1\le6/\eta$.
Hence
\begin{equation}\label{eq:approx:support-count}
 E(\bq)\le\frac{640+4+6}{\eta}=\frac{650}{\eta}.
\end{equation}

\paragraph{Step 7: error at the sample times.}
We show that $\bq$ changes every $L_i$ by at most $4\eta$ at each sample time.
Fix $\sigma\in\mathcal G$ belonging to epoch $k$, and abbreviate $\alpha=\alpha_k$, $I=I_k$ and $\iota=\iota_k$.
For $i\in I$ put $\delta_i=\ell_i^{\bq}(\sigma)/\ell_i(\sigma)-1$ and $u_i=\log(1+\delta_i)$.
By \eqref{eq:approx:relative},
\[
 |u_i|\le-\log(1-\alpha)\le\frac\alpha{1-\alpha}\le2\alpha\le\frac1{20},
 \qquad |\delta_i|\le\frac\alpha{1-\alpha}\le2\alpha .
\]
We bound the old and new negative-log sums of the nonanchors at $\sigma$.
By monotonicity and \eqref{eq:approx:budget},
\[
 \sum_{i\in I}-\log\ell_i(\sigma)\le\sum_{i\in I}-\log\ell_i(t_k)\le k,
 \qquad
 \sum_{i\in I}-\log\ell_i^{\bq}(\sigma)\le\sum_{i\in I}-\log\ell_i^{\bq}(t_k).
\]
In the last sum, heavy players are matched at $t_k$ by (R2), so they contribute at most $k$.
For a light player, $\ell_i^{\bq}(t_k)\ge1-\alpha\ge1/2$ and $-\log x\le(1-x)/x$ give $-\log\ell_i^{\bq}(t_k)\le2(1-\ell_i^{\bq}(t_k))$, and by (R5) these deficits sum to at most $k$.
The new sum is therefore at most $3k$.
Both logarithms are nonpositive, so $\sum_{i\in I}|u_i|\le k+3k=4k$.
Since $|e^u-1|\le e^{|u|}|u|\le2|u|$ for $|u|\le1/20$,
\begin{equation}\label{eq:approx:delta-sums}
 \sum_{i\in I}|\delta_i|\le8k,\qquad
 \sum_{i\in I}\delta_i^2\le\max_i|\delta_i|\sum_{i\in I}|\delta_i|\le16\alpha k .
\end{equation}
For $|x|\le1/2$ the series of $\log(1+x)-x$ gives $|\log(1+x)-x|\le x^2/[2(1-|x|)]\le x^2$.
The tangent equation states $\sum_{i\in I}\delta_i=0$.
Writing $h^{\bq}=\prod_{i\in I}\ell_i^{\bq}$, whose factors at $\sigma$ are positive,
\[
 \Bigl|\log\frac{h^{\bq}(\sigma)}{h(\sigma)}\Bigr|
 =\Bigl|\sum_{i\in I}\bigl(\log(1+\delta_i)-\delta_i\bigr)\Bigr|
 \le\sum_{i\in I}\delta_i^2\le16\alpha k .
\]
Now fix a player $i$.
If $i=\iota$, then $L_i^{\bq}=h^{\bq}$ and $L_i=h$.
If $i\in I$, then $L_i^{\bq}(\sigma)=\ell_\iota^{\bq}(\sigma)h^{\bq}(\sigma)/\ell_i^{\bq}(\sigma)$, and $\ell_\iota^{\bq}(\sigma)=\ell_\iota(\sigma)$ by the anchor equation.
If this common value is zero, which can happen only at $\sigma=\infty$, then $L_i^{\bq}(\sigma)=L_i(\sigma)=0$.
Otherwise $\log(L_i^{\bq}(\sigma)/L_i(\sigma))=\log(h^{\bq}(\sigma)/h(\sigma))-u_i$.
In all cases with nonzero values,
\[
 \Bigl|\log\frac{L_i^{\bq}(\sigma)}{L_i(\sigma)}\Bigr|
 \le16\alpha k+2\alpha\le18\alpha(k+1)=\frac{9\eta}{10r_k}\le1 .
\]
Since $|e^u-1|\le2|u|$ for $|u|\le1$ and $L_i(\sigma)\le R(\sigma)\le2r_k$ by \eqref{eq:approx:epoch},
\begin{equation}\label{eq:approx:sample-error}
 |L_i^{\bq}(\sigma)-L_i(\sigma)|\le2r_k\cdot\frac{2\eta}{r_k}=4\eta
 \qquad\text{for every player $i$ and every }\sigma\in\{0\}\cup\mathcal G,
\end{equation}
where the case $\sigma=0$ holds because all transforms equal one there.

\paragraph{Step 8: error at all times.}
Since no $L_i$ drops by more than $\eta$ between consecutive sample times, the bound of Step~7 extends to all times with a small loss.
Let $t\in[\sigma_{l-1},\sigma_l]$.
Both $L_i$ and $L_i^{\bq}$ are nonincreasing, so by \eqref{eq:approx:sample-error} and \eqref{eq:approx:grid-drop},
\[
 L_i^{\bq}(t)-L_i(t)\le L_i^{\bq}(\sigma_{l-1})-L_i(\sigma_l)
 \le L_i(\sigma_{l-1})+4\eta-L_i(\sigma_l)\le5\eta,
\]
and symmetrically $L_i(t)-L_i^{\bq}(t)\le L_i(\sigma_{l-1})-L_i^{\bq}(\sigma_l)\le5\eta$.
This covers $[0,\tau]$, which is all of $[0,\infty]$ if $\tau=\infty$.
If $\tau$ is finite and $t\ge\tau$, then $0\le L_i(t)\le L_i(\tau)\le R(\tau)<2\eta$ and $0\le L_i^{\bq}(t)\le L_i^{\bq}(\tau)\le L_i(\tau)+4\eta<6\eta$, so $|L_i^{\bq}(t)-L_i(t)|<6\eta$.
This proves \eqref{eq:approx:target}.
The support condition holds by construction, the cost statistic is preserved by (R6), and $E(\bq)\le650/\eta$ by \eqref{eq:approx:support-count}.
\end{proof}

\subsection{Collective probability rounding}\label{app:proof:rounding}

\collectiveRoundingLemma*

\begin{proof}[Proof of \cref{lem:approx:rounding}]
In this proof write $\bp=\bp^1$ for the input profile and $\bq=\bp^2$ for the rounded profile.
Rounding each player's distribution separately can make all the errors at an effort threshold have the same sign, so that the error in the sum of the CDFs grows with $n$.
We round all probabilities at once with a single integral circulation that controls cumulative masses both within each player's menu and across all menus.

\paragraph{Cells and prefixes.}
Call a pair $e=(i,a)$ with $p_i(a)>0$ a \emph{cell}, and put $x_e=Qp_i(a)>0$.
List all cells as $e_1,\ldots,e_K$ in increasing order of effort, breaking ties by player index; a player has at most one cell per effort.
List player $i$'s cells as $e_{i,1},\ldots,e_{i,K_i}$ in increasing order of effort.
Let $Y_\kappa=\sum_{\kappa'\le\kappa}x_{e_{\kappa'}}$ be the global prefix sums and $X_{i,\rho}=\sum_{\rho'\le\rho}x_{e_{i,\rho'}}$ the local ones, so $X_{i,K_i}=Q$ and $Y_K=nQ$.
For every effort threshold $y$, the cells of player $i$ with effort at most $y$ form a local prefix, and the cells of all players with effort at most $y$ form a global prefix, because equal efforts are adjacent in the global order.

\paragraph{The circulation.}
Take nodes $G_1,\ldots,G_K$, nodes $O_{i,1},\ldots,O_{i,K_i}$ for each player $i$, and a terminal $Z$.
The arcs, with lower and upper bounds, are:
\begin{itemize}
\item a cell arc $G_\kappa\to O_{i,\rho}$ for each cell $e_\kappa=e_{i,\rho}$, with bounds $\lfloor x_{e_\kappa}\rfloor$ and $\lceil x_{e_\kappa}\rceil$;
\item a global arc $G_\kappa\to G_{\kappa-1}$ for $2\le\kappa\le K$, with bounds $\lfloor Y_{\kappa-1}\rfloor$ and $\lceil Y_{\kappa-1}\rceil$;
\item a local arc $O_{i,\rho}\to O_{i,\rho+1}$ for $\rho<K_i$, with bounds $\lfloor X_{i,\rho}\rfloor$ and $\lceil X_{i,\rho}\rceil$;
\item an arc $O_{i,K_i}\to Z$ with both bounds $Q$, and an arc $Z\to G_K$ with both bounds $nQ$.
\end{itemize}
Assigning $x_e$ to each cell arc, $Y_{\kappa-1}$ to each global arc, $X_{i,\rho}$ to each local arc and the prescribed values to the two remaining arc types gives a feasible real circulation.
Conservation at $G_\kappa$ is $Y_\kappa=x_{e_\kappa}+Y_{\kappa-1}$ (with $Y_0=0$ and inflow $nQ=Y_K$ at $G_K$), at $O_{i,\rho}$ it is $X_{i,\rho-1}+x_{e_{i,\rho}}=X_{i,\rho}$ (with $X_{i,0}=0$), and at $Z$ it is $nQ=\sum_iQ$.
All bounds are integers.
By the integrality theorem for circulations (the arc--node incidence matrix is totally unimodular, so the polytope of feasible circulations has integral vertices), there is an integral feasible circulation $f$.
Define $q_i(a)=f(e)/Q$ for each cell $e=(i,a)$ and $q_i(a)=0$ otherwise.

\paragraph{Properties of $\bq$.}
By conservation at $O_{i,1},\ldots,O_{i,\rho}$, the flow on the local arc leaving $O_{i,\rho}$ equals $\sum_{\rho'\le\rho}f(e_{i,\rho'})$, and the flow into $Z$ from $O_{i,K_i}$ shows $\sum_\rho f(e_{i,\rho})=Q$.
Thus $q_i$ is a probability vector with values in $\frac1Q\Z$, and $\supp(q_i)\subseteq\supp(p_i)$ because only cells carry flow.
In particular a pure strategy stays pure, since its cell has $x_e=Q$.
Similarly, by conservation at $G_1,\ldots,G_\kappa$, the flow on the global arc entering $G_\kappa$ equals $\sum_{\kappa'\le\kappa}f(e_{\kappa'})$.
An integer between $\lfloor x\rfloor$ and $\lceil x\rceil$ differs from $x$ by less than one.
Hence every local prefix sum of $q_i$ and every global prefix sum of $\bq$ differs from the corresponding sum for $\bp$ by less than $1/Q$.
Let $\Phi_i^{\bp}(y)=\sum_{a\le y}p_i(a)$ and $\Delta_i(y)=\Phi_i^{\bq}(y)-\Phi_i^{\bp}(y)$.
By the remark on thresholds,
\begin{equation}\label{eq:approx:cdf-error}
 |\Delta_i(y)|<\frac1Q,\qquad
 \Bigl|\sum_i\Delta_i(y)\Bigr|<\frac1Q\qquad\text{for every }y\ge0 .
\end{equation}

\paragraph{Transforms.}
Let $c_1<\cdots<c_r$ be all efforts in the union of the supports of $\bp$, and fix $t\in[0,\infty)$.
Since every $\Delta_i$ is constant between consecutive $c_j$ and $\Delta_i(c_r)=0$, summation by parts gives
\[
 \ell_i^{\bq}(t)-\ell_i(t)=\sum_{j=1}^r\bigl(\Delta_i(c_j)-\Delta_i(c_{j-1})\bigr)e^{-tc_j}
 =\sum_{j=1}^{r-1}\Delta_i(c_j)\bigl(e^{-tc_j}-e^{-tc_{j+1}}\bigr),
\]
with $\Delta_i(c_0)=0$.
The weights $e^{-tc_j}-e^{-tc_{j+1}}$ are nonnegative and sum to $e^{-tc_1}-e^{-tc_r}\le1$.
By \eqref{eq:approx:cdf-error}, $|\ell_i^{\bq}(t)-\ell_i(t)|<1/Q$, and summing the same identity over players gives $|\sum_i(\ell_i^{\bq}(t)-\ell_i(t))|<1/Q$.
At $t=\infty$ the transform is the probability of effort zero, $\ell_i(\infty)=\Phi_i^{\bp}(0)$, so both bounds are instances of \eqref{eq:approx:cdf-error} at $y=0$.

\paragraph{A product inequality.}
For $x,y\in[0,1]^h$ put $\kappa=\max\{|\sum_i(y_i-x_i)|,\max_i|y_i-x_i|\}$.
We claim
\begin{equation}\label{eq:approx:cube}
 \Bigl|\prod_iy_i-\prod_ix_i\Bigr|\le \kappa.
\end{equation}
Let $z(s)=x+s(y-x)$ for $s\in[0,1]$, which stays in $[0,1]^h$, and let $P(s)=\prod_iz_i(s)$ and $B_i(s)=(1-z_i(s))\prod_{j\ne i}z_j(s)\ge0$.
Writing $\prod_{j\ne i}z_j=z_i\prod_{j\ne i}z_j+(1-z_i)\prod_{j\ne i}z_j$,
\[
 P'(s)=\sum_i(y_i-x_i)\prod_{j\ne i}z_j
 =P\sum_i(y_i-x_i)+\sum_i(y_i-x_i)B_i .
\]
For independent events with probabilities $z_1,\ldots,z_h$, $P$ is the probability that all occur and $B_i$ the probability that exactly the $i$th fails.
These events are disjoint, so $P+\sum_iB_i\le1$, and hence $|P'|\le P\kappa+\kappa\sum_iB_i\le\kappa$.
Integrating over $[0,1]$ proves \eqref{eq:approx:cube}; the argument never divides by a coordinate that may vanish.

\paragraph{Prizes.}
Fix a player $i$ and $t\in[0,\infty]$, and apply \eqref{eq:approx:cube} to the coordinates $x_j=\ell_j(t)$ and $y_j=\ell_j^{\bq}(t)$, $j\ne i$.
Each difference is less than $1/Q$, and $|\sum_{j\ne i}(y_j-x_j)|\le|\sum_j(y_j-x_j)|+|y_i-x_i|<2/Q$.
Hence $|L_i^{\bq}(t)-L_i(t)|\le2/Q$ for every $t\in[0,\infty]$.
By \eqref{eq:approx:laplace}, every positive pure-deviation prize changes by at most $2/Q$, and the prize of effort zero by at most $2/(nQ)$.
Costs are unchanged and supports only shrink, so \cref{lem:prelim:transfer} gives the $4/Q$ increase in WSNE error.
\end{proof}

\subsection{The approximation scheme}\label{app:proof:wsne}

\contestEptasTheorem*

\begin{proof}[Proof of \cref{thm:approx:eptas}]
Run \cref{alg:eptas} with $m=\lceil3/\eps\rceil\ge3$, $D=65000m+1$ and $Q=4m$.

\paragraph{Correctness of the output.}
The test in \cref{alg:eptas} is exact and compares every supported effort with every effort on its player's original menu under the original costs.
A returned profile is therefore a $(3/m)$-WSNE, and $3/m\le\eps$.
Every $\eps$-WSNE is an $\eps$-NE, since a player's expected utility is an average of the utilities of her supported efforts.
It remains to show that some candidate passes the test, so that the algorithm returns, and to bound the running time.

\paragraph{A passing candidate exists.}
The rounded core is a finite game: its players are the members of $C$, player $i$ chooses from $F_i$, and payoffs include the fixed efforts $b_j$ of the players outside $C$.
By Nash's theorem it has an exact equilibrium.
Extended by $b_j$ outside $C$, this gives a profile $\bp^0$ that is a $(1/m)$-WSNE of the original contest and whose core players have total expected rounded cost at most one (\cref{lem:approx:core}).

Apply \cref{lem:approx:transport} to $\bp^0$ with $\eta=1/(100m)\le1/300$.
By \eqref{eq:approx:support-count}, the resulting profile $\bp^1$ has $E(\bp^1)\le650/\eta=65000m<D$.
It is a $(1/m+12\eta)=28/(25m)$-WSNE, its supports are contained in those of $\bp^0$, and its core players still have total expected rounded cost at most one.
In particular every player outside $C$ still plays $b_i$.
A core player who plays a pure effort other than $f_i$ plays an effort in $F_i\setminus\{f_i\}$, whose rounded cost is at least $1/m$.
Since rounded costs are nonnegative, there are at most $m$ such players.
At most $E(\bp^1)\le D$ players mix.
Hence the set $P$ of core players who do not play $f_i$ with probability one has $|P|\le D+m$.

Apply \cref{lem:approx:rounding} to $\bp^1$ with $Q=4m$.
The resulting profile $\bp^2$ is a $(28/(25m)+1/m)=53/(25m)$-WSNE, so all its supported-action gaps are below $3/m$.
Its probabilities are multiples of $1/Q$, and its supports are contained in those of $\bp^1$.
Pure players therefore keep their efforts, $E(\bp^2)\le E(\bp^1)\le D$, and every core player outside $P$ still plays $f_i$.
A player in $P$ may become pure, possibly at $f_i$; the enumeration allows a support of size one.
Thus $\bp^2$ is the candidate given by the set $P$, the supports $\mathcal S_i=\supp(p^2_i)\subseteq F_i$ and the weights $Qp^2_i(a)$, and it passes the test.

\paragraph{Number of candidates.}
There are at most $(|C|+1)^{D+m}$ choices of $P$.
For fixed $P$, the support sizes $s_i=|\mathcal S_i|\ge1$ satisfy $\sum_i(s_i-1)\le D$, so there are at most $(D+1)^{|P|}$ size vectors and, for each, at most $\prod_im^{s_i}\le m^{2D+m}$ choices of supports.
Positive integer weights summing to $Q$ on a support of size $s_i$ can be chosen in $\binom{Q-1}{s_i-1}\le Q^{s_i-1}$ ways, at most $Q^D$ in total.
Since $|C|\le m(m+1)$, $D=O(m)$ and $Q=4m$, the number of candidates is at most
\[
 \bigl((|C|+1)(D+1)\bigr)^{D+m}m^{2D+m}Q^D=\exp(O(m\log(m+1))).
\]
Generating the next candidate takes $\exp(O(m\log(m+1)))$ bit operations.

\paragraph{Cost model.}
We count bit operations, with numbers stored in binary and schoolbook integer arithmetic: adding or comparing integers of $b$ and $b'$ bits costs $O(b+b')$, and multiplying or dividing them costs $O(bb')$.
Fractions are never reduced; rationals are compared by cross multiplication.
Write $b_x$ for the encoding length of an input number $x$.
Any sum or product of input numbers that each occur at most once has $O(N)$ bits, and for any pairs of input numbers that each occur in at most one pair, $\sum b_xb_y\le(\sum b_x)^2\le N^2$.

\paragraph{Preprocessing.}
Computing $m$ from $\eps$ takes $O(B_\eps^2)$ operations, and $\log m\le B_\eps+2$.
For each player, the normalized costs $c_i(a)-\underline c_i$ have $O(b_{c_i(a)}+N)$ bits and take $O(b_{c_i(a)}N)$ operations each, $O(N^2)$ in total.
Sorting each menu by effort with pairwise comparisons, and then scanning it from the largest effort while keeping the smallest original cost seen so far, implements the two discarding rules in $O(N^2)$ operations.
Each rounded cost $\lfloor m(c_i(a)-\underline c_i)\rfloor$ is an integer below $m$ and takes $O((b_{c_i(a)}+N)\log m)$ operations, $O(N^2\log m)$ in total.
Choosing bin representatives and, in each of the $m$ bins, the $m+1$ largest representatives takes $O(mN^2)$ operations.
Finally let $E_0$ be the product of the denominators of all efforts on the input menus, which has at most $N$ bits, and replace each effort $x$ by the integer $xE_0$.
This multiplies all efforts by the same positive factor and so preserves every prize share.
Each scaled effort has at most $2N$ bits, and every sum of at most $n\le N$ of them has at most $3N$ bits.
Computing $E_0$ and the scaled efforts takes $O(N^2)$ operations.
The preprocessing therefore costs $O(m\mathcal N^2)$.

\paragraph{Testing one candidate.}
Let $\Pi\subseteq P$ be the players with $|\mathcal S_i|\ge2$; then $|\Pi|\le D$.
A joint outcome $\omega$ assigns each $i\in\Pi$ an effort in $\mathcal S_i$; there are $\prod_{i\in\Pi}|\mathcal S_i|\le2^D$ outcomes, since $s\le2^{s-1}$ for every integer $s\ge1$.
The outcome has probability $w(\omega)/Q^{|\Pi|}$, where $w(\omega)$ is the product of the chosen weights, an integer of at most $D\log_2Q$ bits.
Let $T(\omega)$ be the total (scaled) effort of all players when the players in $\Pi$ follow $\omega$ and all others play their pure efforts, and let $x_i(\omega)$ be player $i$'s effort in this outcome.
Summing over the coordinate of $i$ itself, if $i\in\Pi$, only reweights by $\sum_aq_i(a)=1$, so for every player $i$ and every $a\in A_i$,
\begin{equation}\label{eq:approx:candidate-prize}
 V_i(a;\bq_{-i})=Q^{-|\Pi|}\sum_\omega w(\omega)\,
   \phi\bigl(a,T(\omega)-x_i(\omega)\bigr),
 \qquad
 \phi(a,s)=\begin{cases}a/(a+s),&a+s>0,\\1/n,&a+s=0.\end{cases}
\end{equation}
Computing the total of the pure efforts takes $O(nN)$ operations, and then all $T(\omega)$ take $O(2^DDN)$ operations.
Fix a query $(i,a)$.
Each term $w(\omega)\phi(\cdot)$ is a fraction whose numerator has $O(N+D\log Q)$ bits and whose denominator has $O(N)$ bits.
Adding the terms one at a time, the partial sum after $k$ terms has a denominator of $O(kN)$ bits and a numerator of $O(kN+D\log Q)$ bits, so the $k$th addition costs $O(kN(N+D\log Q))$.
Over all $k\le2^D$ terms this is $O(4^DN(N+D\log Q))$.
Subtracting $c_i(a)$ yields $U_i(a;\bq_{-i})$ as a fraction of $b=O(2^D(N+D\log Q))$ bits.
For each player, the test compares the largest $U_i(a;\bq_{-i})$ over $a\in A_i$ with the smallest over $\supp(q_i)$ plus $3/m$, which takes $O(|A_i|)$ comparisons of fractions with $O(b+\log m)$ bits.
There are $M\le N$ queries and $O(M+n)=O(N)$ comparisons, so one candidate costs
\[
 O\bigl(4^D(N+D\log Q+\log m)^2N\bigr)
 \le\exp(O(m))\,\mathcal N^3,
\]
using $N+D\log Q+\log m\le(3+D\log Q)\mathcal N$, which follows from $\log m\le B_\eps+2$, and $D\log Q=O(m\log(m+1))$.

\paragraph{Total.}
Multiplying by the number of candidates and adding the preprocessing gives a total of $\exp(O(m\log(m+1)))\mathcal N^3$ bit operations.
Since $m\le3/\eps+1$, we have $m\log(m+1)=O(\eps^{-1}\log(2+\eps^{-1}))$.
\end{proof}

\subsection{Identical contestants}\label{app:proof:identical}

\identicalFptasTheorem*

\begin{proof}[Proof of \cref{thm:identical-fptas}]
We show that the regret of a symmetric profile is a convex function of the common strategy, minimize it approximately by projected subgradient descent with estimated subgradients, and turn the approximate minimizer into an $\eps$-WSNE.
For $n=1$ any effort maximizing $1-c(a)$ is an exact equilibrium, so assume $n\ge2$ and let $d=n-1$.
Since the explicit input lists every player, $n\le N$.
Normalize costs and discard efforts of cost at least one and dominated efforts as in \cref{sec:approx:core}.
This treats all players alike.
A deviation to a discarded effort earns at most as much as a retained one: an effort of cost at least one earns at most zero, which the retained zero-cost effort guarantees, and a dominated effort earns at most as much as the larger, weakly cheaper effort that dominates it.
It therefore suffices to control gaps on the remaining common menu $\bar A$ of $\bar m\le N$ efforts, whose costs lie in $[0,1)$.
We identify a common mixed strategy with a point $p$ of the simplex $\Delta\subseteq\R^{\bar m}$.

\paragraph{The regret is convex.}
Against $d$ independent rivals who all use $p$, write $V_a(p)$ for the expected prize from effort $a$.
By \eqref{eq:approx:laplace},
\[
 V_a(p)=\int_0^\infty ae^{-at}\Bigl(\sum_xp(x)e^{-tx}\Bigr)^d\,dt
 \quad(a>0),\qquad V_0(p)=\frac{p(0)^d}n
\]
when zero is on the menu.
The inner sum is linear in $p$ with values in $[0,1]$, and $u\mapsto u^d$ is convex on $[0,1]$, so both expressions are convex in $p$.
If all players use $p$, the prize shares sum to one at every outcome and the players are exchangeable, so each player's expected prize is $\sum_ap(a)V_a(p)=1/n$.
The regret of the symmetric profile is therefore
\[
 G(p)=\max_a\bigl(V_a(p)-c(a)\bigr)+p^\top c-\frac1n
     =\sum_bp(b)\Bigl[\max_a\bigl(V_a(p)-c(a)\bigr)-\bigl(V_b(p)-c(b)\bigr)\Bigr]\ge0 .
\]
It is the maximum of finitely many convex functions plus a linear one, hence convex.
Its minimum over $\Delta$ is zero.
Indeed, the correspondence that maps $p$ to the set of mixed best responses against $d$ rivals using $p$ has nonempty convex values and a closed graph, because each $V_a$ is continuous.
By Kakutani's theorem it has a fixed point $p^*$, and then $G(p^*)=0$.

\paragraph{Estimating payoffs and subgradients.}
Let $\sigma\in(0,1]$ be rational and put $P_0=\lceil64n/\sigma\rceil$ and $J_0=nP_0^2$.
Fix a positive effort $a$ and let $u=a/(nP_0)$.
Map each rival effort $x$ to the integer $\lfloor x/u\rfloor$ and add these integers over the rivals, capping the running sum at $J_0$.
If the final count is $j$, estimate the share by $nP_0/(nP_0+j)=a/(a+ju)$.
For a rival total $S$, either the cap was not reached, in which case $0\le S-ju<du$ and
\[
 0\le\frac a{a+ju}-\frac a{a+S}=\frac{a(S-ju)}{(a+ju)(a+S)}\le\frac{S-ju}a
 <\frac{du}a<\frac1{P_0},
\]
or $j=J_0$, in which case $S\ge J_0u$ and both the true share and the estimate lie in $[0,1/(1+P_0)]$.
Thus the estimate errs by less than $1/P_0$ for every tuple of rival efforts.
The distribution of the capped count under $d$ independent draws from $p$ is computed by adding one draw at a time, using states $0,\ldots,J_0$; this takes $O(dJ_0\bar m)$ arithmetic operations and yields an estimate $\hat V_a(p)$ with $|\hat V_a(p)-V_a(p)|<1/P_0$.

By the product rule, $\partial V_a/\partial p(b)=d\cdot\E\,\pi(a;b,X_2,\ldots,X_d)$, where one rival is fixed at $b$ and the other $d-1$ rivals draw independently from $p$.
The same dynamic program with one rival fixed at $b$ and $d-1$ random draws estimates $\E\,\pi(a;b,X_2,\ldots,X_d)$ to within $1/P_0$, hence the partial derivative to within $d/P_0$.
For $a=0$ we use the exact values $V_0(p)=p(0)^d/n$ and $\partial V_0/\partial p(0)=dp(0)^{d-1}/n$ (all other partial derivatives of $V_0$ vanish).

\paragraph{An approximate subgradient.}
Let $\hat a$ maximize $\hat V_a(p)-c(a)$, and let $\hat g$ be the estimated gradient of $V_{\hat a}$ at $p$ plus the cost vector $c$.
Each coordinate of $\hat g$ lies in $[0,d+1)$, so $\|\hat g\|_2\le(n+1)\sqrt{\bar m}$.
Since the estimates err by less than $1/P_0$, the true payoff of $\hat a$ is within $2/P_0$ of the true maximum.
For every $v\in\Delta$, convexity of $V_{\hat a}$ gives
\[
 G(v)\ge V_{\hat a}(v)-c(\hat a)+v^\top c-\frac1n
 \ge G(p)-\frac2{P_0}+\bigl(\nabla V_{\hat a}(p)+c\bigr)^\top(v-p).
\]
Replacing $\nabla V_{\hat a}(p)$ by its estimate changes the inner product by at most $(d/P_0)\|v-p\|_1\le2d/P_0$.
Hence
\begin{equation}\label{eq:identical:subgradient}
 G(v)\ge G(p)+\hat g^\top(v-p)-\frac{2n}{P_0}
 \qquad\text{for every }v\in\Delta .
\end{equation}

\paragraph{Projected subgradient descent.}
Put $\gamma=\sigma/(16(n+1)^2\bar m)$, $\zeta=\gamma\sigma/16$, $\Gamma=\lceil16\bar m/(\gamma\sigma)\rceil$ and $T_0=\lceil8/(\gamma\sigma)\rceil$.
Start from a pure strategy $p_0$ and let $p_{t+1}$ be obtained by projecting $p_t-\gamma\hat g_t$ Euclidean-orthogonally onto $\Delta$ and then moving to a point of $\Delta\cap\Gamma^{-1}\Z^{\bar m}$ within $1/\Gamma$ in every coordinate (round every coordinate down to a multiple of $1/\Gamma$ and add $1/\Gamma$ to as many coordinates as needed to restore the total).
The rounding moves the point by at most $\sqrt{\bar m}/\Gamma\le\zeta$ in Euclidean norm.
Let $p^*$ minimize $G$.
Projection onto the convex set $\Delta$ does not increase the distance to $p^*$, and points of $\Delta$ are at distance at most $\sqrt2$ from $p^*$.
Hence, by \eqref{eq:identical:subgradient} with $v=p^*$ and $G(p^*)=0$,
\[
 \|p_{t+1}-p^*\|_2^2
 \le\|p_t-p^*\|_2^2-2\gamma\Bigl(G(p_t)-\frac{2n}{P_0}\Bigr)
     +\gamma^2(n+1)^2\bar m+4\zeta .
\]
Summing over $t<T_0$ and using $\|p_0-p^*\|_2^2\le2$,
\[
 \min_{t<T_0}G(p_t)
 \le \frac1{\gamma T_0}+\frac{\gamma(n+1)^2\bar m}{2}
                 +\frac{2n}{P_0}+\frac{2\zeta}{\gamma}
 \le\frac\sigma8+\frac\sigma{32}+\frac\sigma{32}+\frac\sigma8=\frac{5\sigma}{16}.
\]
Using the payoff estimates, compute $\hat G(p_t)=\max_a(\hat V_a(p_t)-c(a))+p_t^\top c-1/n$, which is within $1/P_0$ of $G(p_t)$, and select an iterate of least $\hat G$.
Its true regret exceeds $\min_tG(p_t)$ by at most $2/P_0\le\sigma/32$, so it is below $\sigma$.

\paragraph{Running time.}
There are $T_0$ iterations, each with $O(\bar m^2)$ runs of the dynamic program and one projection.
All iterates have denominator $\Gamma$, so the state masses of the dynamic program have denominators dividing $\Gamma^d$, and the estimated shares have denominators at most $nP_0+J_0$.
Every estimate, and hence $\hat g_t$, is therefore a rational number whose bit length is polynomial in $n$, $\bar m$, $1/\sigma$ and the encoding lengths of the efforts and costs.
The projection onto $\Delta$ sorts the coordinates and subtracts one rational threshold, so it preserves polynomial bit length, and the grid rounding resets the denominator to $\Gamma$.
Since $P_0$, $J_0$, $\Gamma$ and $T_0$ are polynomial in $n$, $\bar m$ and $1/\sigma$, the whole computation takes time polynomial in $N$ and $1/\sigma$, plus the time polynomial in $B_\eps$ needed to compute $\sigma$ below.

\paragraph{From approximate to well-supported equilibrium.}
Run this algorithm with $\sigma=\eps^2/(128n\bar m)$ to obtain $p$ with $G(p)<\sigma$.
Remove the efforts of probability below $\theta=\eps/(16n\bar m)$ and renormalize; some effort has probability at least $1/\bar m>\theta$, so the result $p'$ is well defined.
By the second expression for $G$, each retained effort $b$ satisfies $\theta\bigl[\max_a(V_a(p)-c(a))-(V_b(p)-c(b))\bigr]\le G(p)<\sigma$, so it is within $\sigma/\theta=\eps/8$ of a best reply against $p$.
The removed mass is at most $\bar m\theta=\eps/(16n)$, which bounds the total variation distance between $p$ and $p'$.
Coupling the $d$ rivals coordinatewise, every pure-deviation prize changes by at most $d\eps/(16n)\le\eps/16$, while costs are unchanged.
Hence for every retained $b$ and every $a\in\bar A$, the gain from deviating from $b$ to $a$ against $p'$ is at most $\eps/8+2\cdot\eps/16\le\eps$.
The profile in which every player uses $p'$ is a symmetric $\eps$-WSNE, and the total time is polynomial in $\mathcal N$ and $1/\eps$.
\end{proof}

\section{Completeness for discrete Tullock contests}\label{app:hardness}

\tullockHardnessTheorem*

\subsection{Membership in \texorpdfstring{$\PPAD$}{PPAD}}\label{app:membership}

\tullockMembershipProposition*

\begin{proof}
We first approximate the prize shares at all pure profiles by a single rational game.
We can evaluate its expected payoffs exactly at any rational product profile.

\paragraph{Approximating the prize rule.}
For a pure profile $\bx$, put $H=\max_j x_j$, $T=\sum_j x_j$ and $K=n\lceil\log_2(8/\eps)\rceil$.
Keep the share $1/n$ at $H=0$.
For $H>0$ use
\[
 \widehat\pi_i(\bx)=\frac{x_i}{nH}\sum_{r=0}^{K-1}\left(1-\frac{T}{nH}\right)^r
 =\frac{x_i}{T}\left[1-\left(1-\frac{T}{nH}\right)^K\right].
\]
Since $H\le T\le nH$, we have $0\le\pi_i-\widehat\pi_i\le(1-1/n)^K\le\eps/8$.
In particular, the approximating shares lie in $[0,1]$.
We subtract costs exactly.

\paragraph{Computing expectations.}
To evaluate effort $a$ of player $i$, fix her draw at $a$ and draw each rival independently from her own marginal.
After the first $j$ draws, write $T_j$ and $H_j$ for their sum and maximum, both initially zero.
For every possible maximum $h$ and $0\le r<K$ maintain
\[
 m_j(h,r)=\E[T_j^r\ind_{\{H_j=h\}}].
\]
Initialize $m_0(0,0)=1$ and all other entries to zero, with zeroth powers equal to one.
For each next draw $x$ of probability $p$, add
\[
 p\sum_{s=0}^{r}\binom{r}{s}x^{r-s}m_j(h,s)
 \quad\text{to}\quad m_{j+1}(\max\{h,x\},r).
\]
This is the binomial expansion of $(T_j+x)^r$ and accounts for ties at the maximum.
For each $h>0$, the formula for $\widehat\pi_i$ at $H=h$ and $x_i=a$ is a polynomial in $T$ of degree less than $K$.
Weighting its coefficients by $m_n(h,r)$, summing over $h>0$ and adding $m_n(0,0)/n$ gives the expected share.

There are at most $M+1$ maxima, and $K$ is polynomial in $N+B_\eps$.
If $D_p$ and $D_x$ are the products of the denominators of the probabilities and efforts, respectively, each moment has denominator dividing $D_pD_x^K$ and magnitude at most $(1+\sum_j\max A_j)^K$.
The polynomial coefficients use powers of $nh$ of degree at most $K$ in their denominators and binomial coefficients of order at most $K$.
Thus all operations, including the sum over maxima, take polynomial bit time in the instance, accuracy and profile lengths.

\paragraph{From a weak fixed point to a well-supported equilibrium.}
Let $v_{ia}(\bp)$ be the resulting expected payoff for effort $a$ and let $\Delta$ be the product of the players' probability simplices.
Write $\bq=F(\bp)$ for the Euclidean projection of $\bp+v(\bp)$ onto $\Delta$.
For each player $i$ there is a threshold $\lambda_i$ such that
\[
 q_i(a)=\max\{0,p_i(a)+v_{ia}(\bp)-\lambda_i\},
 \qquad \sum_a q_i(a)=1 .
\]
Sorting each player's coordinates and solving the sum constraint on the positive coordinates computes $F$ exactly in polynomial time.
If two profiles differ by at most $\rho$ in maximum norm, the sum of their marginal total variation distances is at most $M\rho/2$.
Coupling the draws independently across players therefore changes each $v_{ia}$ by at most $M\rho/2$, since the share is bounded by one and the cost is fixed.
Changing all inputs to a simplex projection by at most $u$ changes its threshold by at most $u$, by the sum constraint.
Thus $F$ is $(M+2)$-Lipschitz in maximum norm.

The domain is a rational polytope of polynomial description length, and $F$ is polynomially computable and polynomially continuous.
By \citet[Proposition~2.2(ii)]{etessami2010}, finding a rational $\bp\in\Delta$ with
$\|\bq-\bp\|_\infty\le\delta=\eps/(2(M+2))$ is in $\PPAD$.
Return the \emph{projected} profile $\bq$.
For every $a$ the projection formula gives $v_{ia}(\bp)\le\lambda_i+\delta$, and for every $b\in\supp(q_i)$ it gives $v_{ib}(\bp)\ge\lambda_i-\delta$.
Moving from $\bp$ to $\bq$ therefore gives
\[
 v_{ia}(\bq)-v_{ib}(\bq)\le 2\delta+M\delta=\eps/2 .
\]
Replacing the two approximated payoffs by their true values adds at most $\eps/4$ to the gap.
Hence $\bq$ is an $\eps$-WSNE and thus an $\eps$-NE.

For a polynomial-time verifiable search relation, accept a rational profile of polynomial encoding length if its supported gaps (for WSNE) or regrets (for approximate NE) in the rational game are at most $3\eps/4$.
Since each gap or regret changes by at most $\eps/4$, this test accepts every such profile meeting the original $\eps/2$ guarantee and certifies the original $\eps$ guarantee for every accepted profile.
The displayed bound shows directly that $\bq$ passes the test.
The hardness proof below works for every profile satisfying the original $\eps$ guarantee, irrespective of how it is certified.
\end{proof}

\subsection{From contests to a structured matrix game}
For hardness we show how to read a solution of Pure-Circuit from any sufficiently accurate contest equilibrium.
First we recover an approximate symmetric equilibrium of a matrix game from the probabilities of choosing efforts above base.
We then enforce prescribed total probabilities at ordered effort levels and use the split at each level to enforce the circuit gates.
All data and profiles use binary encoding.
Give each action $s$ of a symmetric matrix game an amplitude $a_s>0$, a bias $2\le v_s\le3$, and an owner $i(s)\in\{1,\dots,n\}$.
All owners have at least one action.
Fix $0<d\le1/(n+1)$.
The payoff matrix is
\begin{equation}\label{eq:hardness:matrix}
 M_{st}=v_s+\ind_{i(s)\ne i(t)}
     \left(d-\frac{a_t}{a_s+a_t}\right).
\end{equation}
Intuitively, $M_{st}$ is, up to scaling, the gain of contestant $i(s)$ from switching to the high effort of action $s$ when the only other high effort is that of action $t$: the bias reflects the cost of the high effort and the interaction term the share of the prize lost to the rival.
Both players use $y$ in the symmetric profile of the bimatrix game $(M,M^T)$.
In a symmetric $\eta$-WSNE every supported action $s$ satisfies $(My)_s\ge\max_t(My)_t-\eta$.
The owner $i(s)$ corresponds to the contestant whose menu contains the effort for action $s$.
Repeated amplitudes under the same owner may be merged by keeping an action of maximum bias, because the discarded row is weakly inferior and the discarded and retained columns are identical.

\begin{lemma}\label{lem:hardness:contest-matrix}
Given a game of form \eqref{eq:hardness:matrix} and an accuracy $0<\eta\le1$, one can construct an explicit Tullock contest with $n+1$ players in polynomial bit time.
From any $\eps$-NE of that contest, one can compute a symmetric $\eta$-WSNE of the matrix game in polynomial bit time.
The reciprocal of $\eps$ is polynomial in the number of input actions, $1/d$ and $1/\eta$.
\end{lemma}

\begin{proof}
We construct the contest, prune an $\eps$-NE to a $\delta$-WSNE, show that a guard player fixes the total probability of play above base at a small prescribed level, and then compare the contestants' payoffs with the matrix-game payoffs.

\paragraph{Construction.}
The interaction term in a matrix entry comes from the prize share when two contestants play above base.
We add a contestant whose incentives control the probability that anyone else plays above base.
This allows us to estimate each payoff by considering at most one rival above base and bounding the contribution of the other outcomes.
Rescale all $a_s$ by the same factor so that $\min_s a_s=1$.
Put $\tau=\eta/10^4$, $\delta=d\tau^2$.
Each ordinary player has base effort 1 of cost zero.
Ordinary player $i$ can also choose effort $T a_s$ at cost $1-d-\tau v_s$ for each action $s$ with $i(s)=i$.
The extra player, called the guard, has base effort $1/d-n$ of cost zero.
At all bases the total effort is $B=1/d$, each ordinary share is $d$ and the guard share is $d_g=1-nd\ge d$.
Its high effort $H$ costs $1-d_g+d_g\tau$.
Choose integers $T,H$ with $L=T\max_s a_s$ such that
\begin{equation}\label{eq:hardness:effort-error}
 \alpha=\frac{B}{T}+\frac{(n+1)L}{H}\le d\tau^2.
\end{equation}
For instance, round up $2B/(d\tau^2)$ for $T$ and $2(n+1)L/(d\tau^2)$ for $H$.
If $\bar m$ counts all menu entries of the constructed contest, use $\eps=\delta^2/(8\bar m)$.
All numbers have polynomial bit length.

\paragraph{From an $\eps$-NE to a $\delta$-WSNE.}
In each output marginal delete actions of probability below $\sigma=\delta/(4\bar m)$ and renormalize.
Some action remains in every marginal.
Each retained action was within $\eps/\sigma=\delta/2$ of a best reply.
The sum of the marginal total variation distances is at most $\bar m\sigma$.
A product coupling changes the expected prize on any pure deviation by at most $\bar m\sigma$, since shares are in $[0,1]$.
Its cost is unchanged.
Thus the new profile is a $\delta$-WSNE.
We use this profile for the rest of the proof.

\paragraph{The guard fixes total activity.}
Write $p_s$ for the probability of effort $T a_s$, $P=\sum_s p_s$, $r$ for the probability that some ordinary player chooses a nonbase effort, and $g$ for the guard's high probability.
Let $G$ be the guard's high minus base expected net payoff.
All ordinary efforts lie in $[1,L]$, so the guard's high share always lies in $[1-nL/H,1]$.
If every ordinary player is at her base, the guard's base share is exactly $(1/d-n)/B=d_g$.
Otherwise some ordinary effort is at least $T\min_sa_s=T$, and the guard's base share lies in $[0,B/T]$.
Since the ordinary players draw independently of the guard, $(1-r)d_g\le\E[\text{base share}]\le(1-r)d_g+rB/T$.
Subtracting the cost $1-d_g+d_g\tau$ of $H$ and using \eqref{eq:hardness:effort-error},
\begin{equation}\label{eq:hardness:guard-gap}
 d_g(r-\tau)-\alpha\le G\le d_g(r-\tau).
\end{equation}

Suppose $r>2\tau$.
Then $G>d_g\tau-\alpha\ge d(\tau-\tau^2)>\delta$, so the guard's base is not supported and the guard plays $H$ with probability one.
Against $H$, an ordinary high effort has share at most $L/H\le\alpha$ and cost at least $1-d-3\tau\ge1/4$, so its utility is negative, while the base has cost zero and nonnegative utility.
The $\delta$-WSNE condition then excludes every ordinary high effort, so $r=0$, a contradiction.
Therefore $r\le2\tau$.
Write $P_i$ for the probability that ordinary player $i$ leaves her base.
Independence gives $1-r=\prod_i(1-P_i)$, hence $P=\sum_iP_i\le-\log(1-r)\le r/(1-r)\le4\tau$.
In particular every ordinary base is supported.

At least one ordinary high effort is supported.
Otherwise $r=0$, so $G\le-d_g\tau<-\delta$ by \eqref{eq:hardness:guard-gap}, and the guard plays its base with probability one.
Then every player is at her base, and an ordinary high effort $Ta_s$ would earn the share $Ta_s/(Ta_s+B-1)\ge1-B/T$ instead of the base share $d$, at cost $1-d-\tau v_s\le1-d-2\tau$.
Its gain over the supported base would be at least $2\tau-B/T\ge2\tau-d\tau^2>\delta$, a contradiction.

Next we bound the gain $D_s$ of a supported high effort $Ta_s$ over its owner's base, conditioning on the guard.
If the guard is at its base, the high share is at most one, and the base share equals $d$ whenever no other ordinary player leaves her base, an event of probability at least $1-r$.
The conditional gain is therefore at most $1-d(1-r)-(1-d-\tau v_s)\le3\tau+dr\le4\tau$.
If the guard plays $H$, the high share is at most $L/H\le\alpha$, the base share is nonnegative, and the conditional gain is at most $\alpha-(1-d-3\tau)\le-1/4$.
Since the high effort is supported and the base is a deviation, $-\delta\le D_s\le(1-g)4\tau-g/4$, so $g\le4(4\tau+\delta)\le20\tau$.
In particular the guard's base is supported, so $G\le\delta$, and \eqref{eq:hardness:guard-gap} gives $r\le\tau+(\delta+\alpha)/d_g\le\tau+2\tau^2$.

Suppose $g=0$.
Moving any ordinary player from her base to a high effort $Ta_s$ never lowers her share, and raises it from $d$ to at least $1-B/T$ when all other players are at their bases, an event of probability at least $1-r$.
Her expected net gain is at least
\[
 (1-r)\Bigl(1-d-\frac BT\Bigr)-(1-d-\tau v_s)
 \ge2\tau-r-\frac BT\ge\tau-2\tau^2-d\tau^2>\delta,
\]
which contradicts the support of the ordinary bases.
Hence $0<g<1$, the guard plays both efforts, and $|G|\le\delta$.
By \eqref{eq:hardness:guard-gap}, $|r-\tau|\le(\delta+\alpha)/d_g\le2\tau^2$.
Finally, Bonferroni's inequalities applied to $1-r=\prod_i(1-P_i)$ give $P-\sum_{i<j}P_iP_j\le r\le P$, so $0\le P-r\le P^2/2\le8\tau^2$.
We have proved the bounds
\begin{equation}\label{eq:hardness:activity}
 |P-\tau|\le10\tau^2,\qquad 0<g\le20\tau.
\end{equation}

\paragraph{The decoded best replies.}
For an ordinary action $s$ with owner $i=i(s)$, let $D_s$ be the expected net gain of the effort $Ta_s$ over the owner's base.
Call an opponent of $i$ \emph{exceptional} in a realization if it is not at its base, and let $\Gamma\in[0,1]$ be the gross gain of $i$, that is, the share of $Ta_s$ minus the share of the base, in that realization.
We compare $\Gamma$ with the expansion
\[
 \hat\Gamma=(1-d)+\sum_{t\in\mathcal E}\Delta_{st},
 \qquad
 \Delta_{st}=d-\frac{a_t}{a_s+a_t},\qquad \Delta_{s,\mathrm{guard}}=-(1-d),
\]
where $\mathcal E$ lists the actions played by the exceptional opponents.
If no opponent is exceptional, the high share lies in $[1-B/T,1]$ and the base share is $d$, so $|\Gamma-\hat\Gamma|\le B/T\le\alpha$.
If exactly one ordinary opponent is exceptional, playing $Ta_t$, the remaining efforts total at most $B$.
The high share is then within $B/T$ of $a_s/(a_s+a_t)$ and the base share is at most $1/T$, so $|\Gamma-\hat\Gamma|\le2B/T\le3\alpha$.
If only the guard is exceptional, then $\hat\Gamma=0$ and $0\le\Gamma\le L/H\le\alpha$.
If $j\ge2$ opponents are exceptional, then $\hat\Gamma\in[1-d-j,1-d+jd]$ and $\Gamma\in[0,1]$, so $|\Gamma-\hat\Gamma|\le j+1\le3\binom j2$.
By independence, the expected number of exceptional pairs is at most $(P+g)^2/2$.
Hence $\E|\Gamma-\hat\Gamma|\le\alpha+3\alpha(P+g)+\frac32(P+g)^2$.
By linearity, $\E\hat\Gamma=(1-d)+\sum_{i(t)\ne i}\Delta_{st}p_t-(1-d)g$, and the high effort costs $1-d-\tau v_s$.
Using $P+g\le22\tau$ and $\alpha\le d\tau^2$,
\begin{equation}\label{eq:hardness:linearization}
 \left|D_s-\tau v_s+(1-d)g-
   \sum_{i(t)\ne i(s)}\!\left(d-\frac{a_t}{a_s+a_t}\right)p_t\right|
 \le (1+3(P+g))\alpha+2(P+g)^2\le1200\tau^2.
\end{equation}

Return $y_s=p_s/P$, which is well defined because $P\ge\tau-10\tau^2>0$, and put $\lambda=(1-d)g/\tau$.
Divide \eqref{eq:hardness:linearization} by $\tau$ and write $p_t=Py_t$.
Since $|\Delta_{st}|\le1$, $\sum_ty_t=1$ and $|P/\tau-1|\le10\tau$ by \eqref{eq:hardness:activity}, replacing $P/\tau$ by one costs at most $10\tau$.
With $(My)_s=v_s+\sum_{i(t)\ne i(s)}\Delta_{st}y_t$ this gives
\[
 \left|D_s/\tau-(My)_s+\lambda\right|\le1210\tau .
\]
For every $s$, $D_s\le\delta$ because its owner's base is supported.
For every $s$ with $y_s>0$, the effort $Ta_s$ is supported, so also $D_s\ge-\delta$.
Hence, for such $s$ and every action $t$,
\[
 (My)_t-(My)_s\le\frac{2\delta}\tau+2420\tau=(2d+2420)\tau<\eta ,
\]
since $\tau=\eta/10^4$.
Thus $y$ is a symmetric $\eta$-WSNE of the matrix game.
\end{proof}

\subsection{Enforcing probability totals at ordered sites}
The matrix games we need are best described through an intermediate problem.
Its \emph{sites} correspond to effort levels, ordered by amplitude, and its \emph{resources} to owners.
The allocation $x_{ij}$ is the probability of resource $i$'s action at site $j$, the supply $D_j$ is the prescribed total probability at site $j$, and the score below is the part of an action's payoff that distinguishes the resources at the same site.
\Cref{lem:hardness:site-totals} shows that a matrix game of form \eqref{eq:hardness:matrix} enforces the supplies, and \cref{app:hardness:circuit} encodes a circuit in the scores.

There are $J$ ordered sites.
Site $j$ has supply $D_j>0$ and a nonempty set of eligible resources.
The resource set is their union.
Write $x_{ij}$ for the allocation to eligible resource $i$ and $X_i=\sum_j x_{ij}$ for its total.
The score of resource $i$ at site $j$ is
\begin{equation}\label{eq:hardness:site-score}
 w_{ij}+\sum_{t>j}x_{it}+\tfrac12 x_{ij}-dX_i.
\end{equation}
A solution uses exactly the prescribed supplies.
At each site every resource receiving positive mass must have score within the specified tolerance of the best eligible score.
The term involving $X_i$ sees the final allocation, including sites lower in the order.

\begin{lemma}\label{lem:hardness:site-totals}
Suppose $D=\sum_jD_j\le d/[1024(J+1)]$ and $|w_{ij}|\le D$.
Use one owner per resource and one additional owner called the hub, for a total of $n$ owners.
Fix $0<d\le1/(n+1)$.
For $0<\xi\le\min_j D_j/10$, an explicit game of form \eqref{eq:hardness:matrix} transforms every symmetric $(\xi/2)$-WSNE to a solution of \eqref{eq:hardness:site-score} with tolerance $(2J+1)\xi$.
All computations take polynomial bit time.
\end{lemma}

\begin{proof}
We construct a matrix game with a hub player, show that every approximate equilibrium uses all hub actions, and read the site allocation off the remaining mass.

\paragraph{Construction.}
We place a hub action on either side of each site.
The two actions compete with all other sites in the same way, so their payoff difference measures how far the mass at this site is from its prescribed supply.
We choose the biases so that the hub must use every one of these actions.
Let $C_j=\sum_{t\le j}D_t$, $C_0=0$, $v_0=5/2$, and $\hat v=v_0-D$.
Choose $R=\lceil4/\xi\rceil$.
The hub has actions $h_j$ for $0\le j\le J$, of amplitude $R^{2j}$ and bias $v_0-C_j$.
Each eligible $(i,j)$ is an action owned by resource $i$, with amplitude $R^{2j-1}$ and bias $\hat v-d/2-8jD+w_{ij}$.
These biases lie in $[2,3]$ because there are at least two owners, so $d\le1/3$, and $(8J+2)D\le d/64$.
In \eqref{eq:hardness:matrix}, replace $a_t/(a_s+a_t)$ by one when $t$ has higher amplitude, zero when lower, and $1/2$ when equal.
Distinct amplitudes differ by a factor of at least $R$, so this changes each entry, and hence each payoff $(My)_s$, by at most $1/(R+1)\le\xi/4$.
A symmetric $(\xi/2)$-WSNE of the original game is therefore a symmetric $\xi$-WSNE of this ordered game, and from now on we work with the ordered game.

\paragraph{Scores in the ordered game.}
Let $Q_j=\sum_i x_{ij}$ be the mass on site $j$, $X=\sum_jQ_j$ the total site mass and $Y_H=1-X$ the hub mass.
Let $F_j$ be the hub mass on $h_j,\ldots,h_J$ and $Z_i=\sum_tx_{it}$ the mass of resource $i$.
Hub actions share an owner and do not interact.
A site action at site $t$ has amplitude $R^{2t-1}$, which exceeds the amplitude $R^{2j}$ of $h_j$ exactly when $t>j$; hub and site amplitudes never coincide.
Hence the score of $h_j$ is
\begin{equation}\label{eq:hardness:hub-payoff}
 v_0-C_j+\sum_{i,t}x_{it}\bigl(d-\ind_{t>j}\bigr)
 =v_0-C_j+dX-\sum_{t>j}Q_t .
\end{equation}
For a site action $(i,j)$, the actions of other owners are all hub actions and the site actions of other resources, with total mass $1-Z_i$.
Among them, $h_t$ has higher amplitude exactly when $t\ge j$, and a site action at site $t$ has higher amplitude when $t>j$ and equal amplitude when $t=j$.
The score of $(i,j)$ is therefore
\begin{equation}\label{eq:hardness:site-payoff}
 \underbrace{\hat v-\frac d2-8jD+d-F_j-\sum_{t>j}Q_t-\frac{Q_j}2}_{\text{common to site }j}
 +\underbrace{w_{ij}+\sum_{t>j}x_{it}+\frac{x_{ij}}2-dZ_i}_{\text{score \eqref{eq:hardness:site-score}}} .
\end{equation}
Since $x_{it}\le Q_t$ and $-8jD+w_{ij}<0$, every site action at site $j$ scores at most $\hat v+d/2-dZ_i-F_j\le\hat v+d/2-F_j$.

\paragraph{Why every hub action must be played.}
By \eqref{eq:hardness:hub-payoff}, $h_J$ scores $\hat v+dX$.
If some site action $(i,j)$ is supported, comparing it with $h_J$ gives $\hat v+d/2-dZ_i\ge\hat v+dX-\xi$, so $X\le1/2+\xi/d$ and $Y_H\ge1/2-\xi/d>1/3$, because $\xi\le D/10<d/6$.
If no site action is supported, $Y_H=1$.

Suppose that $h_t$ with $t>0$ is the lowest supported hub action.
Then $F_j=Y_H$ for every $j\le t$, so every action at a site $j\le t$ scores at most $\hat v+d/2-Y_H<\hat v-\xi$, which is more than $\xi$ below the score of $h_J$.
These sites are therefore empty, and \eqref{eq:hardness:hub-payoff} gives $h_0$ a gain of $C_t-\sum_{0<s\le t}Q_s=C_t\ge D_1>\xi$ over $h_t$, contradicting the support of $h_t$.
Consequently $h_0$ is supported.
Since $h_J$ scores $X-D$ more than $h_0$, we obtain $X\le D+\xi\le1.1D$.

Suppose $h_J$ is not supported.
Then $F_J=0$, and an eligible action $(i,J)$ at the top site scores at least
\[
 \hat v-\frac d2-8JD-D+d-dX-\frac X2
 \ge v_0+\frac d2-(8J+2)D-(1+d)X
 \ge v_0+\frac d2-(8J+4)D>v_0+\xi ,
\]
using $\hat v=v_0-D$, $X\le1.1D$ and $(8J+4)D\le d/128$.
The supported action $h_0$ scores $v_0+dX-X\le v_0$, more than $\xi$ below $(i,J)$, a contradiction.
Hence $h_J$ is supported.

Suppose finally that $h_j$ with $0<j<J$ is not supported.
Then $F_j=F_{j+1}$.
Compare any action $(i,j)$ with any action $(i',j+1)$ using \eqref{eq:hardness:site-payoff}.
The biases differ by $8D+w_{ij}-w_{i',j+1}\ge6D$.
The common terms differ by $-(Q_j+Q_{j+1})/2$, and the score terms by at least $-dZ_i-\sum_{t>j+1}x_{i't}-x_{i',j+1}/2$.
Since $Q_j/2+Q_{j+1}/2+x_{i',j+1}/2+\sum_{t>j+1}x_{i't}\le X$, the action $(i,j)$ beats $(i',j+1)$ by at least $6D-(1+d)X\ge6D-1.5D>\xi$.
Site $j$ has an eligible action, so site $j+1$ is empty.
Then $h_j$ beats $h_{j+1}$ by $D_{j+1}-Q_{j+1}=D_{j+1}>\xi$, so $h_{j+1}$ is not supported either.
Repeating the argument shows that $h_J$ is not supported, a contradiction.
The comparisons are between actions of one symmetric matrix game, so they may involve different owners.

\paragraph{Obtaining the site inequalities.}
For $1\le j\le J$ both $h_{j-1}$ and $h_j$ are supported, and by \eqref{eq:hardness:hub-payoff} their scores differ by $Q_j-D_j$.
Hence $|Q_j-D_j|\le\xi$, and in particular $Q_j\ge D_j-\xi>0$.
If $x_{ij}>0$, the action $(i,j)$ is within $\xi$ of every action $(i',j)$ at the same site.
The common terms in \eqref{eq:hardness:site-payoff} cancel, so the score \eqref{eq:hardness:site-score} of $i$ at site $j$ is within $\xi$ of the best eligible score.
Now set $x'_{ij}=x_{ij}D_j/Q_j$.
The supplies become exact, supports are unchanged, and $\sum_{i,j}|x'_{ij}-x_{ij}|=\sum_j|D_j-Q_j|\le J\xi$.
Each score \eqref{eq:hardness:site-score} is a linear function of the allocation with coefficients of absolute value at most one, so it changes by at most $J\xi$, and a difference of two scores by at most $2J\xi$.
Thus $x'$ is a solution with tolerance $(2J+1)\xi$.
All quantities are computed from the matrix-game profile by a polynomial number of rational operations.
\end{proof}

\subsection{Encoding Pure-Circuit at ordered sites}\label{app:hardness:circuit}
This subsection turns a Pure-Circuit instance into an instance of the site problem of \cref{lem:hardness:site-totals}.
Each wire is represented by the final load of a resource, and we show that every solution with tolerance at most $e/4$, for the parameter $e$ chosen below, decodes to a valid assignment of the circuit.

We use the $\PPAD$-completeness of Pure-Circuit with NOR and PURIFY \citep[Corollary~2.2]{deligkas2024pure}.
A wire takes $0$, $1$ or $\bot$.
NOR outputs $0$ if either input is $1$, and $1$ if both inputs are $0$.
PURIFY copies a Boolean input to both outputs and always has at least one Boolean output.
The circuit can have cycles, and every wire has a unique producing gate.

For a negating purification gate, both outputs negate a Boolean input, and at least one output is always Boolean.
Replace each original PURIFY by one negating purification to two fresh wires followed by a unary NOT on each.
Every valid assignment for the replacement restricts to a valid original assignment, including when the original input is $\bot$.

\paragraph{Resources and parameters.}
Give each wire $w$ its own signal resource $W_w$, scratch resource $S_w$, and two private alternatives $A_w,B_w$.
An alternative is shared only by the sites in its own growth sequence below.
Let $n$ be the number of these resources plus the matrix-game hub.
Let $f\ge1$ be the largest number of read sites using one wire as input, or one if that number is zero.
Count both reads of a negating purification.
Choose
\begin{equation}\label{eq:hardness:circuit-params}
 d=\frac1{10^8(n+1)(f+1)},\qquad
 b=\frac{d}{1000(f+1)},\qquad e=b/10.
\end{equation}
We describe the sites with unscaled supplies and biases; the proof of \cref{thm:tullock-hardness} in \cref{app:hardness:proof} scales them down to meet the assumptions of \cref{lem:hardness:site-totals}.
Each site below has exactly two eligible resources and a bias difference: the first resource has this difference as its bias $w_{ij}$ at the site, and the second has bias zero.
By \eqref{eq:hardness:site-score}, mass that a resource receives at higher sites raises its score at lower ones, so the order of the sites determines how earlier allocations influence later ones.

\paragraph{Order of the sites.}
All reads are higher than all scratch growth sites, followed by all seeds and then all wire growth sites.
Within each growth sequence create its sites from highest to lowest in the order given here.
The order between sequences within the same phase may be arbitrary.
\begin{enumerate}
\item For each input $v$ of a NOR output $w$, make a read site of mass $b$ with choices $S_w,W_v$ and bias difference $-d/2$.
Use one such read for NOT.
For the two outputs of a negating purification use one read apiece of their common input with biases $-d/4$ and $-3d/4$.
\item For each $w$, start $L=b$.
While $L<100d$, create a site of mass $L/2$ with choices $S_w,A_w$ and bias difference $-L/2$, and replace $L$ by $3L/2$.
\item For each $w$, create one seed site of mass $20d$, choices $W_w,S_w$ and bias difference $20d$.
\item For each $w$, start $L=20d$.
While $L<1$, create a site of mass $L/2$ with choices $W_w,B_w$ and bias difference $-L/2$, and replace $L$ by $3L/2$.
\end{enumerate}

\paragraph{Proving the gate constraints at every allocation.}
We follow the mass through the four groups of sites in order.
A read assigns mass to a scratch resource according to the input wire's load.
The scratch growth sites amplify a full read.
The seed then switches the mass to the output wire when the scratch is empty, and the wire growth sites amplify a full seed.
Denote a resource's final load by $Y$, and its load strictly above the current site by $P$, with resource subscripts as needed.
A scratch has at most two read sites, scratch growth of total less than $150d-b$, and one seed.
Thus $Y_S<200d$ and $Y_A<150d$.
A wire has at most $fb$ in reads, and total seed plus wire growth less than $1.5$, giving $Y_W<2$, $Y_B<2$.
These bounds allow arbitrary splits.

At a read of threshold $t\in\{1/4,1/2,3/4\}$ the scratch score minus the input wire score equals $d(Y_{W_v}-t)$ with absolute error at most $(f+3)b+200d^2<0.005d$.
Indeed only reads precede it on those resources, the self-mass correction has magnitude at most $b/2$ and $dY_S<200d^2$.
Decode a wire as $0$ for load $\le1/10$, as $1$ for load $\ge9/10$, and as $\bot$ otherwise.
A Boolean $0$ therefore sends the entire read to the input wire, and a $1$ sends it to the scratch.
For any input load, either the threshold-$3/4$ read goes entirely to the wire (load $\le1/2$) or the threshold-$1/4$ read goes entirely to its scratch (load $\ge1/2$).
The relevant gaps exceed $e$.

If at least one full read went to a scratch, then at its first growth site $P_S\ge L$ and $P_A=0$.
With these conditions the scratch's score advantage is at least $L/4-200d^2>e$, even with the most adverse within-site split.
All the site's mass goes to the scratch, preserving the conditions at the next $L$.
Its pre-seed load reaches at least $100d$.
If all reads instead avoided the scratch, $P_S=0$ and the scratch advantage is at most $-L/4+150d^2<-e$.
Every growth site avoids it, leaving zero pre-seed load.
The inequalities use $L\ge b$ and $200d^2<b/10$.

At a seed with zero scratch load above it, the wire's score advantage over the scratch is at least $20d-10d-2d>e$.
With scratch load at least $100d$, this advantage is at most $20d+fb-100d+10d+200d^2<-e$.
Thus the seed puts its whole mass on the wire in the first case and none in the second.

When a full seed went to the wire, $P_W\ge L$ and $P_B=0$ at the first wire growth site.
The wire's advantage there is at least $L/4-2d>e$.
The conditions propagate, yielding final wire load at least one.
If the seed avoided the wire and previous growth sites also avoided it, $P_W\le fb$ and its advantage is at most $-L/4+fb+2d<-e$, since $L\ge20d$.
Its final load is then at most $fb<1/10$.

Consequently, for NOR a single input of $1$ forces a full scratch read and output $0$ regardless of the other input.
Two $0$ inputs leave the scratch empty and force output $1$.
A unary NOT correctly negates a Boolean.
For a negating purification, either Boolean input forces both outputs to its negation.
The two read thresholds guarantee a definite scratch case for at least one of its two outputs on every input.
These conclusions hold simultaneously.
The read score used the input wire's \emph{final} load, so the proof requires no topological order on the circuit.
The ordering is only of sites inside the constructed game.

\subsection{\texorpdfstring{Proof of \cref{thm:tullock-hardness}}{Proof of the hardness theorem}}\label{app:hardness:proof}

\begin{proof}[Proof of \cref{thm:tullock-hardness}]
Membership for both guarantees follows from \cref{prop:tullock-membership} with $\eps=1/N$.
For hardness we combine the three reductions, bound the size of the construction and check the restrictions on the costs.

\paragraph{Correctness of the decoding.}
Let $D_j^0$ be the unscaled site supplies, $D^0=\sum_jD_j^0$.
All unscaled biases have magnitude at most $D^0$.
The growth and seed biases have magnitude equal to their site's supply, and the wire growth supplies in any nonempty circuit total at least $1-20d>d$.
Scale all supplies and biases by
\[
 c=\frac{d}{2048(J+1)(1+D^0)},\qquad
 \xi=\min\left\{\frac{c\min_jD_j^0}{20},
                         \frac{ce}{4(2J+1)}\right\},\qquad
 \eta=\xi/2.
\]
The assumptions of \cref{lem:hardness:site-totals} hold.
Divide its returned allocation by $c$.
All scores scale by the same factor, so the unscaled score tolerance is at most $e/4$, and the argument of \cref{app:hardness:circuit} decodes the wire loads to a valid Pure-Circuit assignment.
\Cref{lem:hardness:contest-matrix} supplies the required symmetric $\eta$-WSNE from every $\eps$-NE of the constructed contest.

\paragraph{Size of the construction.}
There are $O(W\log((f+1)/d))$ sites for $W$ wires, and $f=O(W)$.
The smallest unscaled supply is at least $b/2$, and $D^0=O(W)$.
Equations \eqref{eq:hardness:circuit-params}, \eqref{eq:hardness:effort-error} and the displayed choices give inverse-polynomial $d,b,e,c,\xi,\eta,\tau,\delta,\eps$ as functions of $W$.
An amplitude $R^{2J}$ uses $O(J\log R)$ bits, and \eqref{eq:hardness:effort-error} increases effort lengths by only a polynomial amount.
The construction therefore takes time polynomial in the circuit length, and pruning, normalization, and Boolean decoding take time polynomial in the lengths of the instance and the returned profile.

\paragraph{Inverse-polynomial accuracy.}
The target game length $N$ is at least $W$, so one fixed integer $k$ gives $N^{-k}\le\eps$ for all constructed instances (enlarging $k$ absorbs absolute constants).
Thus computing an $(N^{-k})$-NE is $\PPAD$-hard.
The bound also holds for $(N^{-k})$-WSNE, since every such profile is an $(N^{-k})$-NE.
The constructed contest has $n+1=4W+2$ players, which is at least $\max\{6,W\}$, so the same argument gives a possibly larger fixed integer $k$ with $(n+1)^{-k}\le\eps$; this is the hardness at accuracy inverse polynomial in the number of players stated in \cref{sec:tullock-hardness}.

\paragraph{Integer efforts and increasing costs.}
All amplitudes in the construction are integers with minimum one, and $1/d-n$, $T$, and $H$ are integers.
A site's bias decreases by at least $6D$ between consecutive sites at which the same resource appears.
Hub biases also strictly decrease up the list.
Hence the ordinary high costs $1-d-\tau v_s$ strictly increase with effort and exceed the zero base cost.
The guard's high cost is strictly positive.

The hub's first three efforts are $1,T,TR^2$.
The first increase costs $1-d-\tau v_0>1/2$ by \eqref{eq:hardness:circuit-params}, $\tau\le10^{-4}$ and $v_0=5/2$.
The second increase costs only $\tau D_1<1/2$ and has greater length, so the two consecutive unit prices decrease strictly.
Moreover, the decoded matrix strategy normalizes the surviving probabilities of play above base (\cref{lem:hardness:contest-matrix}).
Since all $J+1$ hub actions must have positive mass by \cref{lem:hardness:site-totals}, the original contest profile must use all $J+1$ corresponding efforts.
At an exact equilibrium, convex costs would allow the hub at most two best replies, since the other players exert positive effort (\cref{lem:intervals:support}).

\paragraph{Accuracy $1/N$.}
To obtain the specific accuracy $1/N$, multiply every listed effort by the same integer $2^{\lceil1/\eps\rceil}$, keeping every listed cost.
This preserves every payoff exactly.
Writing the enlarged integers takes polynomial time in the circuit length since $1/\eps$ is polynomial in $W$.
The enlarged game has length $N'\ge\lceil1/\eps\rceil$.
Every $(1/N')$-NE therefore meets the original decoding tolerance, as does every $(1/N')$-WSNE.
\end{proof}

\subsection{Other inverse-polynomial accuracies}\label{app:hardness:accuracy}
The same rescaling also gives hardness at looser tolerances such as $1/\sqrt{N}$.
Fix an integer $k\ge1$ and take a positive-integer-effort instance of \cref{thm:tullock-hardness} of length $N$.
Multiply every effort by $2^{N^k}$ and keep its cost.
Every prize share, and hence every deviation gain, stays the same.
The enlarged input has length $L\ge N^k$ and can be written in polynomial time for fixed $k$.
A solution at tolerance $1/\lfloor L^{1/k}\rfloor$ therefore has regret at most $1/N$ in the original contest.
The same inequality holds for each supported-action payoff gap under the well-supported guarantee.
Since $k$ can be arbitrarily large, the reduction covers every fixed inverse-power tolerance $L^{-\alpha}$, $\alpha>0$, by choosing $k$ with $1/k\le\alpha$.

\section{Proofs for tabulated aggregative games}\label{app:aggregative}

\aggregativeNoPtasCorollary*

\begin{proof}[Proof of \cref{prop:aggregative-no-eptas}]
Let $A,B\in[0,1]^{m\times m}$ be the payoff matrices of a bimatrix game.
Give both players the action menu $\{1,\ldots,m\}$ and list the totals $\mathcal T=\{2,\ldots,2m\}$.
For row $a$ and column $b$, set
\[
 \phi_1(a,a+b)=A_{ab},\qquad \phi_2(b,a+b)=B_{ab}.
\]
Fill the unused entries with zero.
The two tables have $2m(2m-1)$ entries and can be written in polynomial time.
The payoffs agree at every pure profile, including every profile reached after a unilateral deviation.
Taking expectations under independent mixed strategies therefore preserves each regret and each supported-action gap exactly.

Under ETH for $\PPAD$, there is a constant $\eps_0>0$ such that computing an $\eps_0$-NE of a bimatrix game requires superpolynomial time (\cref{sec:aggregative-separation}).
A PTAS for tabulated aggregative games, run at any fixed accuracy $0<\bar\eps\le\eps_0$, would solve those instances in polynomial time.
Since every $\eps$-WSNE is an $\eps$-NE, a WSNE scheme at the same accuracy would also solve those instances.
\end{proof}

\symmetricAggregativeProposition*

\begin{proof}[Proof of \cref{prop:symmetric-aggregative}]
We use the symmetrization of \citet{griesmer1963symmetric}.
Let $A,B\in[0,1]^{m\times m}$, $m\ge2$, be the payoff matrices of a bimatrix game, and let $A'=(\mathbf 1+A)/2$ and $B'=(\mathbf 1+B)/2$, where $\mathbf 1$ is the all-ones matrix.
These have entries in $[1/2,1]$, and every $\eps$-NE of $(A',B')$ is a $2\eps$-NE of $(A,B)$.
Consider the symmetric game in which both players choose from $\{1,\dots,2m\}$, the row player receives $S_{rc}$ and the column player receives $S_{cr}$ at the pure profile $(r,c)$, where
\[
 S=\begin{pmatrix}0&A'\\B'^\top&0\end{pmatrix}.
\]
Give both players the menu $\{1,\dots,2m\}$, list the totals $\mathcal T=\{2,\dots,4m\}$ and set $\phi(r,r+c)=S_{rc}$, filling unused entries with zero.
Since own action and total determine the rival's action, player~1 receives $S_{rc}$ and player~2 receives $\phi(c,r+c)=S_{cr}$ at every pure profile, so the aggregative game has the same regrets and supported-action gaps as the symmetric game.

Let $(\bm z_1,\bm z_2)$ be an $\eps$-NE of the symmetric game with $\eps\le1/16$.
Split $\bm z_k=(\bm x_k,\bm y_k)$ into its two blocks and let $s_k$ be the total mass of $\bm x_k$.
Player~1 receives $(A'\bm y_2)_i$ from action $i$ of the first block and $(B'^\top\bm x_2)_j$ from action $j$ of the second; player~2 receives $(A'\bm y_1)_i$ and $(B'^\top\bm x_1)_j$.
Let $\alpha_k$ and $\beta_k$ be player $k$'s best payoffs within the first and the second block.
Because the entries of $A'$ and $B'$ lie in $[1/2,1]$, $\alpha_1\ge(1-s_2)/2$ and $\beta_1\ge s_2/2$, so player~1's best payoff is at least $1/4$, while her payoff is at most $w=s_1(1-s_2)+(1-s_1)s_2$.
Hence $w\ge1/4-\eps\ge3/16$, and one of the two products in $w$ is at least $3/32$.

Since $s_1\alpha_1+(1-s_1)\beta_1\le\max\{\alpha_1,\beta_1\}$, player~1's regret is at least
\[
 \bigl[s_1\alpha_1-\bm x_1^\top A'\bm y_2\bigr]
 +\bigl[(1-s_1)\beta_1-\bm y_1^\top B'^\top\bm x_2\bigr].
\]
Both brackets are nonnegative, so each is at most $\eps$.
Likewise $s_2\alpha_2-\bm x_2^\top A'\bm y_1\le\eps$ and $(1-s_2)\beta_2-\bm y_2^\top B'^\top\bm x_1\le\eps$.
If $s_1(1-s_2)\ge3/32$, put $\hat{\bm x}=\bm x_1/s_1$ and $\hat{\bm y}=\bm y_2/(1-s_2)$.
In $(A',B')$ the row player's regret is $[s_1\alpha_1-\bm x_1^\top A'\bm y_2]/(s_1(1-s_2))\le32\eps/3$, and the column player's regret is $[(1-s_2)\beta_2-\bm y_2^\top B'^\top\bm x_1]/(s_1(1-s_2))\le32\eps/3$.
Otherwise $(1-s_1)s_2\ge3/32$, and the same computation applies to $\bm x_2/s_2$ and $\bm y_1/(1-s_1)$ with the two remaining brackets.
In both cases we obtain a $(64\eps/3)$-NE of $(A,B)$ in polynomial time.

Computing an $m^{-1}$-NE of an $m\times m$ bimatrix game with payoffs in $[0,1]$ is $\PPAD$-hard~\citep{chen2009settling}.
Bimatrix games with $m\le3$ can be solved exactly in polynomial time by enumerating supports, so we may assume $m\ge4$.
The table lists $2m(4m-1)\ge6m^2$ values, so $N\ge6m^2$, and $m\ge4$ gives $1/N\le1/(6m^2)\le\min\{1/16,\,3/(64m)\}$.
Hence a $(1/N)$-NE of the symmetric aggregative game yields an $m^{-1}$-NE of $(A,B)$.
Under ETH for $\PPAD$, there is a constant $\eps_0>0$ such that computing an $\eps_0$-NE of a bimatrix game requires superpolynomial time (\cref{sec:aggregative-separation}); a PTAS run at the fixed accuracy $\min\{1/16,3\eps_0/64\}$ would compute one in polynomial time.
Finally, every $\eps$-WSNE is an $\eps$-NE, and a symmetric equilibrium, which always exists, is in particular an equilibrium.
\end{proof}

\section{Equilibria with convex costs}\label{app:intervals}

\paragraph{The integer-range model.}
In the \emph{integer-range model}, player $i$'s menu is the full integer range $A_i=\{0,1,\ldots,B_i\}$, where the cap $B_i\ge0$ is given in binary, and her cost function $c_i$ is given by a description that can be evaluated exactly in polynomial time, or by an exact value oracle that returns $c_i(k)$ on a binary query $k\in A_i$.
The prize rule is that of \cref{sec:model}, including equal sharing at the all-zero profile.
The number of efforts, $B_i+1$, can be exponential in the input length $N$.
We require that $c_i$ be \emph{convex and nondecreasing}, that is, the marginal costs
\[
 \gamma_i(k)=c_i(k+1)-c_i(k),\qquad0\le k<B_i,
\]
are nonnegative and nondecreasing in $k$; after the normalization of \cref{sec:model}, $c_i(0)=0$.
Let $L$ bound the bit lengths of the numerators and denominators of all cost values.
For costs evaluable in polynomial time, $L$ is polynomial in $N$; with an oracle, we count each query as one step and state running times in terms of $n$, $L$ and the caps.
Let $W=\sum_iB_i$ and $B_{\max}=\max_iB_i$.
An output strategy is described by listing the efforts in its support and their probabilities.

\Needspace{10\baselineskip}
\integerRangeTheorem*

\paragraph{Outline of the proof.}
\Cref{app:intervals:support} shows that some equilibrium has every player pure or mixing over two consecutive efforts, and that a deviation needs to be compared only with the neighboring efforts.
\Cref{app:intervals:crossing} defines, for each total effort $t$, the effort $\lambda_i(t)$ beyond which a further unit is unprofitable for player $i$, handles totals zero and one directly, and otherwise finds by binary search a critical total $T$.
At $T$ there is a pure equilibrium unless the interval $[\lambda_i(T),\lambda_i(T-1)]$ is empty for some player, which happens for at most one player.
In that case, \cref{app:intervals:mixing} lets this player mix between two consecutive efforts, with at most one other player mixing as well.
\Cref{app:intervals:bits} computes all quantities exactly and bounds the running time, which completes the proof.

\subsection{Consecutive supports}\label{app:intervals:support}

The structural ingredient is the support property of \citet{bilo2026mixed}, which they prove for a common menu and costs proportional to effort.
We extend it to player-specific menus and convex nondecreasing costs.
In this subsection menus are arbitrary finite sets $A_i\subseteq\Q_{\ge0}$; two efforts of $A_i$ are \emph{consecutive} if no effort of $A_i$ lies strictly between them, and costs are convex and nondecreasing if their linear interpolation between consecutive efforts is.

\begin{lemma}\label{lem:intervals:support}
Suppose all costs are convex and nondecreasing.
Against fixed strategies of the other players, an effort is a best response if its expected utility is at least that of each consecutive effort.
There is a Nash equilibrium in which every player either plays a pure strategy or mixes over two consecutive efforts.
\end{lemma}

\begin{proof}
Fix player $i$ and the other players' strategies, let $S$ be her rivals' random total effort, and assume $|A_i|\ge2$.
Extend $c_i$ by linear interpolation; the extension is convex and nondecreasing.
For real $a>0$ let $v(a)=\E[a/(a+S)]$.
Differentiating twice under the expectation,
\[
 v''(a)=-2\E\Bigl[\frac S{(a+S)^3}\Bigr]\le0,
\]
with strict inequality if $\Pr[S>0]>0$.
Hence $a\mapsto v(a)-c_i(a)$ is concave on $(0,\infty)$, and strictly concave if $\Pr[S>0]>0$.
If $0\in A_i$, the utility of effort zero is $\Pr[S=0]/n-c_i(0)$, whereas $v(a)\to\Pr[S=0]$ as $a\downarrow0$.
Lowering the value of a concave function at the left endpoint of its domain preserves concavity and strict concavity.
The expected utility of player $i$ is therefore the restriction to $A_i$ of a concave function on the convex hull of $A_i$.

For a concave function, if some effort farther from $a$ in one direction has higher utility than $a$, so does the consecutive effort in that direction.
This proves the best-response criterion.
If $\Pr[S>0]>0$, strict concavity implies that an effort strictly between two best responses would be strictly better than both, so there are at most two best responses and they are consecutive.
If $S=0$ with probability one, a positive effort $a$ earns $1-c_i(a)$.
When $c_i$ is strictly increasing, the smallest positive effort is the only positive effort that can be a best response, and it is consecutive to zero.
Hence, if every cost is strictly increasing, every equilibrium has the stated support structure.

For existence with costs that are only nondecreasing, let $b_i$ be the largest effort that minimizes $c_i$, and delete the efforts below $b_i$.
Each deleted effort costs as much as $b_i$ and earns no larger prize share against any efforts of the others, so it is weakly dominated by $b_i$.
The consecutive slopes of $c_i$ are nonnegative and nondecreasing, so all zero slopes precede all positive slopes, and $c_i$ is strictly increasing on the remaining suffix of $A_i$.
The reduced game is finite and has a Nash equilibrium, which has the stated support structure.
It remains an equilibrium of the original game, because no deleted effort does better than $b_i$, and consecutive efforts of a suffix are consecutive in $A_i$.
\end{proof}

\subsection{Effort bounds at a fixed total}\label{app:intervals:crossing}

Write $u_i(a,s)$ for player $i$'s utility from effort $a$ when her rivals exert total effort $s$.
For $0\le k<B_i$ and $k+s>0$, the gain from raising her effort from $k$ to $k+1$ is
\[
 \Delta_i(k,s)=u_i(k+1,s)-u_i(k,s)=\frac s{(k+s)(k+s+1)}-\gamma_i(k).
\]
This gain depends only on the player's own effort and the total effort $t=k+s$.
For integers $t\ge1$ and $0\le k<B_i$ put
\[
 \psi_i(t,k)=\frac{t-k}{t(t+1)}-\gamma_i(k),
\]
so that $\Delta_i(k,s)=\psi_i(k+s,k)$.
Since $\gamma_i$ is nondecreasing, $\psi_i(t,k)$ is strictly decreasing in $k$.
Let
\begin{equation}\label{eq:intervals:thresholds}
 \lambda_i(t)=\min\bigl(\{0\le k<B_i:\psi_i(t,k)\le0\}\cup\{B_i\}\bigr)
\end{equation}
be the smallest effort from which a further increment is unprofitable at total $t$, or $B_i$ if every increment is profitable.
Then $\psi_i(t,k)>0$ exactly for $k<\lambda_i(t)$, binary search computes $\lambda_i(t)$ with $O(\log(B_i+1))$ cost queries, and $\psi_i(t,t)=-\gamma_i(t)\le0$ gives $\lambda_i(t)\le\min\{B_i,t\}$.
Let $\Lambda(t)=\sum_i\lambda_i(t)$.

\begin{lemma}\label{lem:intervals:pure}
Let $t\ge2$.
Every pure profile $\bx$ with $\lambda_i(t)\le x_i\le\lambda_i(t-1)$ for all $i$ and $\sum_ix_i=t$ is a Nash equilibrium.
\end{lemma}

\begin{proof}
Since $x_i\le\lambda_i(t-1)\le t-1$, every player's rivals exert positive total effort $t-x_i$.
If $x_i<B_i$, raising the effort by one gains $\Delta_i(x_i,t-x_i)=\psi_i(t,x_i)\le0$ because $x_i\ge\lambda_i(t)$.
If $x_i>0$, lowering it by one gains $-\Delta_i(x_i-1,t-x_i)=-\psi_i(t-1,x_i-1)<0$ because $x_i-1<\lambda_i(t-1)$.
\Cref{lem:intervals:support} excludes all other deviations.
\end{proof}

\paragraph{Totals zero and one.}
If $W=0$ or $n=1$, the all-zero profile is an equilibrium, since costs are nondecreasing and a lone player wins the whole prize at every effort.
Suppose $W>0$, $n\ge2$ and $\Lambda(1)\le1$.
For $B_i>0$ we have $\lambda_i(1)=1$ if $\gamma_i(0)<1/2$ and $\lambda_i(1)=0$ otherwise, so at most one player has $\gamma_i(0)<1/2$.
Let $i_0$ minimize $\gamma_i(0)$ among the players with $B_i>0$.
Convexity gives $c_i(k)\ge k\gamma_i(0)$ for all $k\in A_i$.
If $\gamma_{i_0}(0)\ge1-1/n$, the all-zero profile is an equilibrium: each player earns $1/n$, and any positive effort wins the whole prize at cost at least $1-1/n$.
Otherwise let $i_0$ play one and all others play zero.
Player $i_0$ earns $1-\gamma_{i_0}(0)>1/n$, more than at zero, and larger efforts win the same prize at no lower cost.
Every other player $i$ with $B_i>0$ has $\gamma_i(0)\ge1/2$, so switching to $k\ge1$ gains at most $k/(k+1)-k/2\le0$.

\paragraph{The crossing total.}
Suppose now $\Lambda(1)>1$, which forces $W\ge2$.
Since $\Lambda(W)\le\sum_iB_i=W$, binary search on $\{1,\ldots,W\}$, keeping $\Lambda(\cdot)>\cdot$ at the left endpoint and $\Lambda(\cdot)\le\cdot$ at the right endpoint, finds $T\in\{2,\ldots,W\}$ with
\begin{equation}\label{eq:intervals:crossing}
 \Lambda(T-1)>T-1,\qquad\Lambda(T)\le T .
\end{equation}
No monotonicity of $\Lambda(t)-t$ is needed.
If $\lambda_i(T)\le\lambda_i(T-1)$ for every $i$, choose integers $x_i\in[\lambda_i(T),\lambda_i(T-1)]$ with $\sum_ix_i=T$, which is possible because the lower endpoints sum to $\Lambda(T)\le T$ and the upper endpoints to $\Lambda(T-1)\ge T$.
\Cref{lem:intervals:pure} gives a pure equilibrium.
Otherwise some interval is empty.

\begin{lemma}\label{lem:intervals:majority}
Let $T\ge2$ satisfy \eqref{eq:intervals:crossing}.
At most one player has $\lambda_i(T)>\lambda_i(T-1)$.
For such a player $i_0$, put $a=\lambda_{i_0}(T-1)$ and $s=T-a-1$.
Then $\lambda_{i_0}(T)=a+1$, $a>s\ge0$, and
\[
 \frac s{T(T-1)}\le\gamma_{i_0}(a)<\frac{s+1}{T(T+1)} .
\]
\end{lemma}

\begin{proof}
Since $\lambda_{i_0}(T)>a$, we have $a<B_{i_0}$, $\psi_{i_0}(T-1,a)\le0$ and $\psi_{i_0}(T,a)>0$; also $a\le T-1$, so $s\ge0$.
Substituting $T-a=s+1$ into these two inequalities gives the bounds on $\gamma_{i_0}(a)$.
If $a+1<B_{i_0}$, then
\[
 \psi_{i_0}(T,a+1)=\frac s{T(T+1)}-\gamma_{i_0}(a+1)
 \le\frac s{T(T+1)}-\frac s{T(T-1)}\le0 ,
\]
so $\lambda_{i_0}(T)=a+1$; if $a+1=B_{i_0}$ this is immediate.
Comparing the two bounds on $\gamma_{i_0}(a)$ gives $s(T+1)<(s+1)(T-1)$, that is, $2s<T-1=a+s$, so $a>s$ and $\lambda_{i_0}(T)=a+1>(T+1)/2$.
Two such players would give $\Lambda(T)>T$.
\end{proof}

\subsection{Two mixing players}\label{app:intervals:mixing}

Keep $i_0$, $a>s\ge0$ from \cref{lem:intervals:majority}, and put $t=T-1=a+s$.
Let $i_0$ play $a+1$ with probability $\beta$ and $a$ otherwise.
We choose $\beta$ and the other players' efforts so that the others best respond and exert total effort $s$ or $s+1$, with at most one of them randomizing; that player's probability then makes $i_0$ indifferent.

For $i\ne i_0$ put $\bar B_i=\min\{B_i,s+1\}$ and, for $0\le y<\bar B_i$,
\[
 h_i(y,\beta)=(1-\beta)\psi_i(t,y)+\beta\psi_i(t+1,y).
\]
If the players other than $i_0$ exert total effort $s$ and player $i$ chooses $y$, then $h_i(y,\beta)$ is $i$'s expected gain from raising her effort by one.
It is strictly decreasing in $y$, and also in $\beta$, because
\[
 \frac{\partial h_i}{\partial\beta}=\psi_i(t+1,y)-\psi_i(t,y)
 =\frac{2y-t}{t(t+1)(t+2)}<0
\]
for $y\le s<a$.
Let $\underline k_i(\beta)$ and $\overline k_i(\beta)$ count the indices $y$ with $h_i(y,\beta)>0$ and $h_i(y,\beta)\ge0$, respectively.
By strict decrease in $y$, $h_i(y,\beta)>0$ exactly for $y<\underline k_i(\beta)$ and $h_i(y,\beta)\ge0$ exactly for $y<\overline k_i(\beta)$, and $\overline k_i(\beta)-\underline k_i(\beta)\in\{0,1\}$.

At the endpoints, $\underline k_i(0)=\min\{\lambda_i(T-1),s+1\}$ and $\underline k_i(1)=\min\{\lambda_i(T),s+1\}$.
Subtracting $\lambda_{i_0}(T-1)=a$ and $\lambda_{i_0}(T)=a+1$ in \eqref{eq:intervals:crossing} gives $\sum_{i\ne i_0}\lambda_i(T-1)\ge s+1$ and $\sum_{i\ne i_0}\lambda_i(T)\le s$.
Capping the summands at $s+1$ preserves both inequalities, so
\[
 \sum_{i\ne i_0}\underline k_i(0)\ge s+1,\qquad
 \sum_{i\ne i_0}\underline k_i(1)\le s .
\]
Each $\underline k_i$ is nonincreasing in $\beta$ and drops exactly at the \emph{breakpoints}, where some $h_i(y,\beta)$ vanishes.
Let $\beta^*\in(0,1]$ be the least $\beta$ with $\sum_{i\ne i_0}\underline k_i(\beta)\le s$; it is a breakpoint.
For $\beta<\beta^*$ the sum is at least $s+1$, and every index with $h_i(y,\beta)>0$ for such $\beta$ close to $\beta^*$ has $h_i(y,\beta^*)\ge0$.
Hence
\begin{equation}\label{eq:intervals:fill}
 \sum_{i\ne i_0}\underline k_i(\beta^*)\le s,\qquad
 \sum_{i\ne i_0}\overline k_i(\beta^*)\ge s+1 .
\end{equation}
Choose integers $y_i\in[\underline k_i(\beta^*),\overline k_i(\beta^*)]$ for $i\ne i_0$ with $\sum_{i\ne i_0}y_i=s$.
By the second inequality some $j_0$ has $y_{j_0}<\overline k_{j_0}(\beta^*)$, so $y_{j_0}=\underline k_{j_0}(\beta^*)$ and $h_{j_0}(y_{j_0},\beta^*)=0$; also $y_{j_0}+1\le\bar B_{j_0}\le B_{j_0}$.
Let $\by$ be this profile of the players other than $i_0$, and $\by^+$ the profile obtained by raising $y_{j_0}$ by one.
Their totals are $s$ and $s+1$.

\begin{lemma}\label{lem:intervals:followers}
Against $i_0$'s mixture with probability $\beta^*$, every player other than $i_0$ best responds at both $\by$ and $\by^+$.
This remains true when $j_0$ randomizes independently between $y_{j_0}$ and $y_{j_0}+1$ and the others keep their efforts.
\end{lemma}

\begin{proof}
Player $j_0$ faces the same rivals in both profiles and is indifferent between $y_{j_0}$ and $y_{j_0}+1$, since $h_{j_0}(y_{j_0},\beta^*)=0$; by \cref{lem:intervals:support} both are best responses.
Let $i\notin\{i_0,j_0\}$, so $y_i\le s$ in both profiles.
The choice of $y_i$ gives $h_i(y_i,\beta^*)\le0$ if $y_i<B_i$ and $h_i(y_i-1,\beta^*)\ge0$ if $y_i>0$.
At $\by$ the first inequality excludes raising the effort.
At $\by^+$, lowering the effort to $y_i-1$ returns the players other than $i_0$ to total $s$, so its gain is $-h_i(y_i-1,\beta^*)\le0$.

For the two remaining deviations we use, for $r\ge k$ and $r>0$,
\[
 \Delta_i(k,r+1)-\Delta_i(k,r)=\frac{k-r}{(k+r)(k+r+1)(k+r+2)}\le0 .
\]
For each realization of $i_0$'s effort, player $i$'s rivals exert at least $a>s\ge y_i$.
Raising $i$'s rivals' total by one, from $\by$ to $\by^+$, therefore cannot make raising her effort profitable, and lowering it, from $\by^+$ to $\by$, cannot make lowering her effort profitable.
All consecutive deviations are thus unprofitable in both profiles, and \cref{lem:intervals:support} excludes the others.
Finally, the expected payoffs of $i\notin\{i_0,j_0\}$ are affine in $j_0$'s mixing probability, so these inequalities persist when $j_0$ randomizes, and $j_0$'s own rivals are unaffected.
\end{proof}

It remains to make $i_0$ indifferent.
Let $j_0$ play $y_{j_0}+1$ with probability $\rho$, where
\[
 (1-\rho)\frac s{t(t+1)}+\rho\frac{s+1}{(t+1)(t+2)}=\gamma_{i_0}(a).
\]
The left side is $i_0$'s expected gross gain from raising her effort from $a$ to $a+1$, since her rivals then exert $s$ or $s+1$.
Because $a>s$, the second fraction exceeds the first, and \cref{lem:intervals:majority} (with $T=t+1$) places $\gamma_{i_0}(a)$ in the half-open interval between them.
Hence the equation has a unique solution $\rho\in[0,1)$.
Player $i_0$ is then indifferent between $a$ and $a+1$; since her expected utility is concave in her effort by the proof of \cref{lem:intervals:support}, both are best responses.
With \cref{lem:intervals:followers}, this is a Nash equilibrium in which only $i_0$ and $j_0$ randomize, independently and each between two consecutive integers.

\subsection{Exact computation and running time}\label{app:intervals:bits}

For rational $\beta$, strict decrease in $y$ lets us compute $\underline k_i(\beta)$ and $\overline k_i(\beta)$ by binary search with $O(\log(B_i+1))$ cost queries.
To find $\beta^*$ exactly, note that every breakpoint solves $h_i(y,\beta)=0$ for some $i\ne i_0$ and $0\le y<\bar B_i$, and hence equals
\[
 \theta_i(y)=\frac{(t-y)(t+2)-\gamma_i(y)\,t(t+1)(t+2)}{t-2y}.
\]
The reduced denominator of $\gamma_i(y)$ divides the product of the denominators of $c_i(y+1)$ and $c_i(y)$, so it is at most $2^{2L}$.
Since $1\le t-2y\le t$, the reduced denominator of $\theta_i(y)$ is at most $D_0=2^{2L}t$, and distinct breakpoints differ by at least $D_0^{-2}$.

Start with $\beta_L=0$ and $\beta_R=1$ and bisect, maintaining $\sum_{i\ne i_0}\underline k_i(\beta_L)>s$ and $\sum_{i\ne i_0}\underline k_i(\beta_R)\le s$, so that $\beta_L<\beta^*\le\beta_R$.
Once $\beta_R-\beta_L<D_0^{-2}$, the interval $(\beta_L,\beta_R]$ contains no breakpoint other than $\beta^*$.
Choose $i$ with $\underline k_i(\beta_L)>\underline k_i(\beta_R)$ and put $y=\underline k_i(\beta_R)$.
Then $h_i(y,\beta_L)>0\ge h_i(y,\beta_R)$, so $\theta_i(y)\in(\beta_L,\beta_R]$ is a breakpoint and equals $\beta^*$.
Recomputing $\underline k_i(\beta^*)$ and $\overline k_i(\beta^*)$ for all $i\ne i_0$ accounts for simultaneous ties and determines $\by$ and $j_0$.

The search for $T$ evaluates $\Lambda$ at $O(\log(W+1))$ totals.
Since $t<W$, isolating $\beta^*$ takes $O(\log D_0)=O(L+\log(W+1))$ bisection steps.
Each evaluation of $\Lambda$ and each bisection step takes $O(n\log(B_{\max}+1))$ cost queries, which gives the stated query bound.
All queried efforts, cost values, totals, and dyadic endpoints have bit length polynomial in $L$ and $\log(W+1)$, so $\theta_i(y)$ and the linear equation for $\rho$ give rational probabilities of polynomial bit length.
Choosing efforts inside the intervals $[\lambda_i(T),\lambda_i(T-1)]$ or $[\underline k_i(\beta^*),\overline k_i(\beta^*)]$ with a prescribed sum takes $O(n)$ arithmetic operations: start at the lower endpoints and raise efforts up to the upper endpoints until the sum is reached.
The running time is therefore polynomial in $n$, $L$ and $\log(W+1)$ when queries count as single steps, and polynomial in the input length when each cost evaluation takes polynomial time.
This proves \cref{thm:intervals:main}.

\paragraph{Two mixing players can be necessary.}
Let $n=2$, $B_1=B_2=2$, $c_1(a)=a/10$ and $c_2(a)=2a/5$.
Player~1's unique best responses to efforts $0,1,2$ are $1,2,2$, and player~2's are $1,1,0$.
There is no pure equilibrium, and no equilibrium in which exactly one player mixes, because a player facing a pure strategy has a unique best response.
The profile in which player~1 plays $2$ and player~2 plays $1$, each with probability $3/5$, and otherwise $1$ and $0$, respectively, is an equilibrium.

\subsection{Menus with gaps}\label{app:intervals:gaps}

\Cref{thm:intervals:main} relies on the full integer ranges, not only on convexity.
The algorithm uses unit steps: when one player moves to a consecutive effort, the total effort changes by exactly one, so the search can run over consecutive integer totals, and the efforts of the players who do not randomize can be adjusted to reach any prescribed total.
In the general model, menus may have gaps.
The following example shows that then neither conclusion of the theorem survives, even with linear costs: there need not be an equilibrium with rational probabilities, nor one in which at most two players randomize.

\begin{example}\label{ex:intervals:gaps}
Let $n=3$, $A_1=\{2,8\}$, $A_2=\{0,1\}$, $A_3=\{4,9\}$ and $c_i(a)=\kappa_ia$ with $(\kappa_1,\kappa_2,\kappa_3)=(3/55,2/25,9/235)$.
This contest has a unique Nash equilibrium.
In it all three players randomize, and all three probabilities are irrational.
\end{example}

\begin{proof}
Every profile has total effort at least $2$, so the rule for the all-zero profile plays no role.
Let $p$, $q$ and $r$ be the probabilities of the upper efforts $8$, $1$ and $9$ of players $1$, $2$ and $3$, and let $g_i$ be player $i$'s expected utility from her upper effort minus that from her lower effort.
Expanding the expectations over the four effort pairs of the two rivals gives
\begin{align*}
 g_1(q,r)&=-\frac{11225qr+5610q+68250r-9282}{1531530},\\
 g_2(p,r)&=\frac{3125pr-5400p-4875r+5148}{81900},\\
 g_3(p,q)&=-\frac{295865pq-427700p-259675q+383656}{9597588}.
\end{align*}
A profile is an equilibrium if and only if, for each player, $g_i\le0$ if she plays her lower effort, $g_i\ge0$ if she plays her upper effort, and $g_i=0$ if she randomizes.
Each $g_i$ is affine in each of its two arguments, so its sign on $[0,1]^2$ can be checked at the corners.

Suppose $p=0$.
Then $g_2(0,r)>0$ for all $r\in[0,1]$, so $q=1$; then $g_3(0,1)<0$, so $r=0$; but $g_1(1,0)>0$ contradicts $p=0$.
Similarly, $p=1$ gives $g_2(1,r)<0$, hence $q=0$; then $g_3(1,0)>0$, hence $r=1$; and $g_1(0,1)<0$ contradicts $p=1$.
Thus $0<p<1$ and $g_1(q,r)=0$.
Since $g_1(q,0)>0$ and $g_1(q,1)<0$ for every $q\in[0,1]$, also $0<r<1$, and $g_3(p,q)=0$.

If $q=0$, these two equations give $(p,r)=(1054/1175,17/125)$, at which $g_2=1049/3849300>0$, contradicting $q=0$.
If $q=1$, they give $(p,r)=(221/235,216/4675)$, at which $g_2=-53/219725<0$, contradicting $q=1$.
Hence $0<q<1$, all three players randomize, and $g_1=g_2=g_3=0$.
Solving $g_1=g_3=0$ gives
\[
 p=\frac{383656-259675q}{427700-295865q},\qquad
 r=\frac{9282-5610q}{68250+11225q}.
\]
For $q\in[0,1]$ both numerators, both denominators, and both differences of denominator and numerator are positive, since they are affine in $q$ and positive at $q=0$ and $q=1$; hence $p,r\in(0,1)$.
Substituting into $g_2$ gives
\[
 g_2=\frac{P(q)}{3525\,(449q+2730)(1259q-1820)},\qquad
 P(q)=35867063q^2-29577730q-4772950,
\]
and the denominator does not vanish on $[0,1]$.
The leading and constant coefficients of $P$ have opposite signs, so $P$ has exactly one positive root, and $P(0)<0<P(1)$ places it in $(0,1)$.
Hence the contest has exactly one equilibrium.
The discriminant of $P$ is $1559608905336300$, which lies strictly between $39491884^2$ and $39491885^2$, so this root $q$ is irrational.
Finally, $p$ and $r$ are images of $q$ under fractional linear maps with rational coefficients and nonzero determinants (for $p$ because $259675\cdot427700\ne383656\cdot295865$, for $r$ because $9282\cdot11225+5610\cdot68250>0$), so $p$ and $r$ are irrational as well.
\end{proof}

The example rules out exact rational output for contests with convex costs and menus with gaps.
It says nothing about the complexity of approximation: an irrational equilibrium of this kind can be described exactly as an algebraic number and approximated to high precision.
Whether convex costs on menus with gaps admit an FPTAS remains open (\cref{sec:open}).

\subsection{Approximation on arbitrary menus with convex costs}\label{app:convex-qp}

We return to the explicitly listed menus of \cref{sec:model}.
Each player may have a different menu and cost function.
We require only that the linear interpolation of each cost function between consecutive efforts be convex.

\begin{theorem}[Convex costs on arbitrary menus]\label{thm:convex-qp}
For explicitly listed menus and player-specific convex costs, a rational $\eps$-WSNE, and hence an $\eps$-NE, can be computed deterministically in
\[
  \poly(N+B_\eps)\exp\!\bigl(O(q^2\log(2q))\bigr),
  \qquad q=\lceil\log_2(2/\eps)\rceil,
\]
bit operations. Each player uses at most two efforts.
\end{theorem}

\begin{proof}
First we reduce the number of available choices. We then search over independent binary decisions and show how to recover a profile on the original menus.

\paragraph{Reducing the number of steps.}
For each player delete efforts below her largest cost minimizer.
That effort costs no more and wins at least as large a share against every rival profile.
The remaining costs are nondecreasing by convexity.
Normalize minimum costs to zero and delete efforts costing more than one, since they cannot beat a minimum cost action.

Put $\delta=\eps/8$. Keep each menu's maximum, then work downwards, retaining an effort whenever it costs at least $\delta$ less than the last retained effort.
Each omitted effort can be replaced by a higher retained effort at extra cost at most $\delta$.
Normalize again. Each step between consecutive retained efforts costs at least $\delta$, so each menu has at most $1/\delta$ steps.

Write $n$ for the original number of players, $l_i$ for the new minima, $A_0=\sum_i l_i$ and $\theta=1/n$.
If $n>1/\delta$, group the nonsingleton players with $l_i\le\delta A_0$ by $\lceil p_i/\delta\rceil$, where $p_i$ is the cost of their first step.
Within each group keep $\lceil2/\delta\rceil$ players with the lowest first-step unit prices, or all if fewer.
Fix the others at their minima, keeping them in the population for the tie rule.
At most $1/\delta$ players have $l_i>\delta A_0$.
Thus in all cases only $O(\delta^{-3})$ steps remain.

To see why a $\delta^2$-WSNE of this reduced game suffices, consider any player $i$ fixed at her minimum by this grouping.
Some retained player $j$ in that group uses $l_j$ with positive probability.
Otherwise at least $\lceil2/\delta\rceil$ players would each earn expected prize at least $\delta-\delta^2$, by comparison with their free minima, exceeding the unit prize in total.
Let $T_0$ be the random total in the reduced game and $d_j$ the first step length of $j$.
Forcing $j$ to her minimum gives a total $V\le T_0$ and share $l_j/V\le\delta$, using $\theta\le\delta$ when $V=0$.
Her gain in prize from the first step is at least $(1-\delta)d_j/(V+d_j)$. Comparing with the cost $p_j\ge\delta$ gives
\[
  (1-\delta)\E\frac{d_j}{T_0+d_j}\le p_j+\delta^2,
  \qquad \E\frac{d_j}{T_0+d_j}\le(1+3\delta)p_j .
\]
For any retained increase $x>0$ from $l_i$, its cost $u$ is at least $p_i$ and at least $xp_j/d_j$ by convexity and the price order.
Its gross prize gain is at most $x/(T_0+x)$, which is bounded by
$\max\{1,u/p_j\}d_j/(T_0+d_j)$.
The expected gain before costs is therefore at most
$(1+3\delta)\max\{p_j,u\}\le(1+3\delta)(u+\delta)\le u+5\delta$.
Restoring the thinned actions adds at most $\delta$ to regret, within the claimed tolerance.

\paragraph{One binary decision per step.}
Index the remaining steps by $i$ and write $a_i,d_i,k_i$ for the lower endpoint, length and unit price of step $i$.
Multiply $k_i$ by $1+\lambda r_i$, where $\lambda=\delta^3/4$ and $r_i$ numbers the steps of its owner from one in increasing order.
Write $\kappa_i$ for the resulting unit price.
Since the total cost on each menu is at most one, each cumulative cost increases by at most $\lambda/\delta=\delta^2/4$.
Every earlier and later pair $i,j$ of one owner satisfies
\[
 \kappa_i\le (1-\lambda/2)\kappa_j
\]
by convexity and $r_j\le1/\delta$.

Make the steps independent binary players, each choosing $X_i\in\{0,1\}$.
At $S=A_0+\sum_{j\ne i}d_jX_j$, give step $i$ payoff zero for low and $d_i(g_i(S)-\kappa_i)$ for high, where
\[
 g_i(S)=\frac{(S-a_i)_+}{S(S+d_i)}\quad(S>0),\qquad
 g_i(0)=\begin{cases}(1-\theta)/d_i&a_i=0,\\0&a_i>0.\end{cases}
\]
The positive part defines gains even when steps are taken out of order.
For two steps $i,j$ of one owner with $a_j\ge a_i+d_i$, and total $V$ excluding both,
\begin{equation}\label{eq:sweep-order}
 g_i(V+d_jX_j)\ge g_j(V+d_i X_i)
 \qquad(X_i,X_j\in\{0,1\}).
\end{equation}
For $V<a_i$ or $V=0$ the right side is zero.
Otherwise, when $X_j=0$ the right side is at most $(V-a_i)/(V(V+d_i))$, using
$(V-a_i)(V+d_j)\ge(V-a_j)(V+d_i)$ for $X_i=0$.
When $X_j=1$, the comparison for a positive right side reduces to
$(a_i+d_i)/(V+d_j+d_i)\le a_j/V$ if $X_i=0$, and $a_i/(V+d_j)\le a_j/(V+d_i)$ if $X_i=1$.

Put $\tau=\delta^4/32$ and $\xi=\tau/\delta=\lambda/8$.
If low at $i$ and high at a later $j$ are supported and pass the $\tau$-WSNE tests, then
$\E g_i\le(1+\xi)\kappa_i$ and $\E g_j\ge(1-\xi)\kappa_j$, impossible by \eqref{eq:sweep-order}.
Thus the steps of each owner form a prefix surely high, at most one random step and a suffix surely low.
Adding the chosen increments to the owner's minimum gives independent choices across the original players.
On a mixing step, or a step adjacent to a pure choice, the binary gain is exactly the corresponding payoff difference.
Expected gross gains per unit are nonincreasing along a menu by concavity, including against zero rival effort.
The strict price separation therefore makes every step farther in the same direction unprofitable after the first tested step.
For example a step with low supported has gross unit gain at most $(1+\xi)\kappa_i$, strictly below all later prices.
The reverse comparison holds for a supported high.
Each supported effort thus loses at most $\tau$, or $\tau+\delta^2/4<\delta^2$ after restoring the prices.

\paragraph{Separating deterministic contributions.}
Let $m$ be the number of binary players, returning the unique profile if $m=0$.
Set
\[
 D=\lceil4096(m+1)/\tau\rceil,\qquad \rho=D^{-8},\qquad
 K=\lceil\log_2(1/\rho)\rceil .
\]
Search probabilities $p_i=\Pr(X_i=1)$ on the grid of multiples of $1/D$.
Rounding an exact equilibrium of the finite binary game to this grid without enlarging supports gives binary supported losses at most $m/D$, by coupling since $0\le d_i g_i\le1$.

Guess a largest surely high step $H$ by length, or none, and check this guess locally.
Use $d_H=0$ when absent.
Let $C$ be $A_0$ plus the sum of the other surely high steps.
Guess $\bar C$ with $C\le\bar C\le(1+\rho)C$, and put $B=\bar C+d_H$.
Thus $B$ includes an artificial deterministic addition $\Delta=\bar C-C$.
To implement the guess, allow zero with an exact zero check.
For positive $C$ use a geometric grid of ratio $1+\rho/8$ from the smallest positive summand up to two grid points past the maximum possible sum.
Round each summand upwards in units $\rho\bar C/[32(m+1)]$ and require the rounded sum in $[(1-\rho/2)\bar C,\bar C]$.
This ensures the stated bound and permits the grid point one beyond the first point at least $C$.
The count of guesses and possible rounded sums is polynomial in $\mathcal N$ and $D$.

Let $Y_i=d_iX_i$ for a mixer and $Y_i=0$ for a pure step, and put $T=\sum_i Y_i$.
For any nonnegative random variable $U$ define
\[
 Q_U(s)=\E\frac{s}{s+U}\quad(s>0),\qquad Q_U(0)=\Pr(U=0).
\]
Our search will estimate the following quantities to error at most $100(m+1)\rho$.
\begin{equation}\label{eq:sweep-queries}
 Q_T(s)\quad(B/2\le s\le B\ \text{or }s=\bar C),\qquad
 Q_{T-Y_i}(B+d_i)\quad(1\le i\le m).
\end{equation}

For a surely high step require $a_i\le B-d_i$. For a mixer require $a_i\le B$.
Skip the comparison for a surely low step only if $a_i>B$.
In all other cases $S+\Delta\ge a_i$, so the binary gross gain at the augmented total is the difference of the expected shares at $a_i+d_i$ and $a_i$.
For a surely high step these are
\[
 \frac{a_i+d_i}{B}Q_T(B),\qquad
 \frac{a_i}{B-d_i}Q_T(B-d_i).
\]
Here $B-d_i\ge B/2$ unless $i=H$, when $B-d_i=\bar C$.
For a low or mixed step, put $V_i=Q_{T-Y_i}(B+d_i)$.
Its two expected shares are
\[
 \frac{a_i+d_i}{B+d_i}V_i,\qquad
 \frac{a_i}{B}\frac{Q_T(B)-p_i B V_i/(B+d_i)}{1-p_i},
\]
by conditioning on $X_i$. If the deterministic denominator of a lower share vanishes, use $\theta Q_T(0)$ for a surely high step and $\theta Q_T(0)/(1-p_i)$ otherwise.
All coefficients before division by $1-p_i$ are bounded by one, so the absolute estimation error in a gain is at most $400D(m+1)\rho$.

The artificial addition changes a tested gross gain by at most $2\rho$.
Indeed $S\ge C$ even when excluding a surely high step $i\ne H$, since $d_H\ge d_i$. We have $\Delta\le\rho C$, and
$d_i g_i(S)=(1-a_i/S)_+d_i/(S+d_i)$ for $S>0$.
Zero is unchanged.
Check binary supported losses to tolerance $\tau/2$.
The rounded equilibrium passes, since it is ordered and satisfies the endpoint requirements.
Conversely all checked steps of an accepted profile satisfy the true $\tau$ tests.
A skipped low step cannot precede a supported high of its owner, by the latter's endpoint requirement.
This suffices for the ordering argument. At a pure choice all adjacent steps are checked, and on a mixed pair the step between the two actions is checked.
It remains to show how to search for the estimates in \eqref{eq:sweep-queries}.

\paragraph{The two distributions at a cut.}
Sort by $d_1\le\cdots\le d_m$ and set $d_{m+1}=d_m$.
Immediately before step $i$ use
\[
 L_i=\sum_{j<i}Y_j,\qquad R_i=\sum_{j\ge i}Y_j.
\]
At this cut write $d=d_i$. Each left increment is at most $d$ and every positive value of the right sum is at least $d$.
Track a lower estimate $\mu_i$ of $\E L_i$ by adding $\E Y_i$ at each transition and rounding down in units $d_{i+1}/(100m)$, starting at zero.
Thus $0\le\E L_i-\mu_i\le d_i/100$ and the mean has only $O(m^2)$ codes at each cut.

Store two finitely supported probability laws $P_i,F_i$ for the left and right sums respectively.
In formulas involving these laws use independent random draws.
We first show that each true sum admits a description giving error at most $10\rho$ in $Q$ throughout its specified range.
The left range is $s\ge d$.
For the right range take the union of the following intervals for $b=B,\bar C$, with $a=b+\mu_i$:
\begin{equation}\label{eq:sweep-wide}
 \begin{cases}
 [0,10000Kd],& a\le1000Kd,\\
 [a/8,8a],&a>1000Kd.
 \end{cases}
\end{equation}
Each description costs $O(K^2\log(2K))$ bits besides the parameters of the cut.
The proof of existence can use the true distributions, which are never computed.

\paragraph{Left descriptions.}
For a sum $W$ of independent Bernoulli increments at most $d$ and a nonnegative constant, with mean $v$, independence and convexity on $[0,1]$ give
\begin{equation}\label{eq:sweep-concentration}
 \E e^{W/d}\le e^{(e-1)v/d},\qquad
 \E e^{-W/d}\le e^{-(1-e^{-1})v/d}.
\end{equation}
Consequently if $v\le100Kd$ the probability above $1000Kd$ is at most $\rho$.
If $v>100Kd$ the probability outside $[v/2,2v]$ is at most $2e^{-v/(8d)}\le\rho$.
Apply this to $L_i$, moving exceptional mass to zero.
In the first case divide the remaining range into $[0,d]$ and dyadic intervals from $d$ to $1000Kd$.
In the second case two intervals of endpoint ratio two suffice.

On any such interval of midpoint $c$ the expansion of $s/(s+t)$ in $(t-c)/(s+c)$ has ratio at most $1/3$ for $s\ge d$.
The first $4K$ terms approximate the share to within $\rho$, uniformly in $s$.
Match the mass and the first $4K$ moments of $t$ in each interval by a distribution on at most $4K+1$ of its original points, by Carath\'eodory's theorem.
This uses $O(K\log(2K))$ atoms in total.
Round their locations down in units $\rho d$ on $[0,md]$, changing any share by at most $\rho$.

\paragraph{Right descriptions.}
Preserve the mass at zero separately.
Cover \eqref{eq:sweep-wide} by $O(\log(2K))$ intervals, using $[0,d]$ when needed and intervals of endpoint ratio at most two elsewhere.
For each midpoint $c$ and positive outcome $t\ge d$ we use the expansion
\[
 \frac{s}{s+t}=\frac{s}{c}\frac{c}{c+t}
 \sum_{j\ge0}\left(\frac{c-s}{c+t}\right)^j .
\]
The ratio has absolute value at most $1/3$, also for $[0,d]$.
Matching the first $4K$ powers of $c/(c+t)$ for all midpoints simultaneously gives error at most $2\rho$ with $O(K\log(2K))$ atoms by the same theorem.
For locations use the union of $d$ and all $t\ge d$ with $c/(c+t)$ a positive multiple of $\rho$ for at least one midpoint.
Round down to this union. Each of the fractions changes by at most $\rho$.
As a function of $v=c/(c+t)$ the share is $(s/c)v/(1+(s/c-1)v)$, with derivative at most five in absolute value on the ranges used.
For $[0,d]$ this uses $v\le1/3$.

For either description with $r$ atoms, round masses down in units $\rho/r$ and put the remaining mass on the first atom.
This changes each expectation by at most $\rho$, proving the claimed error.
Location and mass indices each have $O(K)$ bits since $m\le D$.
In particular, even if $B/d$ is exponentially large, the right description stores only indices in the indicated union.

\paragraph{Consistency between adjacent cuts.}
Require $P_1$ and $F_{m+1}$ to put unit mass at zero.
Across step $i$ check
\begin{align}
 |Q_{P_{i+1}}(s)-Q_{P_i+Y_i}(s)|&\le30\rho
                         &&(s\ge d_{i+1}),\label{eq:sweep-left}\\
 |Q_{F_i}(s)-Q_{Y_i+F_{i+1}}(s)|&\le30\rho
                         &&(s\text{ in the test ranges below}).\label{eq:sweep-right}
\end{align}
For the right test use, for each $b=B,\bar C$ with $a=b+\mu_i$,
\begin{equation}\label{eq:sweep-core}
 [0,3000Kd_i]\quad(a\le300Kd_i),\qquad
 [a/4,4a]\quad(a>300Kd_i).
\end{equation}
These ranges are inside \eqref{eq:sweep-wide} at $i$.
For any $s$ in them, $s+Y_i$ belongs to the corresponding wider range at $i+1$.
Indeed $d'=d_{i+1}\ge d_i$ and $a'=b+\mu_{i+1}$ satisfies
$a-d'/100\le a'\le a+d_i$.
If $a\le300Kd_i$, then $a'\le301Kd'$.
Otherwise $s+Y_i\le4a+d_i$, at most $4001Kd'$ if $a'\le1000Kd'$.
If $a'>1000Kd'$, the two centers differ by at most $d'$ and $s+Y_i\in[a'/8,8a']$.

For independent nonnegative $U,W$,
\begin{equation}\label{eq:sweep-shift}
 Q_{U+W}(s)=\E_W\left[\frac{s}{s+W}Q_U(s+W)\right],
\end{equation}
using $0/0=1$ here.
Thus the descriptions of the true laws satisfy both tests with error at most $20\rho$.
For implementation test to tolerance $25\rho$ on a mesh.
For \eqref{eq:sweep-left} start at $d_{i+1}$ and use successive factors $1+\rho$ up to $(m+1)d_{i+1}/\rho$.
Beyond this point both transforms differ from one by at most $\rho$ since their supports are bounded by $(m+1)d_{i+1}$.
For the second range of \eqref{eq:sweep-core} use the same factors from its lower endpoint.
Multiplying a positive argument by $1+\rho$ changes a share by at most $\rho$.
For the first range use mesh $\rho d_i$ starting at zero, since all positive outcomes in \eqref{eq:sweep-right} are at least $d_i$ and the zero outcome gives the constant one.
These polynomially many tests imply the displayed $30\rho$ bounds on the full ranges.

\paragraph{Errors along an accepted path.}
By \eqref{eq:sweep-shift}, adding a nonnegative independent draw to two laws cannot increase the uniform discrepancy on $s\ge d_i$.
Since the $d_i$ are nondecreasing, \eqref{eq:sweep-left} gives
\[
 |Q_{P_i}(s)-Q_{L_i}(s)|\le30(i-1)\rho\qquad(s\ge d_i).
\]
Estimate $Q_{T-Y_j}(s)$ at $s=B+d_j$ by $Q_{P_j+F_{j+1}}(s)$.
The last bound allows $P_j$ to be replaced by the true $L_j$ at this cost, holding $F_{j+1}$ fixed.
Estimate the full queries in \eqref{eq:sweep-queries} by $Q_{F_1}$.

For either type of estimate, successively replace $F_i$ by $Y_i+F_{i+1}$, starting at $j+1$ for the query omitting $j$ and at one for a full query.
By \eqref{eq:sweep-shift}, the error incurred at cut $i$ is bounded by the expected absolute discrepancy in \eqref{eq:sweep-right} at a random argument $W$.
That argument is the requested shift plus the \emph{actual} independent draws to the left of the cut, excluding $j$ for the query omitting it.
For this latter query the mean is $B+\E L_i+d_j-\E Y_j$.
For a full query it is $s+\E L_i$.
In all cases, with $b=B$ or $\bar C$ as appropriate and $a=b+\mu_i$, this mean belongs to $[a/2,a+2d_i]$.
By \eqref{eq:sweep-concentration}, $W$ lies in \eqref{eq:sweep-core} except with probability at most $\rho$.
Indeed in the first case its mean is at most $302Kd_i$.
In the second case the mean is above $150Kd_i$, and the interval from half to twice the mean lies inside the test range.
The discrepancy costs at most $31\rho$ in expectation, since every transform lies in $[0,1]$.
Summing gives the claimed error in \eqref{eq:sweep-queries}.
In particular we never assume independence or concentration properties of a guessed law beyond the explicitly checked tests.

\paragraph{Search and time.}
Enumerate the two descriptions at each cut in a dynamic program, keeping $F_1$ for the full queries throughout.
Carry the guesses $H,\bar C$, the running rounded deterministic sum and the rounded left mean.
At step $i$ try each grid probability and next pair of descriptions, check the two transitions and the current binary incentives, and update the sums.
Require the guessed deterministic choices and sums to agree at the end.
Merge identical states, keeping predecessors to recover an accepted profile.
The rounded equilibrium and the descriptions of its true sums provide an accepting path.
Every accepting path gives a $\delta^2$-WSNE of the reduced contest as proved above, and hence an $\eps$-WSNE of the input with at most two efforts per player.

Every grid, transform evaluation on stored laws and local comparison uses $\poly(\mathcal N,D)$ bit operations.
In particular the geometric guesses for $\bar C$ use polynomially many powers of a rational of polynomial bit length, and each transform evaluation on two stored laws uses only pairs of their atoms.
There are a constant number of descriptions per state and transition, with all other choices polynomial in $\mathcal N,D$.
The time bound follows from $K=O(\log(2/\eps))$ and the $O(K^2\log(2K))$ bits per description.
\end{proof}

\paragraph{Implication for \cref{thm:tullock-hardness}.}
Set $\eps=1/(2N)$ in \cref{thm:convex-qp}.
Then $q=O(\log N)$, so the algorithm runs in deterministic quasipolynomial time.
Each mixing probability is a multiple of $1/D$ with $D=\poly(N)$, so the profile has polynomial encoding length.
It therefore passes the test in Appendix~\ref{app:membership} for either guarantee at accuracy $1/N$.
If either problem were $\PPAD$-hard for convex costs, composing a polynomial-time reduction with this algorithm would solve \textsc{EndOfALine} on inputs of length $s$ in time $\exp((\log s)^{O(1)})$.
This contradicts the $2^{\widetilde{\Omega}(s)}$ lower bound conjectured by ETH for $\PPAD$~\citep[Hypothesis~1]{rubinstein2016}.

\end{document}